\documentclass[letterpaper,twocolumn,10pt, screen]{article}
\usepackage{usenix,epsfig,endnotes}

\usepackage{amsmath}
\usepackage{amsfonts}
\usepackage{wasysym}
\usepackage{mathrsfs}
\usepackage[scr=cm]{mathalpha}
\usepackage[T1]{fontenc}
\usepackage[utf8]{inputenc} 
\usepackage{booktabs}
\usepackage{stmaryrd}
\usepackage{color}
\usepackage[dvipsnames]{xcolor}
\usepackage{colortbl}
\usepackage{soul}
\usepackage[most,skins,listings]{tcolorbox}
\usepackage{xspace}
\usepackage{balance}
\usepackage{amsthm}
\usepackage{thmtools}
\usepackage{thm-restate}
\usepackage{apptools}
\usepackage{tikz}
\usepackage{subcaption}
\usepackage{wrapfig}
\usepackage{arydshln}
\usepackage[ruled,vlined,linesnumbered]{algorithm2e}
\usepackage{xparse}
\usepackage{xurl}
\usepackage{siunitx}
\usepackage{natbib} 
\usepackage{mathtools}
\usepackage[framemethod=tikz]{mdframed}
\usepackage{enumitem} 
\usepackage[ampersand]{easylist}
\usepackage{graphicx}
\usepackage{pbox}
\usepackage{multirow}
\usepackage{etoolbox}
\usepackage{svg}
\usepackage{newfloat}
\usepackage{pgfplots, pgfplotstable}
\usepackage{float}
\usepackage{array}
\pgfplotsset{compat=newest}
\usepgfplotslibrary{fillbetween}
\tcbuselibrary{listings}      
\usepackage{listings}
\usepackage[capitalise, nameinlink]{cleveref}
\usepackage[compact]{titlesec} 

\makeatletter
\crefname{algocfline}{line}{lines}
\Crefname{algocfline}{Line}{Lines}
\makeatother
\crefname{algorithm}{Algorithm}{Algorithms}
\Crefname{algorithm}{Algorithm}{Algorithms}
\crefname{section}{\S\!}{\S\S\!}
\Crefname{section}{Section}{Sections}
\crefname{figure}{Figure}{Figures}
\Crefname{figure}{Figure}{Figures}
\crefname{equation}{Equation}{Equations}
\Crefname{equation}{Equation}{Equations}
\crefname{listing}{Listing}{Listings}
\Crefname{listing}{Listing}{Listings}
\crefname{defn}{definition}{definitions}
\crefname{AlgoLine}{line}{lines}
\Crefname{AlgoLine}{Line}{Lines}
\crefname{algocfline}{line}{lines}
\Crefname{algocfline}{Line}{Lines}

\crefalias{algocfline}{line}

\usetikzlibrary{automata, positioning, arrows.meta, shapes, fit, calc, shadows, backgrounds}
\usepackage{quoting}
\quotingsetup{leftmargin=.4cm, rightmargin=.4cm}
\usepackage{censor}
\usepackage{makecell}  
\usepackage{tabularray}
\usepackage[textsize=tiny]{todonotes}
\usepgfplotslibrary{groupplots}

\DeclareFloatingEnvironment{grammar}
\SetupFloatingEnvironment{grammar}{name=Grammar}
\newcommand{\OMIT}[1]{}

\newcommand{\para}[1]{\textbf{#1.}\xspace}

\newcommand{\tool}{Prospector\xspace}
\newcommand{\cloud}{Azure PhyNet\xspace}
\newcommand{\cloudm}{Azure PhyNet\textsuperscript{(1\%)}\xspace}

\newcommand{\logs}{\Lambda}
\newcommand{\parameter}{\rho}

\newcommand{\templates}{\mathcal{T}}

\newif\iffull
\fulltrue

\newcolumntype{M}[1]{>{\centering\arraybackslash}m{#1}}

\definecolor{darkred}{rgb}{0.6,0.0,0.0}
\definecolor{darkgreen}{rgb}{0,0.5,0}
\definecolor{lightgray}{rgb}{0.95,0.95,0.95}
\definecolor{boxbg}{RGB}{255,255,255}
\definecolor{linecolor}{RGB}{80,80,80} 
\definecolor{darkblue}{RGB}{20, 33, 61}
\definecolor{coverage}{RGB}{126,219,89}
\colorlet{lightgreen}{green!20}

\definecolor{yamlKey}{HTML}{8A2BE2}     
\definecolor{yamlString}{HTML}{0B7A5F}  
\definecolor{yamlNumber}{HTML}{C2410C}  
\definecolor{yamlBool}{HTML}{2B6CB0}    
\definecolor{yamlComment}{HTML}{6B7280} 
\definecolor{yamlDash}{HTML}{9CA3AF}    
\definecolor{yamlAnchor}{HTML}{7C3AED}  
\definecolor{yamlIndent}{HTML}{E5E7EB}  

\makeatletter
\newcommand{\customlabel}[3]{
   \protected@write \@auxout {}{\string \newlabel {#1}{{#2}{\thepage}{#2}{#1}{}} }
   \hypertarget{#1}{#3}
}

\makeatother

\sethlcolor{gray!8}
\newcommand{\logt}[1]{%
  {\ttfamily\small\textcolor{gray!20!black}{\hl{#1}}}%
}

\lstdefinestyle{python}{
    language={Python},
    basicstyle=\fontfamily{lmtt}\fontsize{8.5pt}{8.5pt}\selectfont,
    keywordstyle=\color{black},
    numbers=none,
    numberstyle=\tiny,
    numbersep=5pt,
    frame=single,
    showstringspaces=false,
    numberstyle=\scriptsize\color{gray},
    xleftmargin=0pt,
    xleftmargin=.75em,
    framexleftmargin=.5em,
    upquote=true,
    showspaces=false,
    showtabs=false,
    tabsize=2,
    columns=flexible,
    frame=none,
    literate={€}{{}}1,
    escapeinside={(*@}{@*)},
}
\lstdefinestyle{json}{
    showspaces=false,
    showtabs=false,
    tabsize=2,
    columns=flexible,
    keepspaces=true,
    language={Java},
    xleftmargin=0pt,
    basicstyle=\fontfamily{lmtt}\fontsize{6pt}{7pt}\selectfont,
    stringstyle=\color{darkred},
    showstringspaces=false,
    breakatwhitespace=true,
    upquote=true,
    moredelim=[is][\color{darkred}]{<<}{>>},
    moredelim=[is][\color{darkgreen}]{<(}{)>},
    morekeywords={true,false,null},
    escapeinside={(*@}{@*)},
}
\lstdefinestyle{yaml}{
    basicstyle=\fontfamily{lmtt}\fontsize{8.5pt}{8.5pt}\selectfont,
    breaklines=true,
    keepspaces=true,
    columns=flexible,
    showstringspaces=false,
    lineskip=1.5pt,
    upquote=true,
    tabsize=2,
    morecomment=[l]{\#},
    commentstyle=\itshape\color{yamlComment},
    string=[s]{'}{'},
    stringstyle=\color{yamlString},
    numberstyle=\scriptsize\color{gray},
    keywordstyle=\color{yamlBool}\bfseries,
    xleftmargin=1em,
    framexleftmargin=1em,
    escapeinside={(*@}{@*)},
    literate=
      {- }{{\color{yamlDash}-\ }}2
      {:}{{\color{yamlKey}{:}}}1
      {&}{{\color{yamlAnchor}\&}}1
      {*}{{\color{yamlAnchor}*}}1
      ,
    moredelim=[is][\color{yamlKey}\ttfamily\bfseries]{<<}{>>},
    sensitive=true,
    morekeywords={true,false,null,True,False,NULL,on,off,yes,no},
}

\newcommand{\code}[1]{\lstinline[mathescape,style=yaml]{#1}}

\definecolor{code_indent}{HTML}{CCCCCC}

\definecolor{promptaccent}{RGB}{63, 81, 181}       
\definecolor{promptbg}{RGB}{250, 250, 252}         
\definecolor{prompttitlebg}{RGB}{63, 81, 181}      
\definecolor{keywordcolor}{RGB}{183, 28, 28}       
\definecolor{codeexcolor}{RGB}{27, 94, 32}         
\definecolor{importantcolor}{RGB}{191, 54, 12}     
\definecolor{labelcolor}{RGB}{69, 90, 100}         

\newcommand{\pkey}[1]{\textcolor{keywordcolor}{\textbf{#1}}}
\newcommand{\pcode}[1]{{\small\textcolor{codeexcolor}{\texttt{#1}}}}
\newcommand{\pimp}[1]{\textcolor{importantcolor}{\textbf{#1}}}
\newcommand{\plabel}[1]{\textcolor{labelcolor}{\textit{#1}}}

\newtcolorbox{PromptBlock}[1]{
    enhanced,
    breakable,
    colback=promptbg,
    colframe=promptaccent,
    coltitle=white,
    fonttitle=\bfseries\sffamily,
    title={#1},
    boxrule=0.5pt,
    arc=1pt,
    left=10pt,
    right=10pt,
    top=8pt,
    bottom=8pt,
    toptitle=4pt,
    bottomtitle=4pt,
    colbacktitle=prompttitlebg,
    sharp corners=downhill,
    borderline west={3pt}{0pt}{promptaccent}
    }

\tikzset{
    boxframe/.style={
        draw=gray!60, 
        rounded corners=2pt,
        fill=boxbg,
        inner sep=2pt, 
        align=left,
        drop shadow={opacity=0.1, shadow xshift=0.5pt, shadow yshift=-0.5pt}, 
        font=\sffamily\tiny 
    },
    promptstyle/.style={
        draw=gray!50,
        dashed,
        fill=yellow!5,
        rounded corners=3pt,
        font=\rmfamily\fontsize{6pt}{7pt}\selectfont, 
        align=left,
        inner sep=2pt,
        anchor=north
    },
    icon/.style={
        inner sep=0pt, 
        minimum size=0.8cm 
    },
    toplabel/.style={
        font=\rmfamily\small,
        align=center,
        anchor=south,
        text=black!80
    },
    line/.style={
        draw=linecolor,
        -Latex,
        thick
    },
    phaseheader/.style={
        draw=gray!80,
        thick,
        fill=white, 
        font=\bfseries\rmfamily\small, 
        anchor=south,
        inner sep=3pt
    }
}

\newsavebox{\boxLogs}
\newsavebox{\boxTemplate}
\newsavebox{\boxCandidates}
\newsavebox{\boxHistory}
\newsavebox{\boxFiltered}
\newsavebox{\boxGraph}

\newcommand{\name}{{\textsc{Prospector}}\xspace}

\pgfplotsset{compat=1.18}

\colorlet{legendborder}{gray}
\definecolor{set2cyan}{RGB}{114, 182, 161}
\definecolor{set2orange}{RGB}{232, 149, 117}
\definecolor{set2blue}{RGB}{149, 163, 195}
\definecolor{set2purple}{RGB}{219, 149, 192}
\definecolor{set2green}{RGB}{162, 199, 101}
\definecolor{set2yellow}{RGB}{255, 217, 47}
\definecolor{set2brown}{RGB}{229, 196, 148}
\definecolor{set2gray}{RGB}{88, 88, 88}
\definecolor{set2peach}{RGB}{253, 192, 134}
\definecolor{set2green2}{RGB}{127, 201, 127}
\definecolor{tealblue}{RGB}{54, 144, 192}
\definecolor{softcoral}{RGB}{242, 133, 108}
\definecolor{amethystpurple}{RGB}{153, 102, 204}

\definecolor{darkgreen}{RGB}{0, 70, 0}
\definecolor{darkblue}{RGB}{20, 33, 61}
\definecolor{darkred}{rgb}{0.65,0,0}

\usepackage[most]{tcolorbox}
\usepackage{listings}
\usepackage[hashEnumerators,smartEllipses]{markdown}

\lstdefinelanguage{Kusto}{
  morekeywords={
    let,datetime,where,has_all,parse,with,project,summarize,by,sort,
    extend,mv-expand,with_itemindex,tolong,todatetime,toint,coalesce,
    tostring,toreal,iff,abs,and,or,isnull,serialize,prev,row_cumsum,
    count,min,max,distinct,join,kind,inner,bag_pack,between
  },
  sensitive=true,
  morecomment=[l]{//},
  morestring=[b]',
}

\begin{document}
\title{\tool: Synthesizing Log Alerting Rules with LLMs}

\author{
Yajie Zhou$^{1,*}$ \quad
Isha Chaudhary$^{2,*}$ \quad
Francis Y. Yan$^{2}$ \quad
Zaoxing Liu$^{1}$ \quad \\
Behnaz Arzani$^{3}$ \quad
Siva Kesava Reddy Kakarla$^{3}$ \quad
Ryan Beckett$^{3}$
\\[0.8em]
{\small
$^{1}$ University of Maryland \qquad
$^{2}$ University of Illinois Urbana-Champaign \qquad
$^{3}$ Microsoft Research
}
\\[0.5em]
{\small $^{*}$ Equal contribution}
}











\maketitle

%
%
%
%

\begin{abstract}
At Microsoft \cloud, we collect over 70 billion logs per day from our physical networking infrastructure. These logs capture latent signals necessary to detect, predict, and preempt service-wide failures. However, automating this detection is difficult because logs are inherently unstructured and their meaning—the ``intent'' behind the message—is critical for identifying genuine issues. We present \name, a system that uses Large Language Models to automatically synthesize alerting rules from logs. \name uses a decoupled architecture to combine semantic reasoning and high-speed execution: an offline unsupervised learning phase uses LLMs to distill logs into templates and propose concrete rule parameters from a bounded rule taxonomy, while an execution phase compiles and runs these rules as optimized streaming queries. This design enables \name to identify failures without the cost or latency of per-log LLM inference. On the BGL dataset, \name outperforms unsupervised baselines by more than 85\% on metrics operators care about.
In production, \name identifies novel resource leaks and configuration regressions for under \$25/day.
\end{abstract}
%
%
%
%

\section{Introduction}
\label{sec:introduction}

Modern cloud infrastructures serve billions of users through a fabric of millions of heterogeneous components, spanning physical switches, optical interconnects, and virtualized services. In systems of this scale, hardware and software faults are inevitable. If left unchecked, seemingly minor component-level \emph{gray} failures can cascade into disruptive, service-wide outages~\cite{awsoutage, facebookbgp, azureoutage}. Early and reliable detection is therefore critical: identifying these subtle precursors enables operators to mitigate localized faults before they escalate into global disruptions.

System logs provide unique visibility for this task, recording the fine-grained execution paths and internal states of network components. Logs form a comprehensive record of system behavior and capture latent signals of malfunction, such as \logt{Uncorrectable ECC error} or \logt{BGP invalid header received}. The operational value of this data is substantial -- Alibaba reports that 84\% of networking failures are detectable through logs, exceeding any other form of telemetry~\cite{skynet}. Yet, despite this promise, extracting actionable insights from logs is hard: logs are unstructured, semantically complex, and generated at massive scale~\cite{oliner2011advances}.

To automatically identify network and system failures from logs, the research community has extensively studied \emph{log anomaly detection}. Most prior approaches apply machine learning to model normal log sequences or event frequencies and flag deviations as anomalies~\cite{deeplog, plelog, loganomaly, invariants-mining}.

However, when applied to real-world logs from our production cloud physical network, Microsoft \cloud,
we observe several limitations. First, existing methods exhibit a pronounced \textbf{Semantic Gap}: they equate statistical novelty with operational significance. In dynamic cloud environments, novelty is often benign, arising from software rollouts, configuration changes, or routine maintenance. In practice, where alert fatigue is a constant concern, the cost of false positives far outweighs the benefit of surfacing every minor deviation.

Second, these approaches suffer from an \textbf{Explainability Gap}. Operators need to understand \emph{why} an anomaly occurred and \emph{where} it manifested. Yet most log anomaly detectors prioritize predictive accuracy, treating explainability as a secondary or post-hoc concern applied to otherwise opaque models~\cite{deeplog, plelog, loganomaly, adaptivelog}. As a result, their outputs often lack actionable detail for human diagnosis.

Large Language Models (LLMs) offer a promising path toward semantic-aware log analysis, but we cannot apply them directly to production log streams. At the scale of \cloud physical network, e.g., one million logs per second, per-log LLM inference is both computationally and economically infeasible. More importantly, naïvely applying LLMs to raw logs yields poor accuracy. Low signal-to-noise ratios, limited local context, and attention constraints frequently lead to hallucinations or missed detections (see~\cref{sec:eval}).

Together, these challenges motivate a central research question: \emph{How can we accurately detect, localize, and explain anomalies in unstructured, production log streams?}

\textbf{Lessons from Operation.}
To address this challenge, we look to best practices used in production today. Site reliability engineers (SREs) commonly monitor logs for known failure modes by authoring simple alerting rules—typically regular expressions combined with statistical thresholds~\cite{datadog, prometheus, azure-monitor-alerts, splunk-alerts}. For example, a rule may match logs containing a \texttt{FAN\_FAILURE} pattern and trigger an alert only if the event persists across multiple polling intervals~\cite{evolve-or-die, skynet}. Such rules are lightweight, encode expert knowledge directly, map each alert to a transparent trigger condition, and execute efficiently on existing distributed log analytics platforms.


\textbf{Our Approach:}
We present \name, a log anomaly detection system that emulates this human-in-the-loop workflow. \name uses an LLM to automatically synthesize candidate alerting rules, and validates them against historical logs. Crucially, \name decouples rule synthesis from online detection. Expensive LLM semantic reasoning occurs offline, while the resulting rules are compiled into efficient streaming queries for real-time execution. 
\name consists of three stages:

\textit{(1) Template Parsing:} 
\name uses an LLM to distill raw logs into a compact set of \emph{templates} and infer semantic metadata (e.g., sentiment, severity, and variable roles such as packet-drop counters vs.\ ids) transforming unstructured logs into structured templates with rich semantic annotations.

\textit{(2) Semantic Rule Synthesis \& Statistical Grounding:}
From the templates and their metadata, \name synthesizes candidate alerting rules by instantiating rule types from a taxonomy we derived from operational practice with concrete parameters (e.g., grouping keys, aggregation functions), rather than relying on LLMs to generate arbitrary rule logic. To reduce false positives and alert fatigue, \name then validates synthesized rules against the historical distribution of \cloud’s logs. This stage prunes noisy or redundant rules and tunes parameters for those that are statistically viable. For example, while an LLM may flag a \logt{disk full} message as critical, grounding can reveal that the pattern is a chronic, low-priority background event and suppress the alert accordingly.

\textit{(3) Rule Compilation \& Anomaly Detection:}
\name compiles validated rules into standard streaming database queries for anomaly detection, decoupling expensive LLM reasoning from online execution. These queries run efficiently in a distributed setting and ensure that every alert maps to a transparent, explainable condition. To further reduce noise, \name correlates anomalies across space and time (e.g., identical anomalies observed simultaneously on multiple switches) to isolate true failures from incidental events.

We evaluate \name on \cloud's production physical network logs and the public BGL dataset~\cite{bgl}. On BGL, \name outperforms 
baselines by more than 85\% on metrics operators care about. In production, \name identifies previously unknown gray failures--including resource leaks and configuration regressions--while processing hundreds of thousands of logs per second at a runtime cost of less than \$$25$ per day.

We make the following contributions:

\begin{itemize}[leftmargin=*, topsep=2pt, itemsep=1pt, parsep=0pt, partopsep=0pt]
    \item \textbf{Filling the Gaps:} We characterize the failure of existing log anomaly detection methods and show why semantics and explainability are required for real operational use.
    
    \item \textbf{Grounded Rule Synthesis:} We propose a method that synthesizes alerting rules drawn from a taxonomy of `rule templates' we derived from production logs. We combine LLMs with statistics over historical log data to minimize false positives and alert fatigue for operators.
        
    \item \textbf{A Decoupled Architecture:} We implement this rule synthesis approach in an offline synthesis phase in \name. \name compiles the rules to database queries to enable detection at scale with low runtime cost.
    
    \item \textbf{Empirical Validation:} We demonstrate \name identifies critical, actionable issues in both open source and production logs, runs orders of magnitude more cheaply than existing approaches, and achieves state-of-the-art precision across benchmarks.
\end{itemize}

%
%
%
%

\section{Background and Motivation}
\label{sec:background}

In this section, we give background on \cloud and motivate the need for better log anomaly detection in hyperscale cloud infrastructure. 
While we ground our discussion in \cloud logs, the techniques we propose are general and applicable to system logs in other environments (see discussion in \cref{sec:eval-rq4}).

\subsection{Logs in \cloud}
\label{subsec:motivation-background}

\cloud operates one of the world’s largest cloud networks, generating logs at massive scale across the system stack. This includes OS-level logs (e.g., kernel events), service-level logs (e.g., support and control systems), application-level logs (e.g., telemetry daemons), and hardware-level logs. We ingest all logs into a distributed streaming database and aggregate logs into \emph{regional} instances for scalability and resilience, where each region corresponds to a geographic area (e.g., East US). 

\begin{table}[t]
\centering
\small
\setlength{\tabcolsep}{1.5pt}

\begin{tabular}{ll}
\toprule
\textbf{Component} & \textbf{Example} \\
\midrule
Hardware &
\logt{recovered from minor temp alarm (Temp=75)} \\

OS &
\logt{sh: OSError: No space left on device} \\

Orchestration &
\logt{orchagent: Neighbor disable request} \\

Automation &
\logt{\_netagent\_ logged in via shell from vty0} \\

Routing &
\logt{neighbor 10.13.104.59 Up (VRF default)} \\

Config &
\logt{localhost: patch application completed} \\

Security &
\logt{sshd: Login denied from 10.14.42.103} \\
\bottomrule
\end{tabular}
\vspace{-1em}
\caption{\textbf{Examples of logs collected across the management lifecycle in the cloud.}}
\label{tab:motivation-example-logs}
\end{table}

Our logs capture detailed information, including hardware health, performance metrics, orchestration activities, routing protocol state, security events, and configuration changes. 
Many log messages originate from third-party components, including vendor devices, for which we observe only the emitted logs and lack access to the generating source code.
\cref{tab:motivation-example-logs} shows representative examples. Operators rely heavily on these logs for two primary tasks: (1) \emph{monitoring and fault detection}, to identify failures or regressions before they impact the network; and (2) \emph{root cause analysis}, to localize incidents and accelerate mitigation.

\subsection{How \cloud finds problems in logs}
\label{subsec:motivation-current-solution}

Given the scale and dimensionality of log data, isolating signal from noise is difficult. Today, operators rely on \emph{alerting rules} to detect known hardware and software issues. These rules are intentionally simple and typically consist of: (1) a regular expression over log entries, (2) extracted fields or metrics, and (3) a threshold that triggers an alarm.

Consider the following alerting rule, which detects repeated hardware programming failures:
{\lstset{aboveskip=0.4\baselineskip, belowskip=0.4\baselineskip}
\begin{lstlisting}[style=yaml]
metadata:
  name: 'FIB Hardware Programming Error'
  descr: 'FIB error programming object in h/w'
pattern: '\d+/(\d+).*PLATFORM_FIB_3_HW_PROG_ERROR'
parameter: 'CaptureGroup(1)'
threshold_count: 5
threshold_period_hours: 24
\end{lstlisting}

\begin{figure}[t!]
    \centering
    \begin{tikzpicture}
      \begin{axis}[
        width=8.6cm,
        height=3.7cm,
        xlabel={Time (hours from start)},
        ylabel={Log Count},
        xmin=-1,
        xmax=49,
        ymin=0,
        ymax=80,
        xtick={0,8,16,24,32,40,48},
        xticklabel={+\pgfmathprintnumber[precision=0]{\tick}h},
        legend style={at={(0.47,0.94)}, anchor=north east, font=\small},
        label style={font=\small},
        grid=both,
        grid style={line width=.1pt, draw=gray!20},
        major grid style={line width=.2pt,draw=gray!30},
        minor tick num=0,
      ]
    
        \addplot[draw=none, fill=red!20, opacity=0.25, forget plot] coordinates {
          (36,0) (48,0) (48,80) (36,80) (36,0)
        };
        \addlegendimage{area legend, fill=red!20, opacity=0.25, draw=none}
        \addlegendentry{Anomaly region}
    
        \addplot[
          color=black, mark=*, mark options={scale=0.7}, smooth
        ] coordinates {
          (0,0) (2,0) (4,0) (6,0) (8,0) (10,0) (12,0) (14,0)
          (16,0) (18,0) (20,0) (22,0) (24,0) (26,0) (28,5) (30,1)
          (32,4) (34,8) (36,42) (38,35) (40,59) (42,74) (44,52) (46,32)
          (48,34)
        };
        \addlegendentry{Metric}
    
        \addplot[
          only marks, mark=*, mark size=1.4pt,
          draw=red!80!black, fill=red!80!black
        ] coordinates {
          (36,42) (38,35) (40,59) (42,74) (44,52) (46,32) (48,34)
        };
        \addlegendentry{Anomaly (point)}    
      \end{axis}
    \end{tikzpicture}
    \vspace{-2.2em}
    \caption{\textbf{\emph{Gray} failure missed by existing rules and caught by \name. Count of logs matching template \logt{monit[<*>]: `<*>' memory usage <*>\% matches resource limit} for a container that later crashed.}}
    \label{fig:example-missed}
\end{figure}
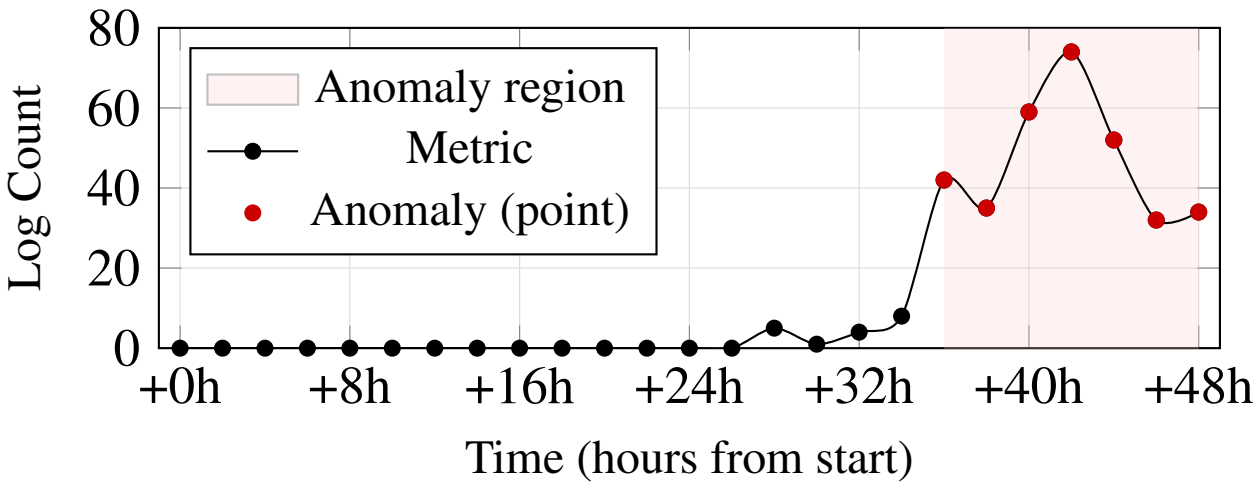

This rule matches logs reporting errors while programming the forwarding information base (FIB). It triggers only if five such events occur on the same device within 24 hours, indicating a likely hardware fault that requires servicing. Such expert-authored rules are effective because they provide transparent trigger conditions, localize faults to specific components, and are efficient to evaluate at scale.

\textbf{The challenge:}
Maintaining comprehensive rule coverage is difficult. \cloud produces logs with thousands of distinct patterns (\cref{sec:eval}), making exhaustive manual rule authoring impractical. Moreover, logs evolve continuously due to hardware refreshes, and software changes, requiring ongoing maintenance to avoid stale or obsolete rules over time.

Consequently, manually authored rules find only ``known knowns,'' leaving many critical signals undetected. As an example, \cref{fig:example-missed} illustrates a memory leak anomaly that \name detected but our existing rules missed. Although the signal was strong—spiking and persisting for 12 hours prior to the crash—it was buried among millions of other logs. \name surfaced this anomaly without requiring prior knowledge of the specific log template.

\subsection{Log anomaly detection requirements}
\label{subsec:motivation-requirements}

To be deployable at \cloud, a log anomaly detection system must satisfy four operational requirements:

\begin{enumerate}[leftmargin=*, topsep=2pt, itemsep=1pt, parsep=0pt, partopsep=0pt]
    \item \textbf{Unsupervised Discovery}: The system must detect \emph{gray failures} that elude existing monitors (e.g., \cref{fig:example-missed}). Supervised methods excel on known failures but generalize poorly to unseen events. Detection should operate without prior examples  to detect ``unknown unknowns''. 


    \item \textbf{Prioritizing Precision}: In production, false positives are far more costly than false negatives. Noisy alerts cause ``alert fatigue,'' leading operators to disable detectors and lose trust, whereas missed detections leave them no worse off than today. 

    \item \textbf{Explainable}: Operators cannot act on opaque anomaly scores. Alerts must identify the affected component, the type of deviation, and the scope of impact. The system must clearly explain \emph{why} it flagged an event.

    \item \textbf{High-Throughput}: The system must keep pace with millions of logs per second without imposing prohibitive infrastructure costs. Detection should rely on lightweight mechanisms on the critical path.
\end{enumerate}

\noindent In the next section, we survey existing log anomaly detection approaches and show why they fail to meet these constraints.

\subsection{Limits of existing anomaly detectors}
\label{subsec:motivation-related}
\newcommand{\contentProspector}{\textbf{Our Work}\\\name}

\tikzset{
  main/.style={
    rectangle, rounded corners, draw=none, very thick, fill=gray!5,
    text width=3.5cm, inner sep=2mm, align=center, font={\fontsize{9}{10}\selectfont}
  },
  category/.style={
    rectangle, rounded corners, draw=none, very thick, fill=orange!5,
    text width=1.72cm, inner sep=1.5mm, align=center, font={\fontsize{9}{10}\selectfont}
  },
  subcategory/.style={
    rectangle, rounded corners, draw=none, very thick, fill=cyan!15,
    text width=2.3cm, inner sep=1.5mm, align=center, font={\fontsize{9}{10}\selectfont}
  },
  method/.style={
    rectangle, rounded corners, draw=none, very thick, fill=orange!15,
    text width=3.3cm, inner sep=1.6mm, align=left, font={\fontsize{9}{10}\selectfont}
  },
  methodml/.style={
    rectangle, rounded corners, draw=none, very thick, fill=blue!15,
    text width=3.3cm, inner sep=1.6mm, align=left, font={\fontsize{9}{10}\selectfont}
  },
  methodstat/.style={
    rectangle, rounded corners, draw=none, very thick, fill=cyan!25,
    text width=3.3cm, inner sep=1.6mm, align=left, font={\fontsize{9}{10}\selectfont}
  },
  methodgray/.style={
    rectangle, rounded corners, draw=none, very thick, fill=gray!10,
    text width=1.5cm, inner sep=1.6mm, align=left, font={\fontsize{9}{10}\selectfont}
  },
  methodgray2/.style={
    rectangle, rounded corners, draw=none, very thick, fill=gray!10,
    text width=1.3cm, inner sep=1.6mm, align=left, font={\fontsize{9}{10}\selectfont}
  },
  methodgrayw/.style={
    rectangle, rounded corners, draw=none, very thick, fill=gray!10,
    text width=2.2cm, inner sep=1.6mm, align=left, font={\fontsize{9}{10}\selectfont}
  },
  methodpurple/.style={
    rectangle, rounded corners, draw=none, very thick, fill=purple!15,
    text width=3.3cm, inner sep=1.6mm, align=left, font={\fontsize{9}{10}\selectfont}
  },
  methodpink/.style={
    rectangle, rounded corners, draw=none, very thick, fill=red!20,
    text width=3.3cm, inner sep=1.6mm, align=left, font={\fontsize{9}{10}\selectfont}
  },
  ourwork/.style={
    rectangle, rounded corners, draw=none, very thick, fill=red!25,
    text width=2cm, inner sep=1.6mm, align=center, font={\fontsize{9}{10}\selectfont}
  },
  arrow/.style={
    ->, >=stealth, thick, rounded corners
  }
}

\begin{figure}[!t]
\centering
\begin{tikzpicture}[scale=0.77, transform shape, node distance=0.7cm and 0.5cm]

\node[main] (loganomaly) at (-2,0) {\textbf{Log Anomaly Detection}};

\node[category, below=of loganomaly, xshift=-4.4cm] (supervised) {Supervised\\ \citep{neural-log,flexlog,logllm,ocansey2025logtinyllmtinylargelanguage,cnn,ma2025logreasonerempoweringllmsexpertlike,huang2025codeadsynthesizecoderules}};
\node[category, below=of loganomaly, xshift=-2.2cm] (semisuper) {Semi-\\supervised\\ \citep{plelog,logcluster,bian}};
\node[category, below=of loganomaly, xshift=0cm] (unsupervised) {Unsupervised};
\node[category, below=of loganomaly, xshift=2.2cm] (selfsuper) {Self-\\supervised\\\citep{yamanaka2024logelectraselfsupervisedanomalydetection,llmlade}};
\node[category, below=of loganomaly, xshift=4.4cm] (misc) {Other\\\citep{log3c,luo2025alphallmenabledactivelearning,multilog}};

\node[subcategory, below=of unsupervised, xshift=-2.85cm, yshift=-0.6cm] (semanticblind) {Semantic-blind};
\node[subcategory, below=of unsupervised, xshift=2.5cm, yshift=-0.6cm] (semanticaware) {Semantic-aware};

\node[methodgrayw, below=of semanticblind, xshift=-1.2cm] (mlbased) {{ML-based}\\\citep{deeplog,xuetal2019,han2023loggptloganomalydetection,logrobust,pospieszny2025adalogadaptiveunsupervisedanomaly,chen2025k4onlineloganomaly,logflash,interpretablelogad,xformerlogad,dlog,logdiff,qllog,maddc,pca,pca2,logbert,autoencoder,csclog,lstmtempcount,fastlogad}};
\node[methodgray, below=of semanticblind, xshift=1.2cm] (rulebased0) {{Rule-based}\\\citep{invariants-mining}};

\node[methodgray2, below=of semanticaware, xshift=-2.1cm] (queryans) {Prompt-based\\\citep{llmbayesiannets,logprompt,pan2023raglogloganomalydetection,adaptivelog}};
\node[methodgray, below=of semanticaware, xshift=0cm] (rulebased1) {Rule-based};
\node[methodgray2, below=of semanticaware, xshift=2.1cm] (mlbased2) {Feature-based\\\citep{automl,lu2024tplogadunsupervisedloganomaly, loganomaly, rapid}};

\node[ourwork, below=of rulebased1, yshift=0.2cm] (prospector) {\contentProspector};


\draw (loganomaly.south) -- ++(0,-0.4cm) coordinate (branch1);
\draw[arrow] (branch1) -| (supervised.north);
\draw[arrow] (branch1) -| (unsupervised.north);
\draw[arrow] (branch1) -| (semisuper.north);
\draw[arrow] (branch1) -| (selfsuper.north);
\draw[arrow] (branch1) -| (misc.north);

\draw (unsupervised.south) -- ++(0,-0.9cm) coordinate (branch2);
\draw[arrow] (branch2) -| (semanticblind.north);
\draw[arrow] (branch2) -| (semanticaware.north);

\draw (semanticblind.south) -- ++(0,-0.4cm) coordinate (branch3);
\draw[arrow] (branch3) -| (mlbased.north);
\draw[arrow] (branch3) -| (rulebased0.north);

\draw (semanticaware.south) -- ++(0,-0.4cm) coordinate (branch4);
\draw[arrow] (branch4) -| (queryans.north);
\draw[arrow] (branch4) -- (rulebased1.north);
\draw[arrow] (branch4) -| (mlbased2.north);

\draw[arrow] (rulebased1) -- (prospector);

\end{tikzpicture}
\vspace{-0.5em}
\caption{\textbf{Related work on log anomaly detection and how \name fits into this space.}}
\label{fig:logad}
\end{figure}
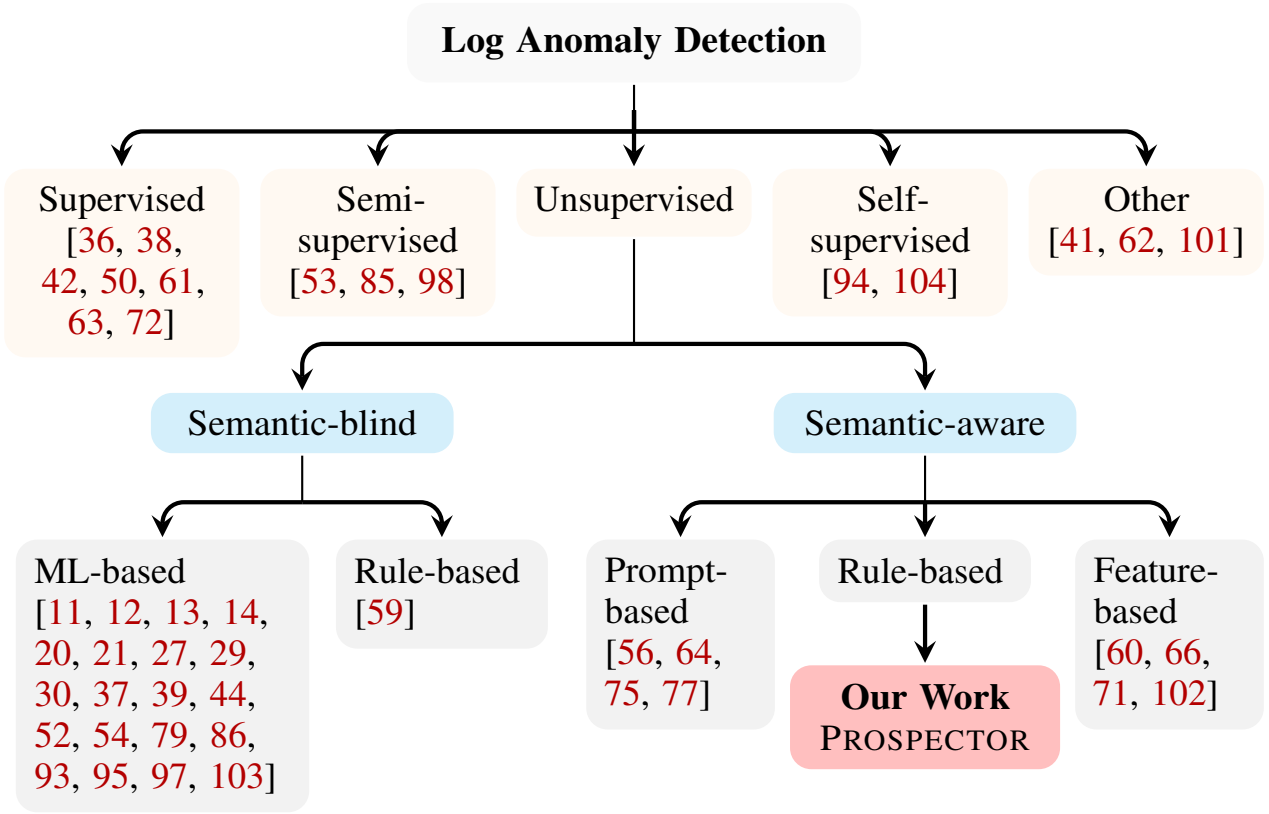

\begin{figure*}[t!]
    \centering
    \begin{tikzpicture}
        \node[] at (0,0) {\includegraphics[width=1\linewidth]{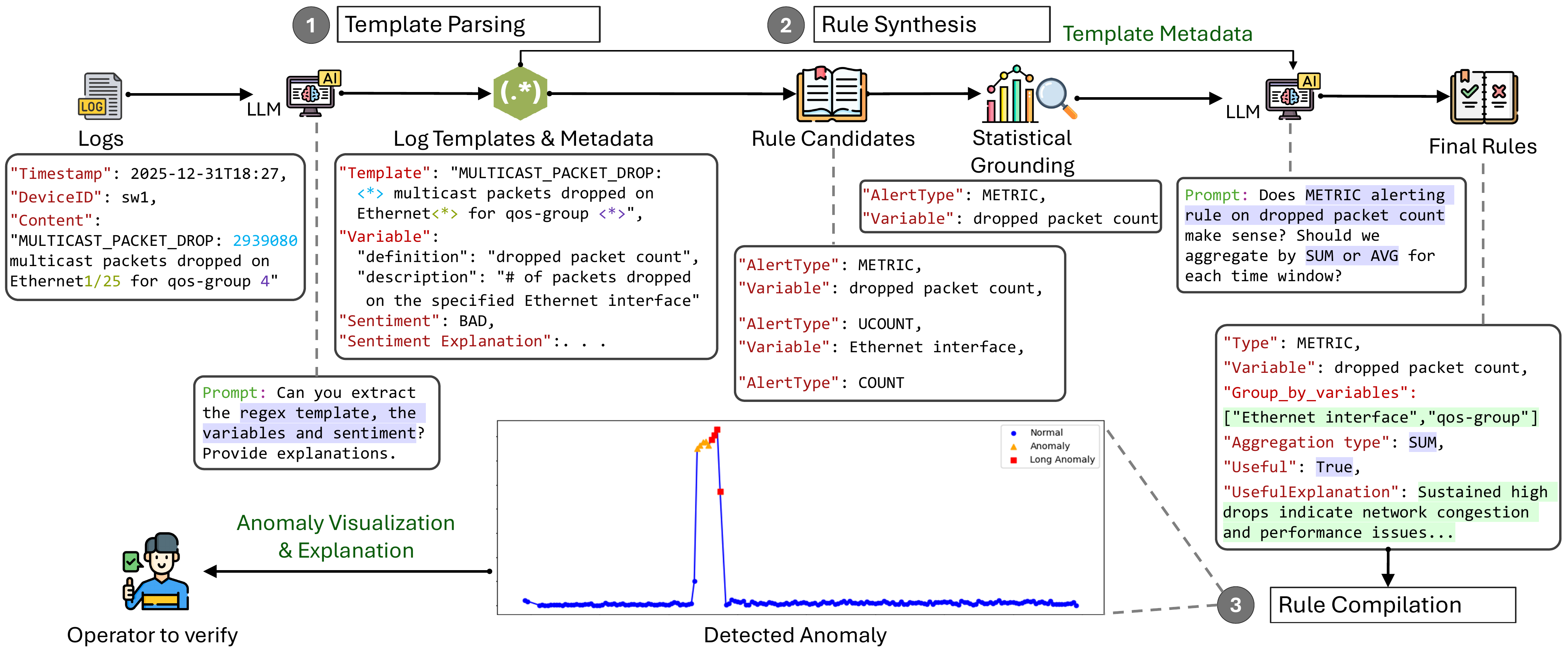}};
        \node[] at (8.0, -3.2) {\small(\cref{sec:anomaly-detection})};
        \node[] at (2.6, 3.4) {\small(\cref{subsec:learning-alerting-rules})};
        \node[] at (-2.5, 3.4) {\small(\cref{subsec:log-parsing})};
        \node[] at (0.15,-2.22){
        \begin{tikzpicture}
            \begin{axis}[
                width=0.48\linewidth,
                height=3.85cm,
                xlabel={},
                ylabel={},
                xmin=0, xmax=48,
                ymin=0, ymax=400,
            %
                xtick={0,8,16,24,32,40,48},
                ytick={0,100,200,300,400},
                xticklabels=\empty,
                yticklabels=\empty,
                tick style={draw=none},
                legend style={at={(0.98,0.95)}, anchor=north east, font=\scriptsize}, grid=both, 
                grid style={line width=.1pt, draw=gray!20},
                major grid style={line width=.2pt,draw=gray!30}, minor tick num=0,
                axis background/.style={fill=white},
            ]
            \addplot[draw=none, fill=red!20, opacity=0.25, forget plot] coordinates {
                      (11.5,0) (14.65,0) (14.65,400) (11.5,400)
                    };
                    \addlegendimage{area legend, fill=red!20, opacity=0.25, draw=none}
                    \addlegendentry{Anomaly Region}
            \addplot[
                      color=black!60, 
                      mark=*, 
                      mark options={scale=0.3}
                    ] coordinates {
            (3,66) (3.5,59)
            (4,54) (4.5,58) (5,70) (5.5,62) (6,74) (6.5,59) (7,52) (7.5,61)
            (8,68) (8.5,60) (9,54) (9.5,63) (10,55) (10.5,52) (11,50) (11.5,55)
            (12,330) (12.4,340) (12.8,365) (13.2,385) (13.6,375) (14,360) (14.5,220)
            (14.75,52) (15,56) (15.5,66) (16,60) (16.5,52)
            (17,58) (17.5,62) (18,69) (18.5,64) (19,59) (19.5,56)
            (20,63) (20.5,67) (21,61) (21.5,58) (22,70) (22.5,65)
            (23,60) (23.5,57) (24,54) (24.5,61) (25,68) (25.5,64)
            (26,56) (26.5,59) (27,66) (27.5,63) (28,58) (28.5,55)
            (29,71) (29.5,66) (30,60) (30.5,58) (31,63) (31.5,67)
            (32,61) (32.5,56) (33,65) (33.5,72) (34,69) (34.5,60)
            (35,64) (35.5,68) (36,61) (36.5,57) (37,63) (37.5,60)
            (38,69) (38.5,65) (39,61) (39.5,56) (40,64) (40.5,70)
            (41,72) (41.5,66) (42,60) (42.5,57) (43,65) (43.5,69)
            (44,62) (44.5,58) (45,64) (45.5,71) (46,63) (46.5,59)
            };
            \addlegendentry{Target Device}
            
            \addplot[
                      only marks, mark=*, mark size=1.2pt,
                      draw=red!80!black, fill=red!80!black
                    ] coordinates {
            (12,330) (12.4,340) (12.8,365)
            (13.2,385) (13.6,375) (14,360) (14.5,220)
            };
            \addlegendentry{Anomaly (point)}
            \end{axis}
            \end{tikzpicture}
        };
    \end{tikzpicture}
    \vspace{-2.2em}
    \caption{\textbf{Overview of \name's workflow, including parsing, rule synthesis, and compilation.}} 
    \label{fig:design:e2e}
\end{figure*}
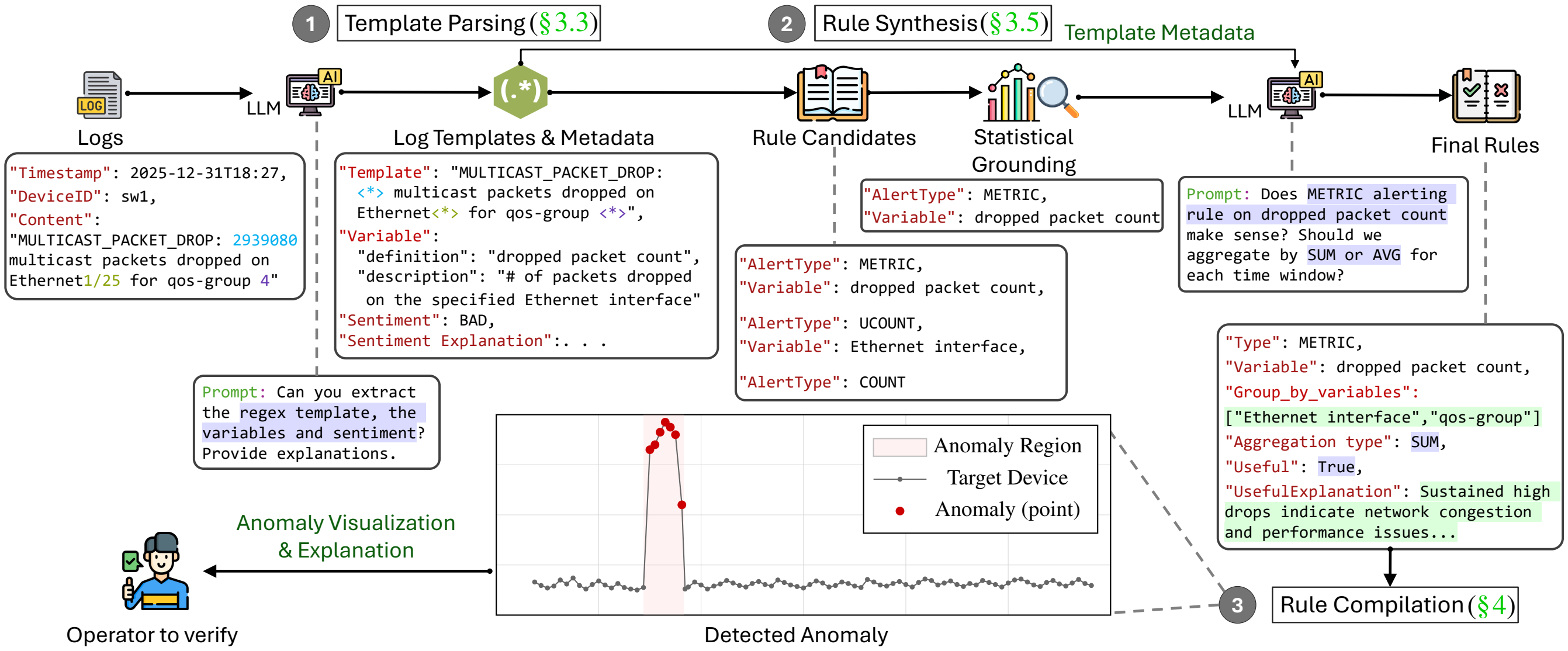

The research community has made substantial progress on log anomaly detection. We summarize representative approaches in \cref{fig:logad}. Guided by requirement~(1) in \cref{subsec:motivation-requirements}, we focus exclusively on unsupervised methods, which learn from unlabeled logs and flag deviations in new data. Common techniques include sequence models such as LSTMs~\cite{deeplog}, invariant mining~\cite{invariants-mining}, and statistical methods like PCA~\cite{pca}.

Sequence-based approaches (e.g., DeepLog~\cite{deeplog, loganomaly, plelog}) map log templates to discrete identifiers (e.g., \texttt{101} for \logt{user login succeeded}) and learn normal template sequences from historical data (e.g., \texttt{101 $\rightarrow$ 102 $\rightarrow$ 103}). At inference time, the model predicts the top-$K$ likely next templates and flags low-probability events as anomalies. In contrast, invariant mining~\cite{invariants-mining} detects violations of linear relationships among log counts, such as mismatches between ``task started'' and ``task completed'' events.

Despite these advances, existing approaches exhibit three key limitations that hinder deployment in \cloud.

\textbf{Problem 1: Semantic Gap.}
Most existing detectors lack \emph{semantic awareness} and equate \emph{novelty} with \emph{anomaly}, flagging logs solely based on statistical deviation from historical data~\cite{deeplog, rapid, invariants-mining}. As a result, these tools can misclassify rare but benign logs and find many false positives.

We illustrate this using the BlueGene (BGL) dataset~\cite{bgl}, which contains $\sim$1 year of expert-labeled logs. \cref{tab:eval-accurancy-results-public} shows the performance of DeepLog, PCA, and Invariant Mining (IM), each tuned via exhaustive hyperparameter sweeps. Even under ideal conditions, none exceeds 54\% precision, failing requirement~(2) in \cref{subsec:motivation-requirements}.



To explain this deficiency, consider the linear invariant learned by IM: $1 \times \mathrm{count}$(\logt{<*> ddr errors(s) detected and corrected}) $= 0$. This simply captures template rarity: any non-zero occurrence triggers an anomaly. Semantically, however, the log reflects a corrected error that requires no operator intervention. Methods that ignore semantic context thus generate high false positives (see \cref{fig:logad}).


\textbf{Problem 2: Explainability Gap.}
Operators must understand \emph{why} an anomaly occurred. Most ML-based detectors encode logs into high-dimensional latent vectors and output binary labels, obscuring the contributing variables or devices~\citep{ma2024practitionersexpectationsloganomaly}.
For instance, DeepLog flags unexpected template IDs based on internal LSTM states that are opaque to humans. IM reports violations like: $1 \times$ count(\logt{<*> double-hummer alignment exceptions}) $- 63845 \times$ count(\logt{ciod: Error creating node map...}) $= 0$. The coefficients appear arbitrarily derived from data rather than causally correlated, and provide little guidance for mitigation.

\textbf{Problem 3: Scalability.}
Some prior work incorporates semantics either via simple text features (e.g., embeddings, term frequency)~\cite{loganomaly} or by leveraging LLMs to interpret logs~\cite{llmbayesiannets,logprompt,pan2023raglogloganomalydetection,adaptivelog}.  
However, direct LLM use is infeasible at \cloud, which generates over 1M logs/sec (requirement~4 in \cref{subsec:motivation-requirements}). Querying an LLM per log—even in batches—is prohibitively expensive, and simpler deep learning methods still require GPU inference. LLM throughput is $\sim$100 logs/sec, four orders of magnitude slower (see \cref{sec:eval-rq3}).



\textbf{Problem 4: Direct LLM Use is Ineffective.}
Direct LLM use is also ineffective at anomaly detection. We evaluated GPT-4.1 by batching logs and prompting it to output binary anomaly labels. The method was both costly (see \cref{tab:eval-performance-cost}) and inaccurate: recall was 92\% but precision only \textbf{42\%}. The model over-indexes on negative sentiment, and lacks the global context to distinguish noise from genuine anomalies.


\subsection{Overview of \name}
\label{subsec:motivation-overview}

\name learns interpretable alerting rules directly from historical logs, without requiring manual rule authoring or runtime LLM inference. The design mirrors human workflows: they recognize recurring patterns, identify which signals matter, and encode them as rules.

\name follows the three-stage pipeline in \cref{fig:design:e2e}. First, it parses raw log messages into templates and semantic metadata using an LLM, caching results so that only new patterns require inference. Second, it synthesizes candidate alerting rules from these templates and grounds them with historical data. Finally, \name compiles validated rules into streaming database queries that execute on existing monitoring infrastructure, enabling line-rate anomaly detection without LLM or ML inference in the data path.

For each alert, \name generates a visualization and a natural-language explanation that links the anomaly to the underlying log semantics, helping operators quickly understand and diagnose the issue. 

\textbf{Assumptions:}
\name assumes that log records include timestamps, enabling time-windowed aggregation. It does not require labeled anomalies or failure annotations; instead, it learns alerting rules directly from unmodified historical logs. It also assumes that log messages are trustworthy, meaning they accurately reflect underlying system events and are not adversarially manipulated.

\section{Alerting Rules}
\label{sec:prospector}

In this section, we introduce the terminology and models for logs and templates. Building on these definitions, we formalize the anomaly detection problem and show how \name synthesizes alerting rules directly from logs.

\subsection{Logs and templates}
\label{subsec:logs-and-templates}
Logs capture discrete system state transitions and events. Each log comprises a natural language \textbf{message} and associated \textbf{metadata} (e.g., timestamp, device ID, severity). Formally, a log $\ell \in \mathcal{L}$ is a tuple $\langle \lambda, \alpha \rangle$, where $\lambda$ is a string message and $\alpha$ maps metadata keys to values. For example, the log $\langle$ \logt{neighbor 10.0.45.123 interface down}, $\{\mathrm{device} \mapsto \mathrm{sw1}\}$ $\rangle$ indicates that the event occurred on switch sw1; thus, $\alpha(\mathrm{device}) = \mathrm{sw1}$.

Although real-world systems can generate billions of logs, they typically draw from a limited set of templates $\mathcal{T}$, often corresponding to \texttt{logging.info}-style statements in source code. Each log instantiates a template by populating it with runtime state. For instance, the previous log message instantiates the template \logt{neighbor $\langle$peer$\rangle$ interface down} with parameters $\{ \mathrm{peer} \mapsto \mathrm{10.0.45.123} \}$.

A template $\tau \in \mathcal{T}$ is an interleaved sequence of constant strings $s_i$ (which may be empty, \code{""}) and parameter names $\rho_i$, written as
$\tau = s_1 \cdot \langle \rho_1 \rangle \cdot s_2 \cdot \ldots \cdot \langle \rho_{k-1} \rangle \cdot s_k$
for $k \geq 1$. When parameter names are immaterial, we write $\langle * \rangle$ for brevity. Given a log $\ell$ and a template $\tau$, we define $p = \mathrm{match}(\ell.\lambda, \tau)$ as the parameter mapping extracted by matching $\ell$ to $\tau$; if no match exists, then $p = \bot$.

\subsection{The anomaly detection problem}
\label{subsec:anomaly-detection-problem}

In practice, logs are rarely perfectly ordered due to ingestion delays, batching, reordering, and imperfectly synchronized clocks across devices and servers. To accommodate delay and reordering, we model the input as a sequence of sets of logs, denoted $\mathcal{L}_1, \ldots, \mathcal{L}_n$. Each unordered set $\mathcal{L}_i$ represents the logs collected within a specific time epoch (e.g., 5-minute windows), thereby tolerating limited reordering.

The anomaly detection output is a set of anomalies $\mathcal{A}$. Each anomaly is a tuple $\langle i, \tau, g \rangle$, where $i$ denotes the time epoch in which the anomaly occurs, $\tau$ is the log template, and $g$ is a grouping that maps metadata fields and log parameter names to concrete values. For example, the anomaly $\langle 4$, \logt{$\langle$count$\rangle$ multicast packets dropped on Ethernet$\langle$iface$\rangle$}, $\{ \mathrm{device} \mapsto \mathrm{sw1},~ \mathrm{iface} \mapsto \mathrm{1/15} \} \rangle$ indicates an anomaly in the fourth time epoch on device \texttt{sw1} at interface \texttt{Ethernet1/15}.

\subsection{Parsing logs into templates}
\label{subsec:log-parsing}
\name constructs a template set $\mathcal{T}$ from which it learns alerting rules (\cref{alg:log_parsing}). To avoid per-log LLM calls, it caches templates $\templates$ and maintains an index $\mathcal{M}_{const}$ from string constants to templates; we use an Aho--Corasick automaton~\cite{AhoCorasick1975} to find all constants in a log in a single pass.

Given an incoming log $\ell=\langle\lambda,\alpha\rangle$, the parser (i) filters via the automaton to retrieve candidates $\mathcal{T}_{cand}$ (Lines \ref{alg:query_automaton}--\ref{alg:candidate_templates}), (ii) finds the longest candidate template that matches (Line \ref{alg:longest_match}), and (iii) falls back to the LLM only when no candidate matches, treating $\ell$ as a novel log type and immediately caching/inserting the inferred template (Lines \ref{alg:llm_start}--\ref{alg:llm_end}). \cref{app:prompts} lists the prompt used. This learn-once design amortizes LLM usage and bounds total LLM calls by $\mathcal{O}(|\templates|)$.

\begin{algorithm}[t]
\caption{Iterative Log Parsing with Template Matching and LLM Fallback}
\label{alg:log_parsing}
\SetKwInOut{Input}{Input}
\SetKwInOut{Output}{Output}
\SetKwFunction{InitAuto}{InitAutomaton}
\SetKwFunction{QueryAuto}{QueryAutomaton}
\SetKwFunction{LLMInfer}{LLMInferTemplate}
\SetKwFunction{UpdateAuto}{UpdateAutomaton}

\Input{Sequence of log lines $\logs$}
\Output{Templates $\templates$ with parameters per log}

$\templates \gets \emptyset$; $\mathcal{F} \gets \InitAuto{}$; $\mathcal{M}_{const} \gets \emptyset$\;

\ForEach{$\langle \lambda, \alpha \rangle \in \logs$}{
    $C_{found} \gets \QueryAuto{$\mathcal{F}, \lambda$}$\;\label{alg:query_automaton}
    $\mathcal{T}_{cand} \gets \bigcup \{ \mathcal{M}_{const}[c] \mid c \in C_{found} \}$\;\label{alg:candidate_templates}
    $\tau_{match} \gets \text{first } \tau \in \mathcal{T}_{cand} \text{ (sorted by len) s.t. } \text{match}(\lambda, \tau) \neq \bot$\;\label{alg:longest_match}

    \If{$\tau_{match}$ \textnormal{is Null}}{
        $\tau_{match} \gets \LLMInfer{$\lambda$}$\;\label{alg:llm_start}
        $\templates \gets \templates \cup \{\tau_{match}\}$\;
        \UpdateAuto{$\mathcal{F}, \tau_{match}.\text{constants}$};
        $c_{long} \gets \max(t_{match}.\text{constants}, \text{key=len})$\;
        $\mathcal{M}_{const}[c_{long}] \gets \mathcal{M}_{const}[c_{long}] \cup \{\tau_{match}\}$\;\label{alg:llm_end}
    }
    \textbf{Output} $(\tau_{match}, \textnormal{match}(\lambda, \tau_{match}))$\;
}
\end{algorithm}

\begin{table}[t!]
  \centering
  \small
  \setlength{\tabcolsep}{8pt}
  \begin{tabular}{ll}
    \toprule
    \textbf{Metadata} & \textbf{Example values} \\
    \midrule
    \texttt{sentiment} & \texttt{\{VERYGOOD,GOOD,NEUTRAL,BAD,VERYBAD\}} \\
    \texttt{severity}  & \texttt{\{INFO,WARN,ERROR,FATAL\}} \\
    \texttt{var\_name} & \texttt{switch\_interface} \\
    \texttt{var\_descr} & \texttt{name of interface dropping packets} \\
    \bottomrule
  \end{tabular}
  \vspace{-1em}
  \caption{\textbf{LLM-inferred metadata for log templates.}}
  \label{tab:inferred-metadata}
\end{table}

After discovery, \name also queries the LLM to infer auxiliary metadata per template (e.g., variable semantics, sentiment, severity) to support rule synthesis and anomaly-detector tuning (\cref{sec:anomaly-detection}); \cref{tab:inferred-metadata} provides examples.

\subsection{Alerting rules, syntax, and semantics}
\label{subsec:alerting-rules-syntax-semantics}
While many alerting rules are possible, we focus on the top four common types from our survey of operator practices and industry tools~\cite{datadog, prometheus, google-sre, azure-monitor-alerts, splunk-alerts, grafana-alerts, newrelic-alerts}---\emph{count}, \emph{unique count}, \emph{metric}, and \emph{critical}. We summarize these rule types in \cref{tab:alerting-rule-types}.
The other rules are mostly composites or domain-specific variants of these common types.
Note that \name is designed to be general and modular. Extending it to support additional rule types requires only adding a new signal or detection predicate (defined as below) within the existing framework.

\begin{table}[t]
  \centering
  \setlength{\tabcolsep}{3pt}
  \begin{tabular}{ll}
    \toprule
    \textbf{Alert Rule} & \textbf{Rule meaning} \\
    \midrule
    
    \textbf{critical}($\tau$) & Report logs matching $\tau$ immediately. \\
    \multicolumn{2}{l}{\logt{kernel panic: generating core dump}} \\
    \hdashline[1pt/1pt]
    
    \textbf{metric}($\tau$, $\rho$, agg) & Track the aggregated metric $\rho$ for $\tau$. \\
    \multicolumn{2}{l}{\logt{<*> multicast packets dropped on Ethernet<*>}} \\
    \hdashline[1pt/1pt]
    
    \textbf{count}($\tau$) & Track the log frequency for $\tau$. \\
    \multicolumn{2}{l}{\logt{unable to read redis reply}} \\
    \hdashline[1pt/1pt]
    
    \textbf{ucount}($\tau$, $\rho$) & Track the set of unique values for $\rho$. \\
    \multicolumn{2}{l}{\logt{HTTP 404 for user with IP address <*>}} \\
    
    \bottomrule
  \end{tabular}
  \caption{\textbf{Examples of \name's four rule types.}}
  \label{tab:alerting-rule-types}
\end{table}

\textbf{Alerting rules and semantics.}
\cref{fig:alert-syntax} defines the grammar for alerting rules. An alerting rule $r$ matches logs to a template $\tau$, groups the matching logs by parameters and metadata $\{\rho_1,\ldots,\rho_n\}$, and applies a monitor $m$ to each resulting log stream to detect anomalies. For example, the rule
%
{\setlength{\abovedisplayskip}{4pt}
 \setlength{\belowdisplayskip}{4pt}
\[
\begin{aligned}
  & \mathrm{match}~ \text{\logt{detected $\langle$count$\rangle$ packets dropped on $\langle$iface$\rangle$}} \\
  & \qquad \mathrm{by}~ \{ \mathrm{device}, \mathrm{iface} \} \rhd \mathrm{metric}(\mathrm{count}, \mathrm{sum})
\end{aligned}
\]
}
groups packet-drop logs by device and interface, sums the \texttt{count} parameter per time window, and flags interfaces whose packet loss deviates greatly from baseline behavior.

To formalize execution, we express each alerting rule as three data transformations over the input log stream $\mathcal{L}_1, \dots, \mathcal{L}_T$. Let the rule $r = (\mathrm{match}~\tau~\mathrm{by}~K \rhd m)$.

{\setlength{\abovedisplayskip}{3pt}
 \setlength{\belowdisplayskip}{3pt}
 \setlength{\abovedisplayshortskip}{2pt}
 \setlength{\belowdisplayshortskip}{2pt}
\begin{enumerate}[leftmargin=*]
    \item \textbf{Partition:} We filter logs matching $\tau$ and partition them into substreams according to $K$. Let $g$ represent a specific assignment of values to $K$ (e.g., $g=\{\mathrm{device} \mapsto \mathrm{sw1}\}$. The substream for group $g$ at time $t$ is the set:
    $$S_t^{(g)} = \{ \ell \in \mathcal{L}_t \mid p = \mathrm{match}(\ell.\lambda, \tau) \land p \neq \bot \land g = (p \cup \alpha) \vert_K \}$$
    where $(p \cup \alpha) \vert_K$ selects the parameters and metadata specified by $K$, such as $\{\mathrm{device} \mapsto \mathrm{sw1},~ \mathrm{iface} \mapsto \mathrm{eth1}\}$.
    
    \item \textbf{Signal Extraction:} For every group $g$, we map the sequence of log sets $S_1^{(g)}, \dots, S_T^{(g)}$ to a numerical time series $X^{(g)} = \langle x_1, \dots, x_T \rangle$. The calculation of $x_t$ depends on the specific monitor type (defined below).

    \item \textbf{Detection:} The monitor $m$ evaluates each time series $X^{(g)}$ and emits anomalies as time--group pairs:
    $$\mathcal{A} = \{ \langle t, g \rangle \mid t \in m(X^{(g)}) \}.$$
\end{enumerate}
}

We now specify how each monitor type extracts signals and detects anomalies.

\begin{figure}[t]
  \centering
  \setlength{\tabcolsep}{3pt}
  \begin{tabular}{lclr}
    $r$ & ::= &  $\mathrm{match}~ \tau ~\mathrm{by}~ \{\rho_1, \ldots, \rho_n\} \rhd m$  & \textit{alerting rule} \\
    $m$ & ::= &  $\mathrm{critical}$                      & \textit{critical monitor} \\
        & $\mid$ & $\mathrm{metric}(\rho, \mathrm{agg})$  & \textit{metric monitor} \\
        & $\mid$ & $\mathrm{count}$                       & \textit{count monitor} \\
        & $\mid$ & $\mathrm{ucount}(\rho)$                & \textit{unq-count monitor} \\
    $agg$ & ::= &  $\mathrm{sum} \mid \mathrm{avg} \mid \mathrm{max} \mid \mathrm{min}$  & \textit{aggregation type} \\
  \end{tabular}
  \caption{\textbf{Syntax for \name's alerting rules.}}
  \label{fig:alert-syntax}
\end{figure}

\textbf{Critical Monitor.}
This monitor flags any occurrence of log templates that indicate unrecoverable failures (e.g., panics or fatal exceptions). Because such events should not occur, the signal equals the log count, $x_t = |S_t^{(g)}|$, and the monitor reports any non-zero interval:
$m_{\mathrm{crit}}(X) = \{ t \mid x_t \ge 1 \}.$

\textbf{Statistical monitors.}
The remaining monitors rely on statistical anomaly detection and differ only in signal extraction. After constructing a time series $X$, each monitor applies any anomaly detector $\mathrm{ad}(X)$ (see \cref{sec:anomaly-detection}) to identify outliers:
$m_{\mathrm{stat}}(X) = \mathrm{ad}(X).$

\begin{itemize}[leftmargin=*]
    \item \textbf{Metric:} This rule monitors the aggregate value of a numerical parameter $\rho$ in the template (e.g., sum of packet drops). We compute the signal by simply applying the aggregation function over parameters:
    $x_t = \mathrm{agg}(\{ \ell.\alpha(\rho) \mid \ell \in S_t^{(g)} \})$

    \item \textbf{Count:} This rule tracks log frequency or count. The signal is simply the number of logs in the window:
    $x_t = | S_t^{(g)} |$

    \item \textbf{Unique count (ucount):} Tracks number of unique values for a parameter $\rho$ (e.g., number of unique users experiencing a failure):
    $x_t = | \{ \ell.\alpha(\rho) \mid \ell \in S_t^{(g)} \} |$
\end{itemize}

\subsection{Learning alerting rules}
\label{subsec:learning-alerting-rules}

The previous section defined the syntax and semantics of alerting rules in \name. We now address how to learn effective rule instances directly from logs. We decompose this task into three stages.

\textbf{Rule Synthesis}
For every rule type, we process each template $\tau$ with its parameters $\rho$ (if required by the rule) and provide them to the LLM along with a description of the rule type and in-context examples. This procedure is executed independently for each template and is re-run whenever a new template is observed, to include its corresponding rules and enable adaptation to evolving logs. The model evaluates whether a given instantiation (e.g., a metric rule on \texttt{packet\_loss}) expresses a meaningful signal, independent of specific numerical thresholds. To support operator review, we also require the model to justify its decision.\footnote{\name uses LLMs at several intermediate stages of anomaly detection. We list a few prompts in \cref{app:prompts}.}

\textbf{Statistical Grounding}
Operational data should corroborate semantic inference. LLMs may, for example, misclassify an IP address as a numerical parameter. To avoid spurious alerts, we apply \emph{Statistical Grounding} by validating each candidate rule against historical data. If the empirical distribution contradicts the inferred semantics (e.g., a ``critical'' error appearing in 90\% of time windows), we discard the rule. This step ensures that \name synthesizes only rules that remain viable in deployment.

\textit{Critical rule:}
we assume that unrecoverable failures occur infrequently; otherwise, the system would always be failing. 
Thus, we eliminate templates $\tau$ whose matching logs occur in more than $P$ percent of time intervals (typically $P<1\%$).

\textit{Metric rule:}
For metric rules, we keep only template parameters $\parameter$ whose historical values are consistently numeric.

\textit{Other rules:}
For Count and Unique count rules, we apply no grounding and pass all candidates to the next stage.

\textbf{Parameter inference}
Beyond selecting suitable rules, \name infers rule-specific details, including optional grouping parameters and metadata fields $\{\rho_1, \ldots, \rho_n\}$. These groupings partition logs by parameter values (e.g., host ID, user ID, or process name) and expose localized anomalies that would otherwise be obscured in aggregate logs. In parallel, the LLM selects rule-specific configuration parameters, such as the appropriate aggregation function (e.g., \texttt{AVG} for \texttt{fan\_speed} and \texttt{SUM} for \texttt{packet\_drops}).

\section{Anomaly Detection}
\label{sec:anomaly-detection}

Anomaly detection (AD) for system logs is challenging due to stochastic signals and the semantic diversity of log events. 
A single detection algorithm rarely suffices; data streams have distinct long-term linear trends, seasonality, or high-frequency noise, which confound any universal thresholding method. 
Context defines what constitutes an ``anomaly.'' 
For an error log, a sudden spike is anomalous (negative sentiment), whereas for a throughput log, a sudden drop is concerning (positive sentiment).

Building on this observation, \name uses a modular detection architecture guided by LLM-inferred template semantics. 
Instead of a monolithic detector, we decompose anomaly detection into a set of primitives (\cref{tab:anomaly-detection-stages}). 
The system assembles and parameterizes these primitives using per-template log information inferred by the LLM (see \cref{subsec:log-parsing}).

\subsection{Semantic-aware AD pipeline}
\label{subsec:composite-pipeline}

\name builds on an existing bag of anomaly-detection primitives rather than introducing a new detection algorithm from scratch. Its key contribution is to use LLM-inferred log semantics to configure and compose these standard tools in a fixed pipeline. Concretely, the LLM determines the anomaly \emph{direction} of interest (e.g., spike or dip) and the desired \emph{severity}, which are then translated into runtime thresholds such as minimum absolute and relative change.

At a high level, the pipeline first normalizes the time series to reduce artifacts from periodic or systematic structure, then applies a small ensemble of existing robust point detectors (e.g., \texttt{tukey()}, \texttt{isolation\_forest()}, see more details in \S\ref{append:ad_details} and \cref{tab:anomaly-detection-stages}), and finally performs semantic-aware filtering and aggregation. The semantic layer controls how sensitive the pipeline should be for different log types: high-severity templates are checked with stricter thresholds, while benign or noisy templates require larger deviations before being flagged. Nearby anomalies are further merged into event windows to reduce alert fatigue. In this way, \name reuses existing anomaly-detection tools, but makes them more selective and operationally useful by grounding their configuration in log semantics.

\subsection{Spatial correlation score}
\label{subsec:alert-suppression}

The pipeline in \cref{subsec:composite-pipeline} detects per-resource temporal deviations, but it does not contextualize them against peer behavior. Spatial correlation adds this context and materially reduces false positives: meaningful anomalies often concentrate in time or space. We distinguish three common patterns:

\begin{itemize}[leftmargin=*, topsep=2pt, itemsep=1pt, parsep=0pt, partopsep=0pt]
    \item \textbf{Single Outlier:} An anomaly that occurs for a single resource may be legitimate and specific to that resource (see \cref{fig:fan-speed-example}).

    \item \textbf{Random Outliers:} If anomalies occur frequently on different resources but appear randomly distributed in time, they are likely normal system behavior.
    
    \item \textbf{Synchronized Outliers:} When multiple resources exhibit anomalies simultaneously, it is unlikely to be coincidental and they may share a root cause.
\end{itemize}

To formalize these intuitions, we allow operators to define a ``cohort'' to identify peer resources for comparison. A cohort consists of a subset of the log metadata fields $\alpha$. For example, a device's cohort may include all switches that share the same \texttt{datacenter} field.

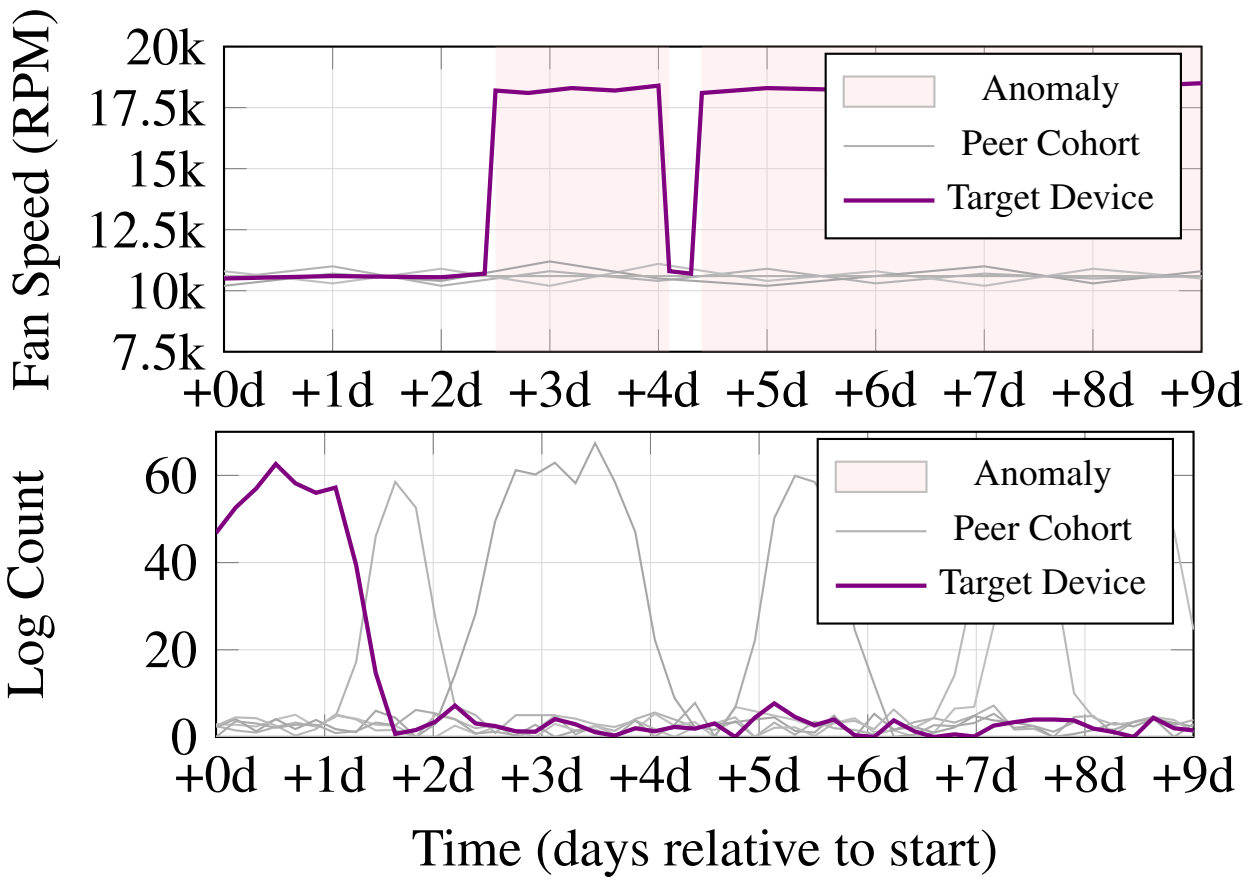
\begin{figure}[t]
    \centering
    \begin{tikzpicture}
      \begin{axis}[
        width=0.95\linewidth,
        height=3.6cm,
        ylabel={Fan Speed (RPM)},
        xmin=0,
        xmax=9,
        ymin=7500,
        ymax=20000,
        xtick={0,1,2,3,4,5,6,7,8,9},
        xticklabels={+0d, +1d, +2d, +3d, +4d, +5d, +6d, +7d, +8d, +9d},
        tick label style={font=\normalsize},
        label style={font=\normalsize},
        ytick={7500, 10000, 12500, 15000, 17500, 20000},
        yticklabels={7.5k, 10k, 12.5k, 15k, 17.5k, 20k},
        scaled y ticks=false,
        legend style={at={(0.98,0.98)}, anchor=north east, font=\scriptsize},
        grid=both,
        grid style={line width=.1pt, draw=gray!20},
        major grid style={line width=.2pt,draw=gray!30},
        minor tick num=0,
        ylabel shift=-2pt,
      ]   
        \addplot[draw=none, fill=red!20, opacity=0.25, forget plot] coordinates {
          (2.5,7500) (4.1,7500) (4.1,20000) (2.5,20000)
        };
        \addplot[draw=none, fill=red!20, opacity=0.25, forget plot] coordinates {
          (4.4,7500) (9,7500) (9,20000) (4.4,20000)
        };
        
        \addlegendimage{area legend, fill=red!20, opacity=0.25, draw=none}
        \addlegendentry{Anomaly}
   
        \pgfmathsetseed{42}
        \addplot[color=gray!60, thin, forget plot] coordinates {
            (0, 10500) (1, 11000) (2, 10200) (3, 10800) (4, 10400) 
            (5, 10900) (6, 10300) (7, 10700) (8, 10500) (9, 10600)
        };
        \addplot[color=gray!50, thin, forget plot] coordinates {
            (0, 10800) (1, 10300) (2, 10900) (3, 10200) (4, 11100) 
            (5, 10400) (6, 10800) (7, 10200) (8, 10900) (9, 10500)
        };
        \addplot[color=gray!70, thin, forget plot] coordinates {
            (0, 10200) (1, 10700) (2, 10400) (3, 11200) (4, 10500) 
            (5, 10200) (6, 10600) (7, 11000) (8, 10300) (9, 10800)
        };
        \addplot[color=gray!60, thin] coordinates {
            (0, 10600) (1, 10600) (9, 10600) 
        };
        \addlegendentry{Peer Cohort}

        \addplot[
          color=violet, thick, sharp plot, mark=none
        ] coordinates {
          (0.0, 10500) (1.0, 10600) (2.0, 10550) (2.4, 10700)
          (2.5, 18200)
          (2.8, 18100) (3.2, 18300) (3.6, 18200) (4.0, 18400)
          (4.1, 10800)
          (4.3, 10700)
          (4.4, 18100)
          (5.0, 18300) (6.0, 18200) (7.0, 18400) (8.0, 18300) (9.0, 18500)
        };
        \addlegendentry{Target Device}
           
      \end{axis}
    \end{tikzpicture}
    \vspace{.3em}
    \begin{tikzpicture}
      \begin{axis}[
        width=0.95\linewidth,
        height=3.6cm,
        xlabel={Time (days relative to start)},
        ylabel={Log Count},
        xmin=0,
        xmax=9,
        ymin=0,
        ymax=70,
        xtick={0,1,2,3,4,5,6,7,8,9},
        xticklabels={+0d, +1d, +2d, +3d, +4d, +5d, +6d, +7d, +8d, +9d},
        tick label style={font=\normalsize},
        label style={font=\normalsize},
        ytick={0, 20, 40, 60},
        scaled y ticks=false,
        legend style={at={(0.98,0.98)}, anchor=north east, font=\scriptsize},
        grid=both,
        grid style={line width=.1pt, draw=gray!20},
        major grid style={line width=.2pt,draw=gray!30},
        minor tick num=0,
        ylabel shift=10pt,
      ]   
        
        \addlegendimage{area legend, fill=red!20, opacity=0.25, draw=none}
        \addlegendentry{Anomaly}
        
        \addplot[color=gray!60, thin, forget plot] coordinates {
          (0.00,2.5) (0.18,1.5) (0.37,1.0) (0.55,2.3) (0.73,3.3) (0.92,2.4) (1.10,4.6) (1.29,17.2) (1.47,46.0) (1.65,58.5) (1.84,52.6) (2.02,27.2) (2.20,7.1) (2.39,5.0) (2.57,0.9) (2.76,5.0) (2.94,5.0) (3.12,5.0) (3.31,0.6) (3.49,2.5) (3.67,1.4) (3.86,4.1) (4.04,5.6) (4.22,4.0) (4.41,2.3) (4.59,1.6) (4.78,3.6) (4.96,0.0) (5.14,3.3) (5.33,0.5) (5.51,3.5) (5.69,2.0) (5.88,1.6) (6.06,0.6) (6.24,1.6) (6.43,3.4) (6.61,4.3) (6.80,3.3) (6.98,4.9) (7.16,7.2) (7.35,1.7) (7.53,1.9) (7.71,0.0) (7.90,4.6) (8.08,4.8) (8.27,0.6) (8.45,3.5) (8.63,4.6) (8.82,2.7) (9.00,3.9)
        };
        
        \addplot[color=gray!50, thin, forget plot] coordinates {
          (0.00,2.9) (0.18,2.8) (0.37,2.4) (0.55,4.0) (0.73,5.1) (0.92,2.3) (1.10,4.9) (1.29,4.2) (1.47,2.8) (1.65,2.6) (1.84,0.1) (2.02,0.0) (2.20,2.6) (2.39,0.7) (2.57,2.2) (2.76,1.3) (2.94,0.0) (3.12,3.0) (3.31,1.5) (3.49,2.5) (3.67,0.6) (3.86,1.7) (4.04,5.3) (4.22,2.6) (4.41,3.4) (4.59,0.0) (4.78,6.9) (4.96,5.9) (5.14,4.9) (5.33,3.9) (5.51,2.3) (5.69,3.2) (5.88,4.3) (6.06,1.1) (6.24,1.5) (6.43,0.0) (6.61,1.0) (6.80,6.5) (6.98,6.9) (7.16,25.6) (7.35,50.7) (7.53,52.6) (7.71,56.0) (7.90,58.6) (8.08,58.7) (8.27,66.7) (8.45,61.9) (8.63,60.3) (8.82,47.3) (9.00,24.6)
        };
        
        \addplot[color=gray!70, thin, forget plot] coordinates {
          (0.00,2.3) (0.18,4.1) (0.37,1.3) (0.55,4.1) (0.73,1.8) (0.92,3.9) (1.10,1.8) (1.29,1.1) (1.47,6.0) (1.65,4.4) (1.84,0.0) (2.02,3.0) (2.20,14.3) (2.39,28.3) (2.57,49.5) (2.76,61.2) (2.94,60.2) (3.12,62.9) (3.31,58.2) (3.49,67.4) (3.67,58.6) (3.86,47.0) (4.04,22.3) (4.22,9.0) (4.41,2.2) (4.59,2.8) (4.78,3.4) (4.96,4.0) (5.14,4.5) (5.33,1.4) (5.51,1.0) (5.69,4.9) (5.88,0.0) (6.06,5.3) (6.24,1.7) (6.43,2.3) (6.61,1.0) (6.80,2.2) (6.98,4.8) (7.16,3.8) (7.35,3.3) (7.53,2.5) (7.71,0.0) (7.90,0.7) (8.08,1.6) (8.27,3.2) (8.45,2.4) (8.63,4.2) (8.82,3.2) (9.00,2.4)
        };
        
        \addplot[color=gray!55, thin, forget plot] coordinates {
          (0.00,2.6) (0.18,4.5) (0.37,4.3) (0.55,2.6) (0.73,0.3) (0.92,1.8) (1.10,5.2) (1.29,4.0) (1.47,1.5) (1.65,1.6) (1.84,0.0) (2.02,5.1) (2.20,4.0) (2.39,2.0) (2.57,2.7) (2.76,0.0) (2.94,1.4) (3.12,4.9) (3.31,4.2) (3.49,2.9) (3.67,2.3) (3.86,3.8) (4.04,1.8) (4.22,0.0) (4.41,2.3) (4.59,3.1) (4.78,4.5) (4.96,0.0) (5.14,2.1) (5.33,2.2) (5.51,0.2) (5.69,3.2) (5.88,3.7) (6.06,1.8) (6.24,6.3) (6.43,2.1) (6.61,4.4) (6.80,14.2) (6.98,35.1) (7.16,57.1) (7.35,55.7) (7.53,54.9) (7.71,38.0) (7.90,10.0) (8.08,4.4) (8.27,2.8) (8.45,3.4) (8.63,4.6) (8.82,3.9) (9.00,1.1)
        };
        
        \addplot[color=gray!65, thin, forget plot] coordinates {
          (0.00,0.0) (0.18,3.6) (0.37,3.1) (0.55,2.1) (0.73,2.8) (0.92,2.8) (1.10,0.9) (1.29,1.3) (1.47,3.3) (1.65,2.7) (1.84,6.2) (2.02,5.4) (2.20,4.1) (2.39,0.8) (2.57,1.2) (2.76,0.4) (2.94,2.8) (3.12,0.0) (3.31,1.4) (3.49,1.7) (3.67,0.0) (3.86,3.8) (4.04,0.1) (4.22,2.8) (4.41,7.8) (4.59,0.1) (4.78,6.7) (4.96,22.0) (5.14,50.2) (5.33,59.9) (5.51,58.5) (5.69,51.7) (5.88,24.6) (6.06,12.1) (6.24,0.0) (6.43,0.5) (6.61,2.7) (6.80,2.5) (6.98,3.2) (7.16,5.3) (7.35,2.1) (7.53,2.5) (7.71,1.2) (7.90,3.4) (8.08,1.7) (8.27,1.7) (8.45,3.4) (8.63,4.3) (8.82,0.0) (9.00,3.0)
        };
        
        \addplot[color=gray!60, thin] coordinates {
            (0, 0) (1, 0) (9, 0) 
        };
        \addlegendentry{Peer Cohort}

        \addplot[
          color=violet, thick, sharp plot, mark=none
        ] coordinates {
          (0.00,46.8) (0.18,52.6) (0.37,57.0) (0.55,62.6) (0.73,58.2) (0.92,56.0) (1.10,57.2) (1.29,39.4) (1.47,14.7) (1.65,0.7) (1.84,1.6) (2.02,3.5) (2.20,7.2) (2.39,3.1) (2.57,2.5) (2.76,1.3) (2.94,1.2) (3.12,4.1) (3.31,2.9) (3.49,1.1) (3.67,0.3) (3.86,2.0) (4.04,1.3) (4.22,2.3) (4.41,1.9) (4.59,3.1) (4.78,0.0) (4.96,4.4) (5.14,7.7) (5.33,4.6) (5.51,2.7) (5.69,4.0) (5.88,0.4) (6.06,0.0) (6.24,3.8) (6.43,1.3) (6.61,0.0) (6.80,0.6) (6.98,0.1) (7.16,2.6) (7.35,3.4) (7.53,4.0) (7.71,4.0) (7.90,3.8) (8.08,1.9) (8.27,1.1) (8.45,0.0) (8.63,4.4) (8.82,2.0) (9.00,1.5)
        };
        \addlegendentry{Target Device}
            
      \end{axis}
    \end{tikzpicture}
    \vspace{-1.6em}
    \caption{\textbf{(Top): Fan speed from \logt{pmon\#sensord: <*>RPM}. Target device (purple) is anomalous relative to its cohort (gray), $S$ is high. One device's first fan failure caused another to spin faster. (Bottom): Count of \logt{<*>run entries have timed out in queue<*>}. Both target and cohort devices show random transient spikes, $S$ is low.}}
    \label{fig:fan-speed-example}
\end{figure}

\textbf{Suppressing Alerts}
To prioritize true outliers, \name favors anomalies ``concentrated'' in time or space and suppresses random noise. We  use a regression model to calculate a spatial correlation score $\mathcal{S} \in [0, 1]$ for each alert based on two simple properties:
\begin{enumerate}[leftmargin=*, topsep=4pt, itemsep=1pt, parsep=0pt, partopsep=0pt]
    \item \textbf{Population ($P$):} The number of unique resources that report an anomaly.
    \item \textbf{Concentration ($C$):} The ratio of the maximum number of resources experiencing an anomaly simultaneously (in any time window) to the population.
\end{enumerate}

To quantify this intuition, we require a scoring function with several key properties: (1) it should saturate at high confidence when many resources fail simultaneously ($C \to 1$, $P$ large), (2) it should decay rapidly when anomalies are diluted across time ($C \to 0$), and (3) it should be sensitive to the absolute number of affected resources, not just percentages.

Intuitively, confidence should scale non-linearly with $P$ and $C$ since even modest dilution in concentration typically indicates noise. Accordingly, \name uses a saturating power law to compute spatial correlation score $\mathcal{S} \in [0, 1]$:
\vspace{-0.4\baselineskip}
\begin{equation*}
\mathcal{S} = 1 - \exp\!\left( -k \cdot P^{\beta} \cdot C^{\gamma} \right)
\end{equation*}
\vspace{-0.1\baselineskip}
where $k > 0$, $\beta > 0$, and $\gamma > 0$ are fitted coefficients. This form encodes our requirements: as $C \to 1$ or $P$ grows large, the exponential term vanishes and $\mathcal{S} \to 1$ (high confidence). Conversely, as $C \to 0$, $\mathcal{S}$ decays rapidly toward zero. The negative exponent on $P$ penalizes alerts scattered across many resources, while the positive exponent on $C$ rewards temporal concentration.

To fit these coefficients, we construct a small calibration dataset with  labeled $(P, C)$ pairs from historical alerts, assigning target scores based on operator feedback.
We suppress alerts whose spatial correlation falls below an operator-set threshold (typically $\mathcal{S} < 0.7$).

\subsection{Rule compilation}
\label{sec:query_compilation}
\begin{figure}[t]
    \centering  
    \includegraphics[width=\columnwidth]{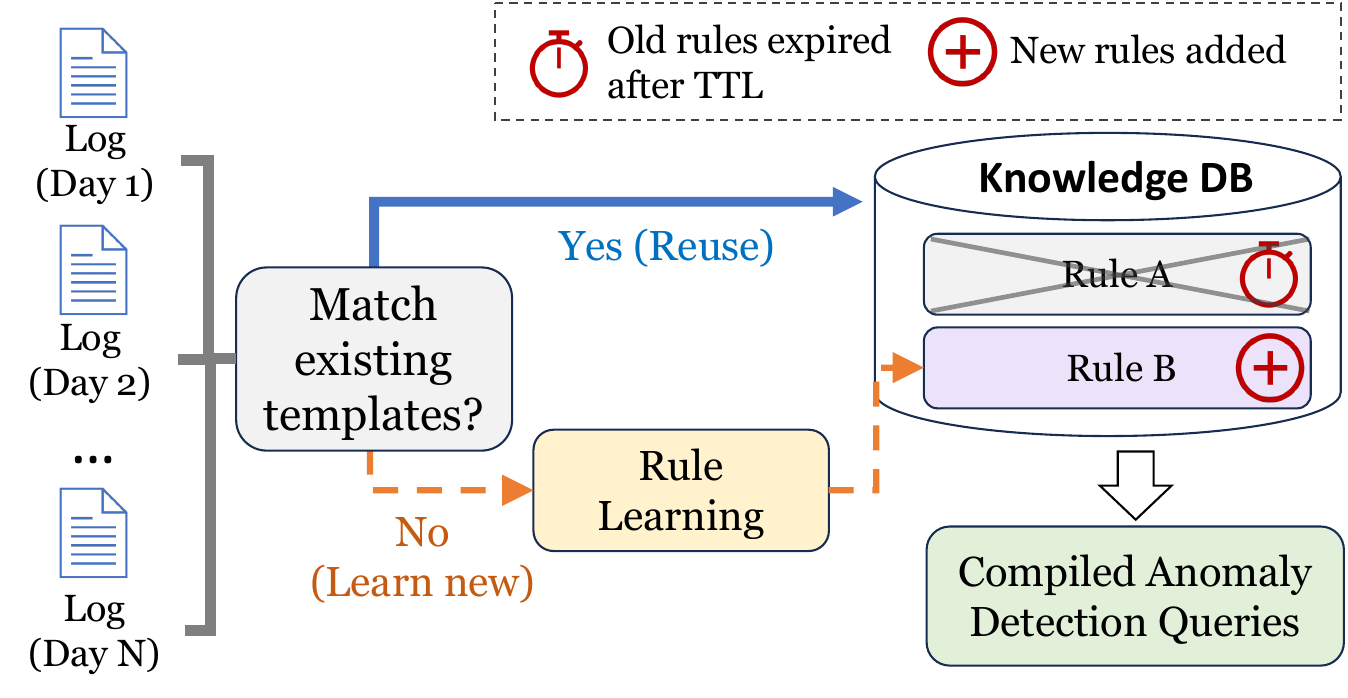}
    \vspace{-2em}
    \caption{\textbf{\name update the pipeline incrementally over time, adapt to evolving logs.}}
    \label{fig:rule_evolve}
\end{figure}

\name compiles alerting rules into optimized database queries for the underlying streaming data engine. The compiler maps detection primitives directly into query logic using native support for vectorized execution and windowing. 
\cref{lst:multicast-query} shows an example of a generated query in Kusto Query Language (KQL, an expressive query language~\cite{kusto}).
This design avoids data transfer to external inference services and scales through the engine's distributed execution. Although our primary implementation targets cloud-scale deployments, \name also has a local runtime (at a resource) for environments where centralized aggregation is impractical.

\textbf{Adaptation to Evolving Logs} \name updates the pipeline incrementally over time rather than re-learning everything from scratch. Log parsing and template induction run on a time-based trigger (e.g., daily), and cached templates allow the system to quickly reach a steady state where expensive inference is needed only for newly observed templates. The same compute-once, reuse-repeatedly design applies to rule synthesis: after statistical grounding, the LLM validates only new candidate alerts, and the resulting rules are serialized and reused by the online detection stage. This keeps the recurring cost low, since LLM inference is paid primarily when the system encounters genuinely new log patterns.

This design also naturally handles evolving logs. As systems change, \name incorporates new templates and alert rules as they appear, while preventing stale knowledge from accumulating indefinitely. To do so, learned templates and rules expire after a configurable period (e.g., one month), after which \name re-learns the patterns that still persist. In this way, \name continuously adapts to emerging behaviors while phasing out outdated ones (\cref{fig:rule_evolve}).

\section{Experiments}
\label{sec:eval}

We evaluate \name’s ability to generate high-precision, interpretable alerting rules that execute efficiently at scale. To this end, we study four research questions:

\begin{itemize}[leftmargin=*, topsep=2pt, itemsep=1pt, parsep=0pt, partopsep=0pt]

    \item \textbf{RQ1 (Case Study):} Is \name useful, and do its rules and explanations align with expert intuition?

    \item \textbf{RQ2 (Detection Accuracy):} Does \name improve precision and recall over existing unsupervised baselines? We further examine performance across distinct rule types.

    \item \textbf{RQ3 (Ablation):} How do statistical grounding, rule synthesis, AD tuning and spatial correlation affect accuracy?

    \item \textbf{RQ4 (Scalability \& Cost):} Does \name achieve the latency and cost profile required for production?

    \item \textbf{RQ5 (Sensitivity Analysis):} Does \name stay robust under different parameters and LLMs?

\end{itemize}

\subsection{Baselines}
\label{subsec:eval-baselines}

We evaluate \name against four representative unsupervised AD methods, each exemplifying a distinct modeling paradigm (deep learning, classical ML, statistical rule learning, and LLMs). \cref{fig:logad} situates these baselines in the log anomaly detection landscape. For each baseline, we sweep parameters and report the best-performing setting (\cref{app:bgl}).

\textbf{DeepLog~\cite{deeplog}.} 
We use the official implementation~\cite{deeplog-implementation} with the default architecture, sequence length of 20, and 10 training epochs. To ensure consistency across baselines, we train on logs without label filtering\footnote{While the original work trains only on ``normal'' logs, we assume labels remain unknown for all baselines.}. We vary the training fraction from 5\% to 80\% using chronological splits and mark a window anomalous if it contains any anomalous log.

\textbf{Principal Component Analysis (PCA)~\cite{pca}} follows prior work. We aggregate template counts across machines into a matrix $X \in \mathbb{R}^{T \times N}$, standardize features to zero mean and unit variance, and retain components explaining a fraction $r$ of the variance. At inference, we project each window onto this subspace and label it anomalous when the reconstruction error exceeds a threshold.

\textbf{Invariants Mining~\cite{invariants-mining}} (IM) detects anomalies by learning linear invariants over template-count vectors. We use Loglizer~\cite{loglizer-implementation} to encode each window as a count vector and mine invariants.
We mine invariants from the earliest windows and classify a test window as anomalous if its counts violate any invariant beyond the specified tolerance.


\textbf{LLM-Direct:} Building on \cref{sec:background}, we partition logs into batches of size $k$ and use the LLM to classify each batch as normal or anomalous. We label a time window anomalous if the LLM flags any batch within the window. For all experiments we use GPT-4.1 unless otherwise stated.

\subsection{Datasets}
\label{subsec:eval-datasets}

To evaluate \name and its baselines, we require datasets that satisfy four criteria: 
(1) production-system logs, (2) timestamps, (3) ground-truth labels, and (4) sufficient duration for meaningful time-series analysis. 
While several other log datasets exist~\cite{linux-dataset, openstack-dataset, zhu2023loghub}, most miss at least one of these requirements~\cite{critical_review}.

\textbf{BlueGene/L (BGL)~\cite{bgl}} is a public corpus described in \cref{app:bgl}. Each log entry contains a timestamp, component identifier, severity level, and free-form message. We use the log-line–level ground-truth anomaly labels, which prior work derived through manual expert review.



\textbf{\cloud} is a private dataset from Microsoft's cloud infrastructure. It comprises over 9.3 billion logs collected from physical infrastructure in one of our smallest geographic regions over six days and contains no customer data. Because the full dataset exceeds the capacity of several baseline models, we construct \cloudm by randomly sampling $\sim$1\% of devices from a smaller three day period, yielding approximately 180M logs. We train on the first 8 hours of this subset and evaluate on the remaining 64 hours for all tools.

\emph{Data characteristics.} For both datasets, we parse logs into templates (\cref{alg:log_parsing}) and summarize dataset properties in \cref{tab:dataset-statistics} and \cref{fig:appendix-eval-dataset-cdf}. We aggregate logs into 30-minute windows (see vary window-size results in s\cref{sec:eval-rq5}) to balance detection latency and accuracy while aligning with operational requirements.

\begin{table}[t]
  \centering  
  \setlength{\tabcolsep}{6pt}
  \begin{tabular}{l c r r} 
    \toprule
    \textbf{Dataset} & \textbf{Duration} & \textbf{Logs} & \textbf{Templates} \\
    \midrule
    BGL & 215 days & 4,747,963 & 390 \\
    \cloudm & 3 days & 181,766,841 & 2,656 \\
    \cloud & 6 days & 9,354,552,420 & 4,028 \\
    \midrule
  \end{tabular}
  \setlength{\tabcolsep}{6.1pt}
  \begin{tabular}{l c c c c}
    \textbf{Dataset} & \textbf{Critical} & \textbf{Count} & \textbf{UCount} & \textbf{Metric} \\
    \midrule
    BGL & 23 & 220 & 53 & 5 \\
    \cloudm & 0 & 281 & 88 & 164 \\
    \cloud & 1 & 816 & 380 & 172 \\
    \bottomrule
  \end{tabular}
  \caption{\textbf{Dataset statistics: duration, logs, templates learned via \cref{alg:log_parsing}, and \# of learned rules by type.}}
  \label{tab:dataset-statistics}
\end{table}

\subsection{RQ1: Case Study on \cloud}
\label{sec:eval-rq4}

To evaluate the utility of \name we asked operators to assess a random subset of anomalies. We present a few examples and include more in the appendix (see \cref{app:examples}).




\textbf{Example: Unexpected PFC storm.} \name synthesized a \texttt{METRIC} rule for the template \logt{\%-SLOT1-3-BCM\_UNEXPECTED\_PFC\_FRAMES: <*> received <*> unexpected PFC frames for COS <*>}, tracking unexpected PFC pause frames over time to identify anomalous devices. For our logs, this rule categorized all but one device as normal.

Our operators confirmed this anomaly, stating it was ``really interesting''. They emphasized how this alert rule is operationally significant~---~such high rates of pause frames certainly impacted data transfer. They noted it is hard to diagnose PFC related issues in practice and such localized alerting can substantially reduce troubleshooting efforts.
\begin{center}
\vspace{-1em}
\begin{tikzpicture}
  \begin{axis}[
    width=0.97\linewidth,
    height=3.7cm,
    xlabel={Time (hours from start)},
    ylabel={PFC Frames},
    xmin=0,
    xmax=48,
    ymin=0,
    ymax=50000,
    xtick={0, 8, 16, 24, 32, 40, 48},
    xticklabels={+0h, +8h, +16h, +24h, +32h, +40h, +48h},
    tick label style={font=\small},
    label style={font=\small},
    ytick={0, 10000, 20000, 30000, 40000, 50000},
    yticklabels={0, 10k, 20k, 30k, 40k, 50k},
    scaled y ticks=false,
    legend style={at={(0.98,0.98)}, anchor=north east, font=\scriptsize},
    grid=both,
    grid style={line width=.1pt, draw=gray!20},
    major grid style={line width=.2pt,draw=gray!30},
    minor tick num=0,
  ]
    
    \addplot[draw=none, fill=red!20, opacity=0.25, forget plot] coordinates {
      (6,0) (10,0) (10,50000) (6,50000)
    };
    \addlegendimage{area legend, fill=red!20, opacity=0.25, draw=none}
    \addlegendentry{Anomaly Region}

    \addplot[color=Green!60, thick] coordinates {
         (0,0) (2,0) (4,0) (6,0) (8,0) (10,0) (12,0) (14,0) (16,0) 
         (18,0) (20,0) (22,0) (24,0) (26,0) (28,0) (30,0) (32,0) 
         (34,0) (36,0) (38,0) (40,0) (42,0) (44,0) (46,0) (48,0)
    };
    \addlegendentry{Peer Cohort}

    \addplot[
      color=black, 
      mark=*, 
      mark options={scale=0.6}
    ] coordinates {
        (0, 7500) (2, 3500) (4, 4800) (6, 1200) 
        (8, 41000) 
        (10, 3800) (12, 5200) (14, 3100) (16, 1800) 
        (18, 1700) (20, 3900) (22, 2500) (24, 200) 
        (26, 900) (28, 2100) (30, 1800) (32, 3600) 
        (34, 3200) (36, 1100) (38, 500) (40, 2000) 
        (42, 1000) (44, 4500) (46, 100) (48, 800)
    };
    \addlegendentry{Target Device}

    \addplot[
      only marks, mark=*, mark size=1.4pt,
      draw=red!80!black, fill=red!80!black
    ] coordinates {
        (8, 41000)
    };
    \addlegendentry{Anomaly (point)}

  \end{axis}
\end{tikzpicture}
\vspace{-1em}
\end{center}

\textbf{Example: MACsec protection disabled.} \name synthesized a \texttt{COUNT} based rule that tracks the number of times the template  \logt{Macsec: \%MKA-4-UNPROTECTED\_TRAFFIC: MACSec protection is disabled on interface <*>. Traffic is blocked} appeared on each device.

\begin{center}
\vspace{-1em}
    \begin{tikzpicture}
      \begin{axis}[
        width=0.97\linewidth,
        height=3.7cm,
        xlabel={Time (hours from start)},
        ylabel={Log Count},
        xmin=0,
        xmax=48,
        ymin=0,
        ymax=200,
        xtick={0, 8, 16, 24, 32, 40, 48},
        xticklabels={+0h, +8h, +16h, +24h, +32h, +40h, +48h},
        tick label style={font=\small},
        label style={font=\small},
        ytick={0, 50, 100, 150, 200},
        scaled y ticks=false,
        legend style={at={(0.02,0.98)}, anchor=north west, font=\scriptsize},
        grid=both,
        grid style={line width=.1pt, draw=gray!20},
        major grid style={line width=.2pt,draw=gray!30},
        minor tick num=0,
      ]
        
        \addplot[draw=none, fill=red!20, opacity=0.25, forget plot] coordinates {
          (24,0) (48,0) (48,200) (24,200)
        };
        \addlegendimage{area legend, fill=red!20, opacity=0.25, draw=none}
        \addlegendentry{Anomaly Region}

        \addplot[color=Green!60, thick] coordinates {
             (0,0) (2,0) (4,0) (6,0) (8,0) (10,15) (12,5) (14,0) (16,0) 
             (18,0) (20,0) (22,0) (24,0) (26,0) (28,0) (30,0) (32,0) 
             (34,0) (36,0) (38,0) (40,0) (42,0) (44,0) (46,0) (48,0)
        };
        \addlegendentry{Peer Cohort}

        \addplot[
          color=black, 
          mark=*, 
          mark options={scale=0.6}
        ] coordinates {
            (0, 0) (2, 0) (4, 0) (6, 5) (8, 0) 
            (10, 5) (12, 20) (14, 5) (16, 10) (18, 0) 
            (20, 15) (22, 10) (24, 75) (26, 25) (28, 5) 
            (30, 85) (32, 35) (34, 118) (36, 5) (38, 55) 
            (40, 5) (42, 25) (44, 15) (46, 152) (48, 170)
        };
        \addlegendentry{Target Device}

        \addplot[
          only marks, mark=*, mark size=1.4pt,
          draw=red!80!black, fill=red!80!black
        ] coordinates {
            (24, 75) (26, 25) 
            (30, 85) (32, 35) (34, 118) (38, 55) 
            (42, 25) (44, 15) (46, 152) (48, 170)
        };
        \addlegendentry{Anomaly (point)}
      \end{axis}
    \end{tikzpicture}
    \vspace{-1em}
\end{center}
The alert rule triggered for a single regional hub switch. Operators immediately recognized the pattern as a known but critical failure mode, since disabled MACsec protection blackholes traffic. They confirmed this was a real incident and attributed the incident to a prior vendor interaction between switch configuration and related RDMA features. 

\textbf{Example: API config change anomaly.} A \name alert rule counted the number of logs matching \logt{received event for Group (<*>) is NotExisted}, grouped the logs by application and service ID, and found anomalies for three applications associated with the same service.

\begin{center}
\vspace{-1em}
    \begin{tikzpicture}
      \begin{axis}[
        width=0.97\linewidth,
        height=3.7cm,
        xlabel={Time (hours from start)},
        ylabel={Log Count},
        xmin=0,
        xmax=24,
        ymin=0,
        ymax=75,
        xtick={0, 3, 6, 9, 12, 15, 18, 21, 24},
        xticklabels={+0h, +3h, +6h, +9h, +12h, +15h, +18h, +21h, +24h},
        tick label style={font=\small},
        label style={font=\small},
        ytick={0, 20, 40, 60},
        scaled y ticks=false,
        legend style={at={(0.02,0.98)}, anchor=north west, font=\scriptsize},
        grid=both,
        grid style={line width=.1pt, draw=gray!20},
        major grid style={line width=.2pt,draw=gray!30},
        minor tick num=0,
      ]
        
        \addplot[draw=none, fill=red!20, opacity=0.25, forget plot] coordinates {
          (13,0) (17,0) (17,75) (13,75)
        };
        \addlegendimage{area legend, fill=red!20, opacity=0.25, draw=none}
        \addlegendentry{Anomaly Region}

        
        \addplot[color=Green!60, thin, forget plot] coordinates {
            (0,0) (1,0) (2,0) (3,0) (4,0) (5,0) (6,0) (7,0) (8,0) (9,0) (10,0) (11,0) (12,0)
            (13, 2) (14, 7) (15, 9) (16, 30) (17, 2)
            (18,0) (19,0) (20,0) (21,0) (22,0) (23,0) (24,0)
        };
        
        \addplot[color=Green!60, thin, forget plot] coordinates {
            (0,0) (1,0) (2,0) (3,0) (4,0) (5,0) (6,0) (7,0) (8,0) (9,0) (10,0) (11,0) (12,0)
            (13, 0) (14, 4) (15, 14) (16, 20) (17, 4)
            (18,0) (19,0) (20,0) (21,0) (22,0) (23,0) (24,0)
        };

        \addplot[color=Green!60, thin] coordinates {(0,0) (1,0)};
        \addlegendentry{Peer Cohort}

        \addplot[
          color=black, 
          mark=*, 
          mark options={scale=0.7}
        ] coordinates {
            (0,0) (1,0) (2,0) (3,0) (4,0) (5,0) (6,0) (7,0) (8,0) (9,0) (10,0) (11,0) (12,0)
            (13, 8) (14, 9) (15, 24) (16, 69) (17, 18) (18, 0)
            (19,0) (20,0) (21,0) (22,0) (23,0) (24,0)
        };
        \addlegendentry{Target Device}

        \addplot[
          only marks, mark=*, mark size=1.4pt,
          draw=red!80!black, fill=red!80!black
        ] coordinates {
            (13, 8) (14, 9) (15, 24) (16, 69) (17, 18)
        };
        \addlegendentry{Anomaly (point)}

      \end{axis}
    \end{tikzpicture}
    \vspace{-.8em}
\end{center}
We contacted the service owners for diagnosis. They corroborated the issue and explained that a configuration change for an API occurred without corresponding updates to the client code. As a result, service calls were failing silently intermittently, producing the observed anomalous pattern. 

\textbf{Example: Interface flapping.} Finally, \name produced an alert that tracked the number of logs that match \logt{\%ETHPORT-5-IF\_DOWN\_LINK\_FAILURE: Interface <*> is down}. The number of matches jumped up to indicate sustained interface flapping over a full day.

\begin{center}
\vspace{-1em}
    \begin{tikzpicture}
      \begin{axis}[
        width=0.97\linewidth,
        height=3.7cm,
        xlabel={Time (hours from start)},
        ylabel={Log Count},
        xmin=0,
        xmax=48,
        ymin=0,
        ymax=400,
        xtick={0, 8, 16, 24, 32, 40, 48},
        xticklabels={+0h, +8h, +16h, +24h, +32h, +40h, +48h},
        tick label style={font=\small},
        label style={font=\small},
        ytick={0, 100, 200, 300, 400},
        scaled y ticks=false,
        legend style={at={(0.98,0.98)}, anchor=north east, font=\scriptsize},
        grid=both,
        grid style={line width=.1pt, draw=gray!20},
        major grid style={line width=.2pt,draw=gray!30},
        minor tick num=0,
      ]
        
        \addplot[draw=none, fill=red!20, opacity=0.25, forget plot] coordinates {
          (10,0) (26,0) (26,400) (10,400)
        };
        \addlegendimage{area legend, fill=red!20, opacity=0.25, draw=none}
        \addlegendentry{Anomaly Region}

        \addplot[
          color=black, 
          mark=*, 
          mark options={scale=0.6}
        ] coordinates {
            (0, 0) (2, 0) (4, 51) (6, 0) (8, 0) 
            (10, 363) (12, 0) (14, 109) (16, 0) (18, 297) 
            (20, 0) (22, 260) (24, 0) (26, 190) (28, 0) 
            (30, 20) (32, 0) (34, 0) (36, 0) (38, 0) 
            (40, 0) (42, 0) (44, 0) (46, 0) (48, 0)
        };
        \addlegendentry{Target Device}

        \addplot[
          only marks, mark=*, mark size=1.4pt,
          draw=red!80!black, fill=red!80!black
        ] coordinates {
            (10, 363) (14, 109) 
            (18, 297) (22, 260)
            (26, 190)
        };
        \addlegendentry{Anomaly (point)}

      \end{axis}
    \end{tikzpicture}
    \vspace{-.8em}
\end{center}
Operators confirmed that the event represents genuine interface instability caused by a hardware issue. In this case, however, existing infrastructure was already in place to monitor link flaps robustly, thereby making the alert correct but already handled by specialized monitoring infrastructure.

Overall, these examples show that \name can uncover high-quality, previously hidden anomalies in system logs. Because each alert is triggered by an explicit rule, \name also provides clear and explainable evidence that helps operators verify and interpret the issue. In the next sections, we compare \name with baseline methods and show that they fall short in usability, explainability, and cost in production.

\subsection{RQ2: Detection Accuracy}
\label{sec:eval-rq1}

We evaluate \name’s anomaly detection accuracy by first comparing it against established baselines on the public BGL dataset, which provides well-defined ground truth. Building on this controlled setting, we then evaluate \name on our private \cloud dataset to assess performance in a production environment.

\begin{table}[t]
  \centering
  \setlength{\tabcolsep}{1.9pt}
  \begin{tabular}{lcccc}
    \toprule
    \textbf{Tool} & \textbf{P(Global)} & \textbf{R(Global)} & \textbf{P(Device)} & \textbf{R(Device)} \\
    \midrule
    DeepLog & 0.21 & 1.00 & 0.20 & 1.00 \\
    PCA & 0.54 & 0.41 & 0.35 & 0.27 \\
    IM & 0.42 & 0.72 & 0.20 & 0.32 \\
    LLM-Direct & 0.42 & 0.92 & 0.51 & 0.75 \\
    \name & \textbf{0.95} & 0.53 & \textbf{0.94} & 0.16 \\
    \bottomrule
  \end{tabular}
  \vspace{-1em}
  \caption{\textbf{Anomaly detection for the BGL dataset. Shows the precision (P) and recall (R).}}
  \label{tab:eval-accurancy-results-public}
\end{table}

\textbf{BGL.}
We evaluate four baselines and \name on the BGL dataset and report precision and recall in two ways:
\begin{enumerate}
    \item \textbf{Global:} Anomaly windows evaluated for \emph{all} devices (system-wide anomalies).
    \item \textbf{Device:} Anomaly windows evaluated \emph{per device} (localized anomalies to individual devices).
\end{enumerate}
%

\cref{tab:eval-accurancy-results-public} summarizes the results. The unsupervised setting challenges all methods, and the baselines exhibit consistently low precision. In contrast, \name achieves substantially higher precision (95\%) while sacrificing some recall. This trade-off aligns with production requirements, where minimizing alert fatigue takes priority (see \cref{subsec:motivation-requirements}).

At the Device-level, \name has lower recall but preserves precision. Because anomalies often correlate across devices in time and space, aggregating predictions globally recovers much of this lost recall.

We further break down \name’s detections by rule type in \cref{fig:breakdown_type}. Critical rules capture most true positives, reflecting the tendency of BGL failures to surface as explicit critical errors. \textit{Count} and \textit{metrics} rules trigger fewer alerts and introduce only a few false positives. Together, the rule types provide complementary signals whose utility depends on how anomalies manifest in the target system.

Among baselines, DeepLog achieves perfect recall but extremely low precision by aggressively flagging deviations from learned behavior. 
We tune DeepLog extensively, but no setting yields acceptable precision(see \cref{sec:append:baseline_tuning}). 
These results match prior reports on BGL~\cite{deeplog}. PCA, IM, and LLM-Direct similarly struggle to achieve high precision even when tuned, reflecting their lack of semantic context and limited cross-window or cross-device awareness (see \cref{sec:background}).

\begin{figure}[t]
    \centering
    \begin{tikzpicture}
    \begin{axis}[
        width=1.03\columnwidth,
        height=3.75cm,
        ybar=3pt, 
        bar width=15pt, 
        ymin=0, ymax=1,
        ylabel={Score},
        symbolic x coords={Critical, Count, UCount, Metric},
        xticklabel style={align=center}, 
        xticklabels={
            {Critical\\(23 alerts)}, 
            {Count\\(220 alerts)}, 
            {Metric\\(5 alerts)}, 
            {UCount\\(53 alerts)}
        },
        xtick=data,
        xtick style={draw=none},
        x tick label style={font=\small, rotate=0,  yshift=3pt},
        nodes near coords,
        every node near coord/.append style={
            font=\tiny, 
            text=black, 
            /pgf/number format/fixed, 
            /pgf/number format/precision=2
        },
        enlarge x limits=0.2, 
        axis line style={shorten >=-10pt, shorten <=-10pt},
        area legend,
        legend style={
            at={(0.5,1.28)}, 
            anchor=north, 
            legend columns=-1, 
            draw=none, 
            font=\small,
            /tikz/every even column/.append style={column sep=10pt} 
        }
    ]
    
    \addplot[draw=blue!50!black, fill=blue!40!gray!30] coordinates {
        (Critical, 0.96)
        (Count, 0.70)
        (Metric, 1.0)
        (UCount, 0.0)
    };
    \addlegendentry{Precision}
    
    \addplot[draw=teal!50!black, fill=teal!30!gray!40] coordinates {
        (Critical, 0.49)
        (Count, 0.05)
        (Metric, 0.01)
        (UCount, 0.0)
    };
    \addlegendentry{Recall}
    
    \end{axis}
    \end{tikzpicture}
    \vspace{-1em}
    \caption{\textbf{Score per rule type for BGL. \emph{Critical} rules are effective for BGL. \emph{Ucount} alerts found no anomalies.}}
    \label{fig:breakdown_type}
\end{figure}
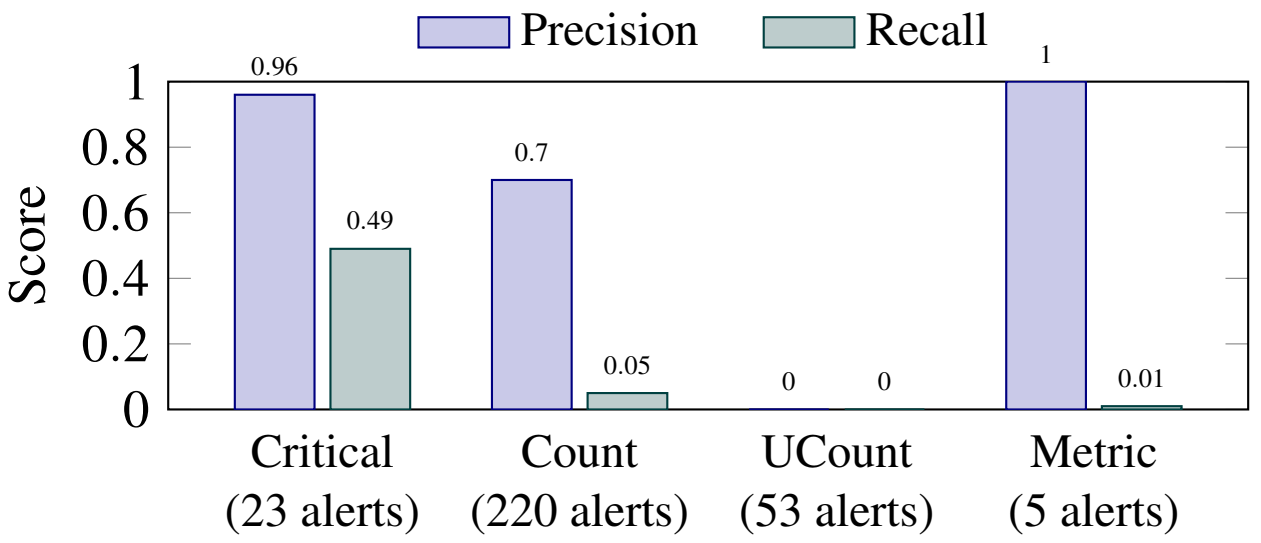

\textbf{Are \name’s rules correct?}
On BGL, \name learns rules that cover nearly all ground-truth anomalies: of the \textbf{41} anomalous log templates, \textbf{40} associate with at least one learned rule (e.g., critical or count rules). In total, \name learns 306 rules, of which 68 directly map to labeled anomalies.

Manual inspection suggests most of the remaining 238 rules still capture plausible behaviors (e.g., tracking other error-message rates) even when unlabeled. These unlabeled rules rarely introduce false positives due to \name’s dynamic detection logic, semantic thresholding, and noise suppression, and many track downstream effects that correlate with true anomalies, limiting their impact on precision.


\begin{table}[t]
  \centering
  \setlength{\tabcolsep}{5pt}
  \begin{tabular}{lcc}
    \toprule
    \textbf{Tool} & \textbf{Anom. (Global)} & \textbf{Anom. (Device)} \\
    \midrule
    DeepLog & 100\% & 96.4\% \\
    IM & 100\% & 2.7\% \\
    PCA & 7.81\% & 17.11\% \\
    LLM-Direct & 100\% & 19\% \\
    \name & 28\% & \textbf{0.052\%} \\
    \bottomrule
  \end{tabular}
  \vspace{-.8em}
  \caption{\textbf{Percent of time windows flagged for \cloudm. Due to cost, \textsc{LLM-Direct} uses only the first 5M logs.}}
  \label{tab:eval-accurancy-results-private}
\end{table}

\textbf{Is \name's alert volume manageable?} Assessing precision and recall for \cloud is infeasible since real networks lack comprehensive ground truth. Instead, we assess the alert volume for each baseline on the smaller \cloudm dataset and manually inspect their behavior, as a way to sanity check the feasibility of each approach. Meaningful alerts should be infrequent as most systems are not continuously in a state of failure.

The \cloudm test set spans 128 global 30-minute windows, corresponding to 68k (device, window) pairs. The dataset covers three days for a small number of devices with no reported outages, so we expect a near-0\% detection rate.
\cref{tab:eval-accurancy-results-private} summarizes Global- and Device-level anomaly predictions for each tool. Despite the absence of ground truth, the results reveal clear qualitative differences: most baselines exhibit \emph{extreme} detection rates, flagging nearly all Global- or Device-level windows as anomalous.

On \cloudm, baselines behave poorly for different reasons. \textit{DeepLog} is unusable in practice because it marks nearly every Global- and Device-level window as anomalous, leaving no meaningful candidate set for inspection. 
Although \textit{IM} mines many invariants, it produces an almost 100\% false-positive rate, with most violations coming from spurious large-ratio rules and the seemingly reasonable equality rules often reflecting overfit relationships. 
\textit{PCA} flags 17.11\% of Device windows as anomalous---far above the near-0\% rate expected on this dataset---and offers no template-level attribution, so its outputs are difficult to interpret. 
\textit{LLM-Direct} incurs massive cost (see \cref{tab:eval-performance-cost}) yet still flags 100\% Global window as anomalous, because it lacks the broader context needed to judge whether persistent warnings are actually abnormal.

\textit{\name} remains selective and useful: it flags just 11 anomalies across 7 rules, covering 36 of 128 Global windows and only 5 devices, which keeps manual inspection manageable. Most flagged cases are meaningful, including a real Y-cable connectivity issue, SSH failures consistent with credential scanning, bursts of PFE resource allocation failures indicating forwarding resource exhaustion, and increased TACACS+ CLI authentication errors suggesting a management-plane issue. \textit{Only one case appears to be a likely false positive}, where thread execution time rises relative to baseline but remains within a reasonable range.


Overall, manual inspection suggests that most anomalies flagged by \name correspond to genuine, device-local deviations rather than spurious noise. Although some cases reflect low-severity fluctuations, the majority capture meaningful behavioral changes, indicating that \name maintains practical precision while keeping alert volume manageable for human investigation.

\subsection{RQ3: Ablation Study}
\label{sec:eval-rq2}

To quantify contribution of each \name component, we selectively disable pipeline modules and measure the resulting precision/recall changes on the BGL dataset.


\begin{enumerate}[leftmargin=*, topsep=2pt, itemsep=1pt, parsep=0pt, partopsep=0pt]
    \item \textbf{No Statistical Grounding:} We remove statistical grounding and accept all LLM rules without validating against historical frequency or distribution.

    \item \textbf{No LLM Inference:} We bypass rule synthesis and learn all rule types on every template.

    \item \textbf{No AD Tuning:} We disable LLM-based tuning of anomaly detection, and apply static default thresholds to all rules (e.g., fixed deviations for all metrics).

    \item \textbf{No Spatial Filtering:} We disable spatial correlation filter that scores anomalies by cross-entity concurrence.
\end{enumerate}

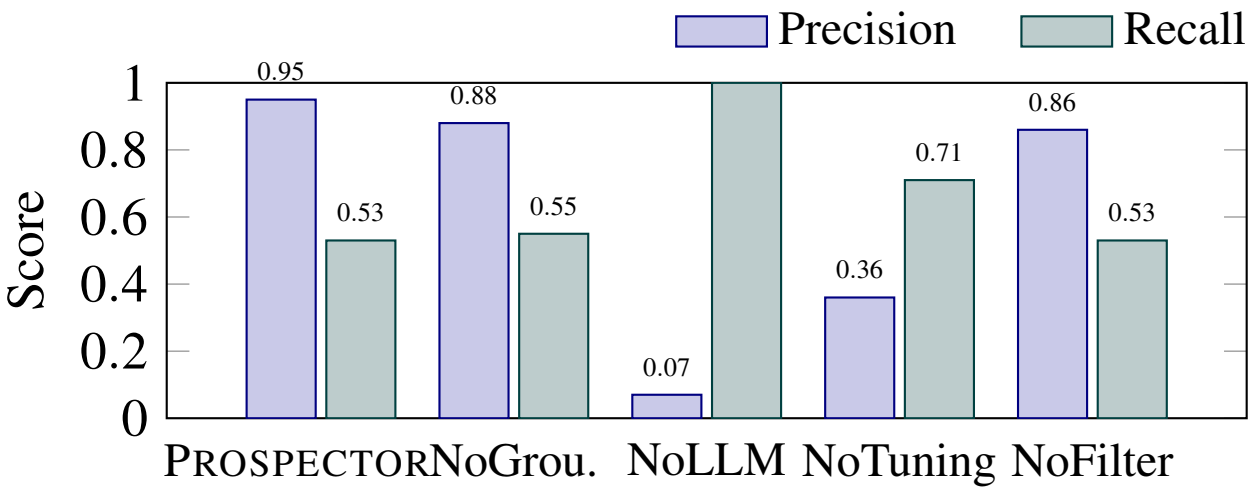
\begin{figure}[t]
    \centering
    \begin{tikzpicture}
    \begin{axis}[
        width=1.03\columnwidth,
        height=3.8cm,
        ybar=2pt, 
        bar width=13pt, 
        ymin=0, ymax=1,
        ylabel={Score},
        symbolic x coords={Full, NoGrounding, NoLLM, NoTuning, NoConfidence},
        xticklabels={{\hspace{-9pt}\name}, NoGrou., NoLLM, NoTuning, NoFilter},
        xtick=data,
        xtick style={draw=none},
        x tick label style={font=\small, yshift=3pt},
        nodes near coords,
        every node near coord/.append style={
            font=\tiny, 
            text=black, 
            /pgf/number format/fixed, 
            /pgf/number format/precision=2
        },
        enlarge x limits=0.2, 
        axis line style={shorten >=-10pt, shorten <=-10pt},
        area legend,
        legend style={
            at={(0.74,1.28)}, 
            anchor=north, 
            legend columns=-1, 
            draw=none, 
            font=\small,
            /tikz/every even column/.append style={column sep=10pt} 
        }
    ]
    
    \addplot[draw=blue!50!black, fill=blue!40!gray!30] coordinates {
        (Full, 0.95)
        (NoGrounding, 0.88)
        (NoLLM, 0.07) 
        (NoTuning, 0.36)
        (NoConfidence, 0.86)
    };
    \addlegendentry{Precision}
    
    \addplot[draw=teal!50!black, fill=teal!30!gray!40] coordinates {
        (Full, 0.53)
        (NoGrounding, 0.55)
        (NoLLM, 1.0)
        (NoTuning, 0.71)
        (NoConfidence, 0.53)
    };
    \addlegendentry{Recall}
    
    \end{axis}
    \end{tikzpicture}
    \vspace{-2.2em}
    \caption{\textbf{Ablation across \name variants.}}
    \label{fig:ablation_accuracy}
\end{figure}

\cref{fig:ablation_accuracy} shows the full system at 0.95 precision and 0.53 recall. Removing any component drops the precision. Unsurprisingly, LLM synthesis is the most important component as the precision drops to just 7\% without it. Semantic-guided AD tuning is important as well, as using a simple default setting across all rules results in significantly impaired results.

\subsection{RQ4: Scalability \& Efficiency}
\label{sec:eval-rq3}

To be deployable at \cloud, a system must sustain high log ingestion rates at reasonable operational costs. We evaluate processing throughput (logs/sec) and projected daily cost of the \textbf{anomaly scoring stage}.

For DeepLog, costs are estimated using standard cloud pricing \cite{aws-cost, azure-cost} based on the CPU/GPU instances required to sustain the target ingestion rate. For LLM-Direct, we extrapolate from the measured cost of processing the first 5M logs. For \name, total cost includes an amortized one-time \emph{learning cost} (LLM tokens used to infer rules for new templates) and a steady-state \emph{running cost} (executing compiled queries on the streaming engine).
PCA and IM rely only on lightweight linear algebra, so under the same scoring-only model their daily compute cost is negligible; we therefore omit them from the cost comparison.

\textbf{Results.}
\name achieves orders of magnitude higher throughput than DeepLog and LLM-Direct (\cref{tab:eval-performance-cost}). While the baselines require heavy inference computation for every incoming log, \name's "compile-once, run-many" architecture incurs LLM costs only when discovering new templates. Once compiled, the rules execute as lightweight database queries, making the steady-state running cost negligible compared to continuous neural inference.

\begin{table}[t!]
  \centering
  \setlength{\tabcolsep}{8pt}
  \begin{tabular}{lcc}
    \toprule
    \textbf{Tool} & \textbf{Throughput} & \textbf{Projected Cost} \\
    \midrule
    LLM-Direct & $\sim 100 ~\mathrm{logs}/\mathrm{sec}$ & $\sim$ \$2.8M/$\mathrm{day}$ \\ 
    DeepLog & $\sim 30\mathrm{K} ~\mathrm{logs}/\mathrm{sec}$ & $\sim$ \$1K/$\mathrm{day}$ \\ 
    \name & $\sim 300K ~\mathrm{logs}/\mathrm{sec}$ & $\sim$ \$25/$\mathrm{day}$ \\
    \bottomrule
  \end{tabular}
  \vspace{-1em}
  \caption{\textbf{Scoring throughput and projected daily inference cost for anomaly detectors in \cloud.}}
  \label{tab:eval-performance-cost}
  \vspace{-0.5em}
\end{table}

\subsection{RQ5: Sensitivity Analysis}
\label{sec:eval-rq5}

\textbf{Time window.} We vary the duration of the time window and analyze the resulting impact on performance of \name in \cref{fig:time-window-effect} on the BGL dataset. \name shows consistent performance across a range of window sizes, indicating its ability to detect anomalies over both fine-grained and coarse-grained temporal intervals.

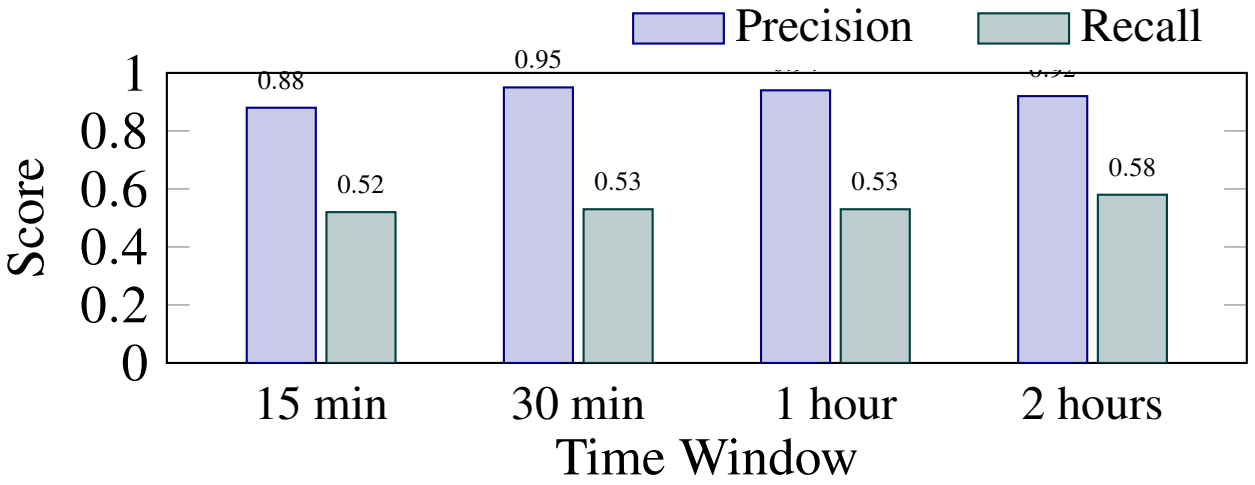
\begin{figure}[t]
    \centering
    \begin{tikzpicture}
    \begin{axis}[
        width=1.03\columnwidth,
        height=3.5cm,
        ybar=2pt, 
        bar width=13pt, 
        ymin=0, ymax=1,
        ylabel={Score},
        xlabel={Time Window},
        xlabel style={y=-2pt},          
        symbolic x coords={15, 30, 60, 120},
        xticklabels={15 min, 30 min, 1 hour, 2 hours},
        xtick=data,
        xtick style={draw=none},
        x tick label style={font=\small, rotate=0, inner sep=0pt},
        nodes near coords,
        every node near coord/.append style={
            font=\tiny, 
            text=black, 
            /pgf/number format/fixed, 
            /pgf/number format/precision=2
        },
        enlarge x limits=0.2, 
        axis line style={shorten >=-10pt, shorten <=-10pt},
        area legend,
        legend style={
            at={(0.7,1.3)}, 
            anchor=north, 
            legend columns=-1, 
            draw=none, 
            font=\small,
            /tikz/every even column/.append style={column sep=10pt} 
        }
    ]
    
    \addplot[draw=blue!50!black, fill=blue!40!gray!30] coordinates {
        (15, 0.88)
        (30, 0.95)
        (60, 0.94)
        (120, 0.92)
    };
    \addlegendentry{Precision}
    
    \addplot[draw=teal!50!black, fill=teal!30!gray!40] coordinates {
        (15, 0.52)
        (30, 0.53)
        (60, 0.53)
        (120, 0.58)
    };
    \addlegendentry{Recall}
    
    \end{axis}
    \end{tikzpicture}
    \vspace{-1em}
    \caption{\textbf{Effect of time window on precision and recall for \name on the BGL dataset.}}
    \label{fig:time-window-effect}
    \vspace{-0.2em}
\end{figure}

\textbf{LLM capability.}
We evaluate \name pipeline with six LLMs spanning a wide capability range~\cite{artificialanalysis2026llmleaderboard} on BGL. Overall, \name remains robust across models, suggesting that strong performance does not require the largest or most expensive LLMs (\cref{fig:ablation_llm}). The main exception is Llama-7B, which labels many more alerts as ``useful'' during filtering and therefore incurs higher false positives, likely due to its weaker semantic understanding. But once the model has adequate semantic competence, even smaller and cheaper options such as GPT-4.1-nano perform comparably well end to end.

\begin{figure}[t]
    \centering
    \begin{tikzpicture}
    \begin{axis}[
        width=1.03\columnwidth,
        height=3.5cm,
        ybar=2pt, 
        bar width=8pt, 
        ymin=0, ymax=1,
        ylabel={Score},
        symbolic x coords={GPT-5, GPT-4.1, 4.1-mini, 4.1-nano, Qwen-72B, Llama-7B},
        xticklabels={GPT-5, GPT-4.1, GPT-4.1-mini, GPT-4.1-nano, Qwen-72B, Llama-7B},
        xtick=data,
        xtick style={draw=none},
        x tick label style={font=\small, rotate=25, anchor=east}, 
        nodes near coords,
        every node near coord/.append style={
            font=\tiny, 
            text=black, 
            /pgf/number format/fixed, 
            /pgf/number format/precision=2
        },
        enlarge x limits=0.15, 
        axis line style={shorten >=-10pt, shorten <=-10pt},
        area legend,
        legend style={
            at={(0.7,1.3)}, 
            anchor=north, 
            legend columns=-1, 
            draw=none, 
            font=\small,
            /tikz/every even column/.append style={column sep=10pt} 
        }
    ]
    
    \addplot[draw=blue!50!black, fill=blue!40!gray!30] coordinates {
        (GPT-5, 0.96)
        (GPT-4.1, 0.95)
        (4.1-mini, 0.86)
        (4.1-nano, 0.92)
        (Qwen-72B, 0.89)
        (Llama-7B, 0.15)
    };
    \addlegendentry{Precision}
    
    \addplot[draw=teal!50!black, fill=teal!30!gray!40] coordinates {
        (GPT-5, 0.48)
        (GPT-4.1, 0.53)
        (4.1-mini, 0.67)
        (4.1-nano, 0.56)
        (Qwen-72B, 0.61)
        (Llama-7B, 0.77)
    };
    \addlegendentry{Recall}
    
    \end{axis}
    \end{tikzpicture}
    \vspace{-1.3em}
    \caption{\textbf{Precision and recall for different LLMs.}}
    \label{fig:ablation_llm}
\end{figure}
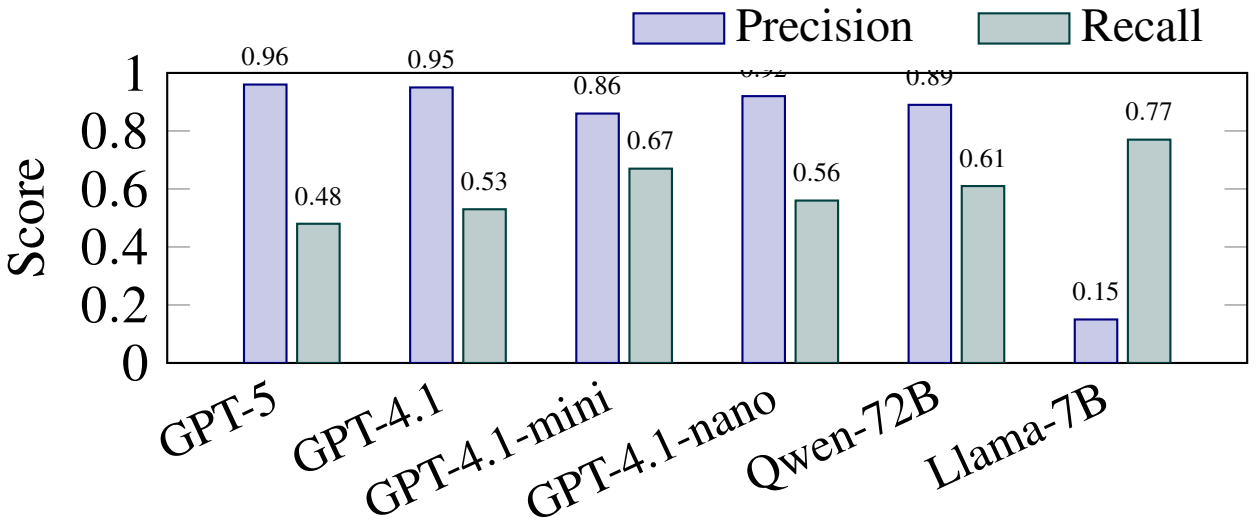

\section{Related Work}
Research community has an extensive literature related to log anomaly detection. While \Cref{fig:logad} summarizes representative systems, here we highlight how \name differs.

\textbf{Log parsing.}
Existing log parsers are either \emph{semantic-blind}, using clustering via heuristics (e.g., edit distance)~\citep{spine,brain,drain,spell,ngrams}, or \emph{semantic-aware}, using an LLM~\citep{lilac,semparser,adaparser,logbatcher,xu2024helphierarchicalembeddingsbasedlog,logppt,uniparser,divlog}. \name falls into the latter category and uses an LLM to distill high-quality templates, while amortizing cost by caching and matching via an Aho--Corasick automaton~\citep{AhoCorasick1975}, invoking the LLM only for unseen patterns.

\textbf{Log anomaly detection.}
Many prior works rely on having labels (supervised or semi-supervised)~\citep{neural-log,flexlog,logllm,ocansey2025logtinyllmtinylargelanguage,cnn,ma2025logreasonerempoweringllmsexpertlike,huang2025codeadsynthesizecoderules,plelog,logcluster,bian}, which are scarce in practice and often fail to detect out-of-distribution ``gray failures''. \name targets the unsupervised setting. Unsupervised approaches typically conflate rarity with faults or output opaque scores from ML-learned representations~\cite{invariants-mining, pca, deeplog}. Operators prefer interpretable diagnostics~\citep{ma2024practitionersexpectationsloganomaly}. \name solves both problems by using LLMs to mimic human workflows and synthesize rules that detect anomalies.



\textbf{Telemetry-based system anomaly detection}.
Beyond logs, system observability often relies on metric data. Some works~\citep{monitorassistant} use LLMs to generate reports from telemetry data, typically requiring human-in-the-loop validation. Others apply standard time-series detectors heuristically~\citep{netanom,hierarchicalmetric} or compare observed telemetry against idealized network models~\citep{netcheck}. While \name focuses exclusively on logs, its rule-based architecture is complementary to metric-based analysis and could extend to ingest telemetry signals.

\textbf{Rule-learning/synthesis}.
This work draws on a long tradition of specification mining and automated verification. Invariant synthesis for formal software verification~\citep{daikon,mining_specs,synthesizingspecs,precond_syn,synthesizing_contracts,perceptioncontract,geng2023reliableneuralspecifications,jin2024autospecautomatedgenerationneural,chaudhary2024specificationgenerationneuralnetworks} is well studied. In networking, systems such as \citep{diffy,concord-eurosys26} automatically construct rules to detect configuration errors. 
More recently, researchers have used LLMs to synthesize heuristics for optimization problems~\citep{namyar2023findingadversarialinputsheuristics,karimi2025robustheuristicalgorithmdesign}. \name applies rule learning for streaming logs. 

\section{Conclusion}
\label{sec:conclusion}

We present \name, a system for log anomaly detection in hyperscale systems. \name learns alert rules from example logs using LLMs, and executes those rules as optimized streaming queries. This decoupled design delivers the precision and explainability operators require—localizing faults, articulating ``why,'' and avoiding alert fatigue—while sustaining hyperscale throughput at commodity cost. Our evaluation on the BGL dataset and production logs from \cloud confirms that \name achieves 95\% precision and scales efficiently to billions of daily logs.


%
%
%
%

\clearpage
\bibliographystyle{plain}
\bibliography{prospector}

\clearpage

%
%
%
%

\clearpage
\appendix
\section{Details of \name}

\begin{table*}[t!]
  \centering
  \setlength{\tabcolsep}{8pt}
  \begin{tabular}{ll}
\toprule
    \textbf{Implementation} & \textbf{Description} \\
    \midrule
    \texttt{season\_decompose()}~\cite{preprocess-stl-decompose} & Normalizes the time series by inferring and removing seasonal components. \\
    \texttt{detrend()}~\cite{preprocess-detrend} & Normalizes data by removing linear trends using linear regression. \\
    \texttt{rolling\_window($w$)}~\cite{preprocess-rolling-window} & Smooths data using a moving average over a window of size $w$. \\
    \hdashline[1pt/1pt]
    \texttt{tukey($c$)}~\cite{detection-tukey} & Flags points $x$ where $x \geq c \times$ the inter-quartile range (IQR) from the median. \\
    \texttt{zscore($c$)}~\cite{detection-zscore} & Flags outliers that are $\ge c$ standard deviations from the mean. \\
    \texttt{isolation\_forest($c$)}~\cite{liu2008isolation} & Flags points that harder to separate from others. \\
    \texttt{min\_change($\alpha$, $\beta$)} & Retains points $x$ with minimum absolute or relative change: $\vert x - \mu \vert \geq \alpha$ and $\vert x \vert \geq \beta \vert \mu \vert$. \\
    \texttt{vote\_ensemble($D$, $k$)}~\cite{detection-ensemble} & Flags points detected by at least $k$ detectors in set $D$. \\
    \hdashline[1pt/1pt]
    \texttt{direction($d$)} & Filters anomalies matching the direction of $d \in \{ -1, 1 \}$ (dip, spike). \\
    \texttt{create\_windows($g$, $n$)} & Groups anomalies into windows (min $n$ points, max gap $g$ between anomalous points). \\
    \bottomrule
  \end{tabular}
  \caption{Breakdown of \name's pre-processing, detection, and post-processing AD phases.}
  \label{tab:anomaly-detection-stages}
\end{table*}

\subsection{Anomaly Detection Primitives}
\label{append:ad_details}
\name composes these primitives into a fixed-topology ensemble pipeline whose sensitivity the LLM dynamically calibrates. In particular, the LLM selects the \emph{direction} of interest (spikes versus dips) and the \emph{severity}, expressed as minimum absolute and relative magnitude thresholds.

The detection logic proceeds in three main stages:

\textbf{1. Data normalization}
We normalize the time series using primitives like \texttt{detrend()} and \texttt{season\_decompose()} in \cref{tab:anomaly-detection-stages}. This avoids spurious anomalies arising from periodic structure (e.g., daily cycles) or other systematic patterns.

\textbf{2. Robust point detection}
To handle non-normal distributions, we combine a \texttt{tukey()} detector (robust to extreme values) with a density-based \texttt{isolation\_forest()} detector. A \texttt{vote\_ensemble($k=2$)} combines these outputs as a logical \textsc{AND} gate: the system flags a point only if it is both statistically extreme \emph{and} isolated in the feature space.

\textbf{3. Semantic post-processing.}
We apply a semantic filter, \texttt{min\_change($\alpha$, $\beta$)}~---~it uses thresholds that we dynamically compute from the LLM's inference and alert type. For templates inferred as \texttt{FATAL} severity, the compiler sets strict sensitivity thresholds (e.g., $\alpha, \beta = 1$) to catch any change. Conversely, for logs with \texttt{INFO} severity or \texttt{NEUTRAL} sentiment, it relaxes the filter (e.g., requiring $\alpha=20$, $\beta = 10$, and $c=7$ IQR deviations for \texttt{tukey()}). 
This process translates the LLM's qualitative semantic assessment into precise numerical coefficients ($\alpha$, $\beta$) for the runtime query.

To reduce alert fatigue, we use the \texttt{create\_windows()} primitive to merge temporally adjacent anomalies into event windows, and the \texttt{direction()} primitive to enforce semantic constraints on anomaly shape.

\subsection{Complied Query Example}

\begin{lstlisting}[caption={Compiled Kusto query for the multicast packet drop anomaly detection example.}, label={lst:multicast-query}]
// ===== Step 1: Define query parameters =====
// Time range for analysis and detection thresholds
let start_time = datetime('2026-04-15 17:54:54');
let end_time = datetime('2026-04-16 17:54:54');
// Aggregate metrics into 30-min windows
let bin_size = 30m;
// Anomaly detection threshold (lower = more sensitive)
let anomaly_sensitivity = 15;
// Minimum absolute deviation from baseline
let abs_threshold = 20;
// Minimum relative multiplier from baseline
let rel_multiplier = 3;
// Minimum consecutive anomalies to report (reduces noise)
let min_chain_length = 4;
// Max gaps allowed in a chain (1 = allow 1 missing point)
let max_anomaly_gap = 1;                  

// ===== Step 2: Extract logs matching the template pattern =====
// Parse raw logs to extract the packet drop count (var0) and interface (var1)
let base_data = TraceEvents
| where todatetime(Timestamp) between (start_time .. end_time)
| where message has_all ("MULTICAST_PACKET_DROP", "multicast", "packets", "dropped", "Ethernet", "qos-group")
| parse message with *
    "MULTICAST_PACKET_DROP: " var0      
    " multicast packets dropped on Ethernet" var1 
    " for qos-group " *
| where isnotempty(var0)
| project Device, Timestamp = todatetime(Timestamp), var0, var1
;

// ===== Step 3: Aggregate into time series per (Device, Interface) =====
// Group logs by Device and Interface, sum packet drops per 30-min bin
let timeseries_data = base_data
| summarize val_agg = sum(toreal(var0)) by Timestamp = bin(Timestamp, bin_size), Device, var1
| sort by Device, var1, Timestamp
| summarize Metric = make_list(val_agg), Timestamp = make_list(Timestamp) by Device, var1
;

// ===== Step 4: Detect anomaly points using decomposition =====
// Apply series decomposition to identify outliers, then filter by thresholds
let anomaly_data = timeseries_data
| extend (Anomaly, Score, Baseline) =
    series_decompose_anomalies(Metric, anomaly_sensitivity, 0, 'linefit')
| mv-expand with_itemindex=didx Timestamp, Metric, Baseline, Anomaly, Score
| extend 
    didx = tolong(didx),                  // Time series index (0, 1, 2, ...)
    Timestamp = todatetime(Timestamp),
    Anomaly = toint(coalesce(tostring(Anomaly), "0")),
    Baseline = toreal(coalesce(tostring(Baseline), "0")),
    Metric = toreal(Metric)
| extend Anomaly = iff(abs(Anomaly) == 1
    and (Metric > Baseline + abs_threshold or Metric < Baseline - abs_threshold)
    and (Metric > Baseline * rel_multiplier or Metric < Baseline / rel_multiplier),
    1, 0)
;

// ===== Step 5: Group anomaly points into contiguous chains =====
// A "chain" is a sequence of consecutive or near-consecutive anomaly points that likely represent the same underlying incident. This reduces alert fatigue by merging related anomalies instead of triggering separate alerts for each point.
// Algorithm: Assign a unique chain_id by detecting "breaks" in the sequence:
//   - Start a new chain when: (1) first anomaly, (2) different Device/Interface,
//     or (3) gap between indices exceeds max_anomaly_gap
//   - Otherwise, continue the current chain
let anoms = anomaly_data
| where Anomaly == 1
| sort by Device, var1, didx
| serialize
| extend prev_Device = prev(Device),      // Previous row's Device
    prev_var1 = prev(var1),               // Previous row's Interface
    prev_didx = prev(didx)                // Previous row's time index
| extend chain_id = row_cumsum(iif(
    isnull(prev_didx)                     // Case 1: First anomaly overall
        or Device != prev_Device          // Case 2: Different device
        or var1 != prev_var1              // Case 3: Different interface
        or didx - prev_didx - 1 > max_anomaly_gap,  // Case 4: Gap too large
    1, 0))                                // Increment chain_id on break; else 0
;

// ===== Step 6: Filter chains by minimum length requirement =====
// Only report chains with >= min_chain_length anomalies to reduce false positives
// (transient single-point spikes are often noise, not real incidents)
let chain_stats = anoms
| summarize
    anomalies_in_chain = count(),         // How many anomaly points in this chain
    StartTime = min(Timestamp),           // When the chain started
    EndTime = max(Timestamp) + bin_size   // When the chain ended (inclusive)
    by Device, var1, chain_id
| where anomalies_in_chain >= min_chain_length
;

// ===== Step 7: Format final anomaly report =====
// Return full time series with anomaly indicators for qualifying chains
anomaly_data
| join kind=inner (chain_stats | distinct Device, var1) on Device, var1
| summarize 
    MetricList = make_list(Metric),
    AnomalyList = make_list(Anomaly),
    TimestampList = make_list(Timestamp)
    by Device, var1
| join kind=inner chain_stats on Device, var1
| extend Entity = bag_pack("Device", Device, "var1", var1)
| project Entity, StartTime, EndTime, MetricList, AnomalyList, TimestampList
\end{lstlisting}

\section{Prior Work on BGL}
\label{app:bgl}

\subsection{Dataset and Preprocessing}

We use the \textbf{BlueGene/L (BGL)} supercomputer log dataset as our primary benchmark.~\cite{bgl}
BGL is a publicly available corpus collected from the IBM BlueGene/L system at Lawrence Livermore National Laboratory between 2004 and 2005.
It contains over 4.7 million log messages generated by approximately 69{,}000 compute nodes, covering a wide range of events such as hardware resets, I/O faults, and software exceptions.
Each entry includes a timestamp, component identifier, severity level, and a free-form message describing the event.
Ground-truth anomaly annotations are provided at the individual log-line level based on operator reports and post-hoc triage, making BGL one of the few large-scale datasets with labeled production anomalies.

To enable consistent evaluation, we first apply a \textit{log parsing} step following prior work~\cite{drain, deeplog} for unsupervised methods.
This step converts free-form messages into \textit{templates}, where dynamic fields (e.g., node IDs, job numbers) are replaced with placeholders.
Each unique template represents a distinct log pattern.
We then segment the time-ordered log stream into non-overlapping 30-minute windows, chosen to match common operational monitoring intervals in large systems.
Each window inherits an anomaly label if any log line within it corresponds to a ground-truth anomaly.
There are 10306 30-minute windows in total and their volume distribution is shown in \cref{fig:appendix-eval-dataset-cdf}. Out of these only 5,776 are non-empty windows.
There are over 2M pairs when we look at the (node/device, window) pair level. 

Different methods consume these parsed logs differently: PCA and Invariant Mining operate on aggregated template counts per window, DeepLog models sequential dependencies among template IDs, and LLM-Direct analyzes textual or structured representations directly.

\pgfplotsset{
    lineerroraxis/.style={
        xmin=0,
        label style={font=\small},
        legend style={
            font=\small,
            column sep=1pt, 
            row sep=-2pt,
            fill=none,
            draw=none,
            draw opacity=1,
            text opacity=1,
            name=legend,
            at={(1,0.95)},
            cells={align=center},
        },
        ymajorgrids=true,
        xmajorgrids=false,
        xtick align=outside,
        xtick pos=bottom,
        x tick style={      
            color=black,      
            line width=0.6pt,
        },
        ytick style={draw=none},
        major tick length=1mm,
        grid style={dashed, gray!50, dash pattern=on 1pt off 1pt},
        set layers,
        ylabel style={yshift=-3pt},
    }
}

\begin{figure}[t]
\centering
\begin{tikzpicture}
\begin{axis}[
    width=\columnwidth,
    height=0.55\linewidth,
    xmin=0, xmax=1,
    ymin=0, ymax=1,
    xlabel={Normalized Time (Fraction of Trace Duration)},
    ylabel={CDF},
    lineerroraxis,
    grid=major,
    xtick={0.1,0.2,0.3,0.4, 0.5, 0.6, 0.7, 0.8, 0.9}, 
    legend style={
        at={(0.02,0.98)},
        anchor=north west,
        draw=none,
        fill=none,
        font=\small
    },
    tick label style={font=\small},
    label style={font=\small},
]

\addplot[
    thick,
    blue,
]
table[
    col sep=comma,
    x=normalized_relative_time,
    y=normalized_cumulative,
    each nth point=5
] {plots/data_files/bgl_normalized.txt};
\addlegendentry{BGL}

\addplot[
    thick,
    darkgreen,
    dashed,
]
table[
    col sep=comma,
    x=normalized_relative_time,
    y=normalized_cumulative
] {plots/data_files/phynet_normalized.txt};
\addlegendentry{\cloudm}


\end{axis}
\end{tikzpicture}
\vspace{-1em}
  \caption{CDF of cumulative log volume over normalized time for each dataset using 30-minute windows.}
\label{fig:appendix-eval-dataset-cdf}
\end{figure}
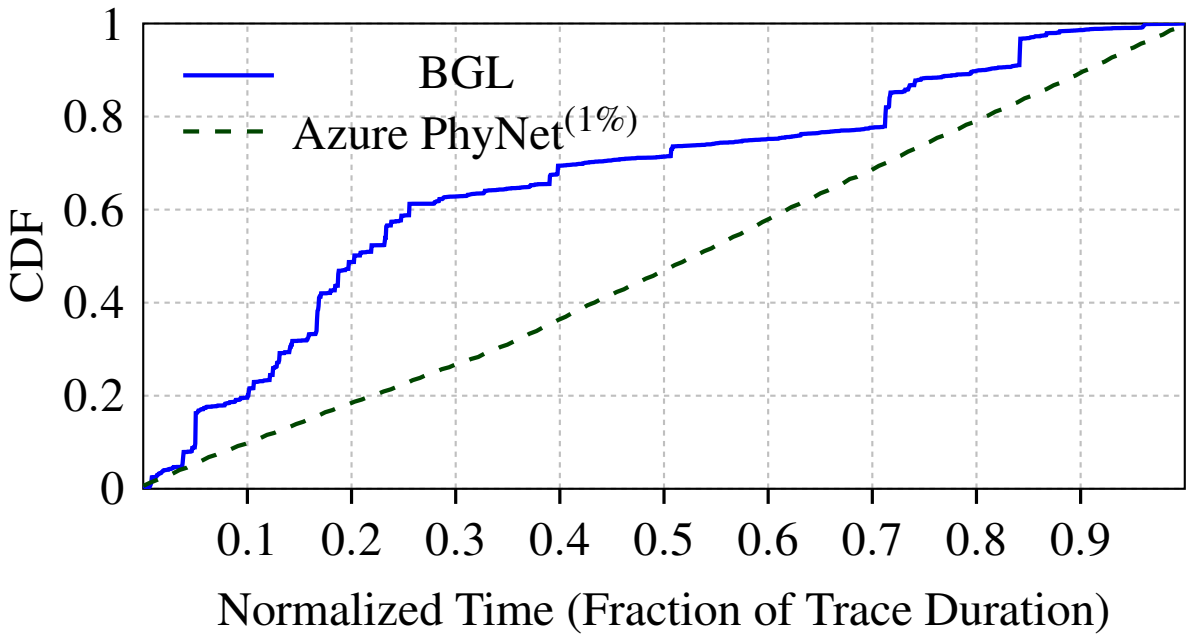

\subsection{Traditional ML Methods}
\label{sec:append:baseline_tuning}

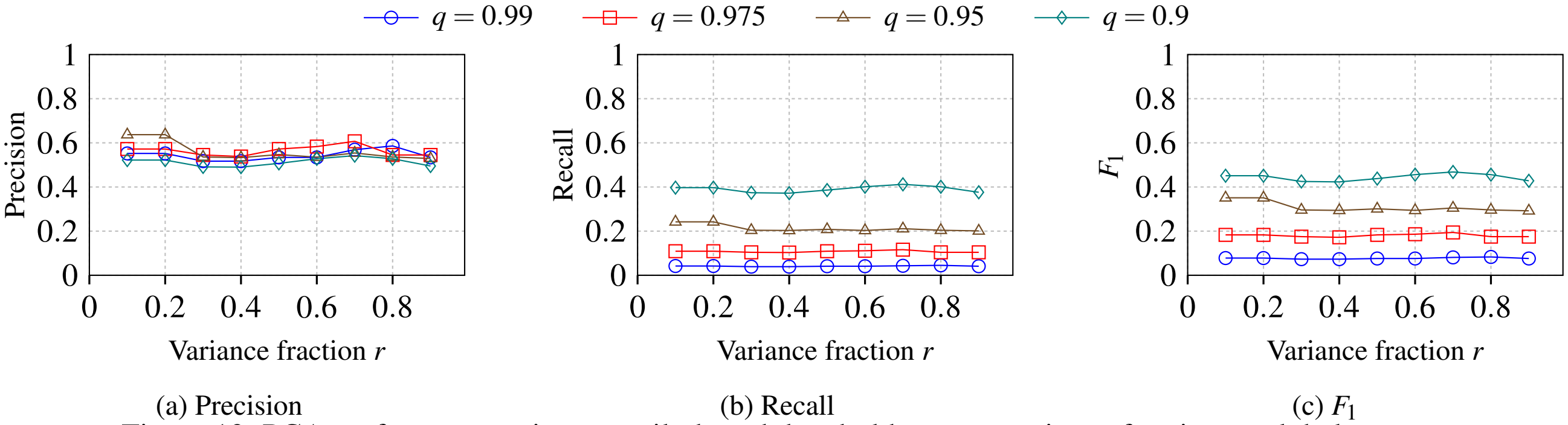
\begin{figure*}[h]
\centering
    \begin{subfigure}[b]{\textwidth}
        \centering
        \pgfplotslegendfromname{qunatilelegend}
        \vspace{-3pt}
    \end{subfigure}
\begin{subfigure}{0.32\textwidth}
\centering
\begin{tikzpicture}
\begin{axis}[
    width=\linewidth,
    height=4cm,
    lineerroraxis,
    xlabel={Variance fraction $r$},
    ylabel={Precision},
    legend pos=south west,
    grid=major,
    ymin=0, ymax=1,
    legend entries={$q=0.99$, $q = 0.975$, $q=0.95$, $q=0.9$},
    legend to name=qunatilelegend,  
    legend columns=4,  
    legend style={
        column sep=3.15ex,
        inner xsep=4pt,
        nodes={inner sep=1pt, text depth=0.15em},
        /tikz/every odd column/.append style={column sep=3pt} 
    }, 
]
\addplot+[mark=o] coordinates {
    (0.1,0.552) (0.2,0.552) (0.3,0.517) (0.4,0.517) (0.5,0.534) (0.6,0.534) (0.7,0.569) (0.8,0.586) (0.9,0.534)
};

\addplot+[mark=square] coordinates {
    (0.1,0.572) (0.2,0.572) (0.3,0.545) (0.4,0.538) (0.5,0.572) (0.6,0.583) (0.7,0.607) (0.8,0.545) (0.9,0.545)
};

\addplot+[mark=triangle] coordinates {
    (0.1,0.637) (0.2,0.637) (0.3,0.536) (0.4,0.533) (0.5,0.547) (0.6,0.535) (0.7,0.554) (0.8,0.536) (0.9,0.529)
};

\addplot+[mark=diamond, teal] coordinates {
    (0.1,0.522) (0.2,0.522) (0.3,0.491) (0.4,0.490) (0.5,0.507) (0.6,0.528) (0.7,0.542) (0.8,0.528) (0.9,0.495)
};

\end{axis}
\end{tikzpicture}
\caption{Precision}
\end{subfigure}
\hfill
%
\begin{subfigure}{0.32\textwidth}
\centering
\begin{tikzpicture}
\begin{axis}[
    width=\linewidth,
    lineerroraxis,
    height=4cm,
    xlabel={Variance fraction $r$},
    ylabel={Recall},
    grid=major,
    ymin=0, ymax=1,
]
\addplot+[mark=o] coordinates {
    (0.1,0.042) (0.2,0.042) (0.3,0.039) (0.4,0.039) (0.5,0.041) (0.6,0.041) (0.7,0.043) (0.8,0.045) (0.9,0.041)
};

\addplot+[mark=square] coordinates {
    (0.1,0.109) (0.2,0.109) (0.3,0.104) (0.4,0.103) (0.5,0.109) (0.6,0.111) (0.7,0.116) (0.8,0.104) (0.9,0.104)
};

\addplot+[mark=triangle] coordinates {
    (0.1,0.242) (0.2,0.242) (0.3,0.204) (0.4,0.203) (0.5,0.208) (0.6,0.203) (0.7,0.211) (0.8,0.204) (0.9,0.201)
};

\addplot+[mark=diamond, teal] coordinates {
    (0.1,0.397) (0.2,0.397) (0.3,0.374) (0.4,0.372) (0.5,0.386) (0.6,0.401) (0.7,0.412) (0.8,0.401) (0.9,0.376)
};

\end{axis}
\end{tikzpicture}
\caption{Recall}
\end{subfigure}
\hfill
%
\begin{subfigure}{0.32\textwidth}
\centering
\begin{tikzpicture}
\begin{axis}[
    width=\linewidth,
    lineerroraxis,
    height=4cm,
    xlabel={Variance fraction $r$},
    ylabel={$F_1$},
    grid=major,
    ymin=0, ymax=1,
]
\addplot+[mark=o] coordinates {
    (0.1,0.078) (0.2,0.078) (0.3,0.073) (0.4,0.073) (0.5,0.076) (0.6,0.076) (0.7,0.081) (0.8,0.083) (0.9,0.076)
};
\addplot+[mark=square] coordinates {
    (0.1,0.183) (0.2,0.183) (0.3,0.175) (0.4,0.172) (0.5,0.183) (0.6,0.186) (0.7,0.194) (0.8,0.175) (0.9,0.175)
};

\addplot+[mark=triangle] coordinates {
    (0.1,0.351) (0.2,0.351) (0.3,0.296) (0.4,0.294) (0.5,0.301) (0.6,0.294) (0.7,0.305) (0.8,0.296) (0.9,0.292)
};

\addplot+[mark=diamond, teal] coordinates {
    (0.1,0.451) (0.2,0.451) (0.3,0.425) (0.4,0.423) (0.5,0.438) (0.6,0.456) (0.7,0.468) (0.8,0.456) (0.9,0.428)
};

\end{axis}
\end{tikzpicture}
\caption{$F_1$}
\end{subfigure}
\vspace{-\baselineskip}
\caption{PCA performance using quantile-based thresholds across variance fractions $r$ global counts.}
\label{fig:pca_quantile_global}
\end{figure*}

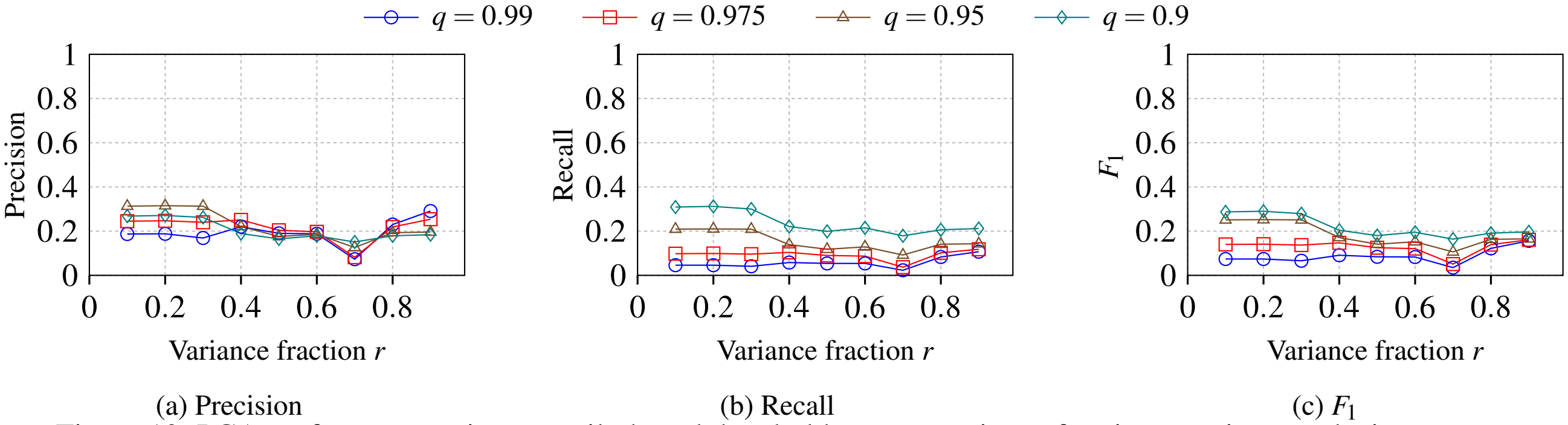
\begin{figure*}[t]
\centering
    \begin{subfigure}[b]{\textwidth}
        \centering
        \pgfplotslegendfromname{qunatilelegend}
        \vspace{-3pt}
    \end{subfigure}
\begin{subfigure}{0.32\textwidth}
\centering
\begin{tikzpicture}
\begin{axis}[
    width=\linewidth,
    height=4cm,
    lineerroraxis,
    xlabel={Variance fraction $r$},
    ylabel={Precision},
    legend pos=south west,
    grid=major,
    ymin=0, ymax=1,
    legend entries={$q=0.99$, $q = 0.975$, $q=0.95$, $q=0.9$},
    legend to name=qunatilelegend,  
    legend columns=4,  
    legend style={
        column sep=3.15ex,
        inner xsep=4pt,
        nodes={inner sep=1pt, text depth=0.15em},
        /tikz/every odd column/.append style={column sep=3pt} 
    }, 
]
\addplot+[mark=o] coordinates {
 (0.1,0.187) (0.2,0.188) (0.3,0.169) (0.4,0.22) (0.5,0.19) (0.6,0.188) (0.7,0.073) (0.8,0.23) (0.9,0.291)
};

\addplot+[mark=square] coordinates {
(0.1,0.245) (0.2,0.247) (0.3,0.24) (0.4,0.251) (0.5,0.204) (0.6,0.197) (0.7,0.082) (0.8,0.219) (0.9,0.254)
};

\addplot+[mark=triangle] coordinates {
 (0.1,0.313) (0.2,0.315) (0.3,0.313) (0.4,0.221) (0.5,0.176) (0.6,0.186) (0.7,0.126) (0.8,0.193) (0.9,0.196)
};

\addplot+[mark=diamond, teal] coordinates {
 (0.1,0.268) (0.2,0.271) (0.3,0.262) (0.4,0.189) (0.5,0.165) (0.6,0.179) (0.7,0.151) (0.8,0.179) (0.9,0.184)
};

\end{axis}
\end{tikzpicture}
\caption{Precision}
\end{subfigure}
\hfill
%
\begin{subfigure}{0.32\textwidth}
\centering
\begin{tikzpicture}
\begin{axis}[
    width=\linewidth,
    lineerroraxis,
    height=4cm,
    xlabel={Variance fraction $r$},
    ylabel={Recall},
    grid=major,
    ymin=0, ymax=1,
]
\addplot+[mark=o] coordinates {
    (0.1,0.046) (0.2,0.046) (0.3,0.041) (0.4,0.058) (0.5,0.054) (0.6,0.054) (0.7,0.023) (0.8,0.083) (0.9,0.107)
};

\addplot+[mark=square] coordinates {
    (0.1,0.098) (0.2,0.099) (0.3,0.096) (0.4,0.104) (0.5,0.09) (0.6,0.087) (0.7,0.037) (0.8,0.102) (0.9,0.118)
};

\addplot+[mark=triangle] coordinates {
    (0.1,0.209) (0.2,0.21) (0.3,0.209) (0.4,0.139) (0.5,0.118) (0.6,0.129) (0.7,0.092) (0.8,0.141) (0.9,0.143)
};

\addplot+[mark=diamond, teal] coordinates {
    (0.1,0.309) (0.2,0.312) (0.3,0.3) (0.4,0.221) (0.5,0.199) (0.6,0.215) (0.7,0.179) (0.8,0.206) (0.9,0.212)
};

\end{axis}
\end{tikzpicture}
\caption{Recall}
\end{subfigure}
\hfill
%
\begin{subfigure}{0.32\textwidth}
\centering
\begin{tikzpicture}
\begin{axis}[
    width=\linewidth,
    lineerroraxis,
    height=4cm,
    xlabel={Variance fraction $r$},
    ylabel={$F_1$},
    grid=major,
    ymin=0, ymax=1,
]
\addplot+[mark=o] coordinates {
    (0.1,0.074) (0.2,0.074) (0.3,0.066) (0.4,0.091) (0.5,0.084) (0.6,0.083) (0.7,0.035) (0.8,0.122) (0.9,0.156)
};
\addplot+[mark=square] coordinates {
    (0.1,0.14) (0.2,0.141) (0.3,0.137) (0.4,0.147) (0.5,0.125) (0.6,0.121) (0.7,0.051) (0.8,0.139) (0.9,0.161)
};

\addplot+[mark=triangle] coordinates {
    (0.1,0.251) (0.2,0.252) (0.3,0.251) (0.4,0.171) (0.5,0.141) (0.6,0.152) (0.7,0.106) (0.8,0.163) (0.9,0.165)
};

\addplot+[mark=diamond, teal] coordinates {
    (0.1,0.287) (0.2,0.29) (0.3,0.279) (0.4,0.204) (0.5,0.18) (0.6,0.195) (0.7,0.164) (0.8,0.191) (0.9,0.197)
};

\end{axis}
\end{tikzpicture}
\caption{$F_1$}
\end{subfigure}
\vspace{-\baselineskip}
\caption{PCA performance using quantile-based thresholds  across variance fractions $r$ using per-device counts.}
\label{fig:pca_quantile_device}
\end{figure*}
\para{PCA}
We evaluate \textit{Principal Component Analysis (PCA)} as a classical unsupervised baseline. PCA models correlations among template occurrences and flags anomalies as deviations from the dominant subspace of normal behavior. For each 30-minute window, we compute a template count vector, forming
\[
X \in \mathbb{R}^{T \times N}
\]
where \(T\) is the number of windows and \(N\) the number of distinct templates (BGL has 5{,}776 non-empty windows). We run both \emph{global} PCA on counts aggregated across all machines and \emph{per-device} PCA on separate time series per device. We standardize features to zero mean and unit variance and fit PCA on the full dataset, retaining components to explain a fraction \(r \in \{0.1,0.2,\ldots,0.9\}\).

For each window \(x_i\), we compute its reconstruction error:
\[
e_i = \|x_i - \hat{x}_i\|_2^2, \qquad \hat{x}_i = P P^\top x_i
\]
where \(P\) is the matrix of retained principal components.

We use reconstruction error as the anomaly score and apply two standard thresholds: (i) \textit{quantile-based}, flagging windows above the \(q\)\textsuperscript{th} quantile (\(q \in \{0.99,0.975,0.95,0.9\}\)); and (ii) \textit{z-score-based}, using \(\mu+z\sigma\) (\(z \in \{3.0,2.5,2.0,1.5\}\)). For each \(r\) and threshold choice, we report window-level precision/recall/F1 (\cref{fig:pca_quantile_global,fig:pca_quantile_device,fig:pca_zscore_global,fig:pca_zscore_device}).
We use the best hyperparameters (best $F_1$) from our ablations in the main paper: for global aggregation, quantile thresholding with \(q=0.9\) gives the highest $F_1$ with \(r=0.7\). However, for aggregation per-device, we observe a higher precision across all $r$ values with thresholding based on z-scores. Hence, we use $z=1.5$ and $r=0.2$.


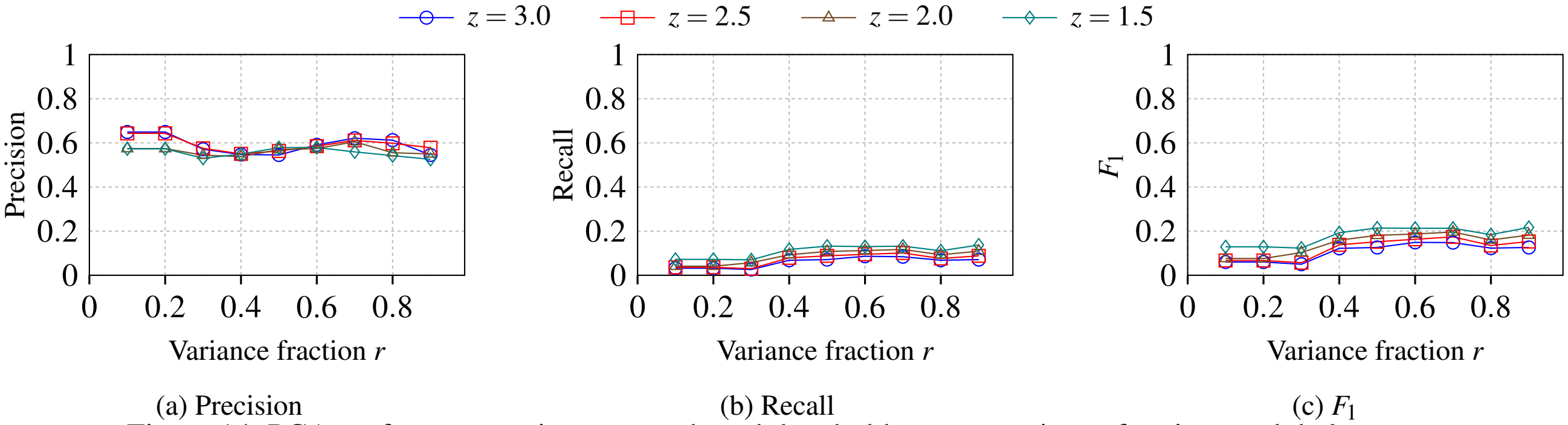
\begin{figure*}[t]
\centering
\begin{subfigure}[b]{\textwidth}
    \centering
    \pgfplotslegendfromname{zscorelegend}
    \vspace{-3pt}
\end{subfigure}
\begin{subfigure}{0.32\textwidth}
\centering
\begin{tikzpicture}
\begin{axis}[width=\linewidth, lineerroraxis, height=4cm,xlabel={Variance fraction $r$},ylabel={{ Precision }},legend pos=south east,grid=major,ymin=0, ymax=1,
    legend entries={$z=3.0$, $z = 2.5$, $z=2.0$, $z=1.5$},
    legend to name=zscorelegend,  
    legend columns=4,  
    legend style={
        column sep=3.15ex,
        inner xsep=4pt,
        nodes={inner sep=1pt, text depth=0.15em},
        /tikz/every odd column/.append style={column sep=3pt} 
    }, 
]
\addplot+[mark=o] coordinates {
    (0.1,0.649) (0.2,0.649) (0.3,0.571) (0.4,0.547) (0.5,0.545) (0.6,0.591) (0.7,0.621) (0.8,0.612) (0.9,0.545)
};

\addplot+[mark=square] coordinates {
    (0.1,0.643) (0.2,0.643) (0.3,0.575) (0.4,0.550) (0.5,0.563) (0.6,0.585) (0.7,0.611) (0.8,0.598) (0.9,0.578)
};

\addplot+[mark=triangle] coordinates {
    (0.1,0.574) (0.2,0.574) (0.3,0.544) (0.4,0.538) (0.5,0.569) (0.6,0.574) (0.7,0.605) (0.8,0.555) (0.9,0.550)
};

\addplot+[mark=diamond,teal] coordinates {
    (0.1,0.573) (0.2,0.573) (0.3,0.530) (0.4,0.549) (0.5,0.578) (0.6,0.579) (0.7,0.559) (0.8,0.542) (0.9,0.525)
};

\end{axis}
\end{tikzpicture}
\caption{Precision}
\end{subfigure}
\hfill
\begin{subfigure}{0.32\textwidth}
\centering
\begin{tikzpicture}
\begin{axis}[width=\linewidth, lineerroraxis,height=4cm,xlabel={Variance fraction $r$},ylabel={{ Recall }},legend pos=south east,grid=major,ymin=0, ymax=1,]
\addplot+[mark=o] coordinates {
    (0.1,0.032) (0.2,0.032) (0.3,0.026) (0.4,0.068) (0.5,0.071) (0.6,0.086) (0.7,0.084) (0.8,0.068) (0.9,0.071)
};
\addplot+[mark=square] coordinates {
    (0.1,0.036) (0.2,0.036) (0.3,0.030) (0.4,0.079) (0.5,0.088) (0.6,0.095) (0.7,0.101) (0.8,0.076) (0.9,0.088)
};
\addplot+[mark=triangle] coordinates {
    (0.1,0.041) (0.2,0.041) (0.3,0.057) (0.4,0.093) (0.5,0.108) (0.6,0.112) (0.7,0.117) (0.8,0.093) (0.9,0.109)
};
\addplot+[mark=diamond,teal] coordinates {
    (0.1,0.072) (0.2,0.072) (0.3,0.070) (0.4,0.117) (0.5,0.132) (0.6,0.130) (0.7,0.132) (0.8,0.111) (0.9,0.137)
};
\end{axis}
\end{tikzpicture}
\caption{Recall}
\end{subfigure}
\hfill
\begin{subfigure}{0.32\textwidth}
\centering
\begin{tikzpicture}
\begin{axis}[width=\linewidth,lineerroraxis,height=4cm,xlabel={Variance fraction $r$},ylabel={{ $F_1$ }},legend pos=south east,grid=major,ymin=0, ymax=1,]
\addplot+[mark=o] coordinates {
    (0.1,0.060) (0.2,0.060) (0.3,0.050) (0.4,0.122) (0.5,0.126) (0.6,0.149) (0.7,0.148) (0.8,0.123) (0.9,0.126)
};
\addplot+[mark=square] coordinates {
    (0.1,0.067) (0.2,0.067) (0.3,0.057) (0.4,0.138) (0.5,0.152) (0.6,0.163) (0.7,0.174) (0.8,0.135) (0.9,0.153)
};
\addplot+[mark=triangle] coordinates {
    (0.1,0.076) (0.2,0.076) (0.3,0.103) (0.4,0.159) (0.5,0.181) (0.6,0.187) (0.7,0.196) (0.8,0.160) (0.9,0.182)
};
\addplot+[mark=diamond,teal] coordinates {
    (0.1,0.129) (0.2,0.129) (0.3,0.123) (0.4,0.193) (0.5,0.214) (0.6,0.213) (0.7,0.213) (0.8,0.184) (0.9,0.217)
};
\end{axis}
\end{tikzpicture}
\caption{$F_1$}
\end{subfigure}
\vspace{-\baselineskip}
\caption{PCA performance using z-score-based thresholds across variance fractions $r$ global counts.}
\label{fig:pca_zscore_global}
\end{figure*}


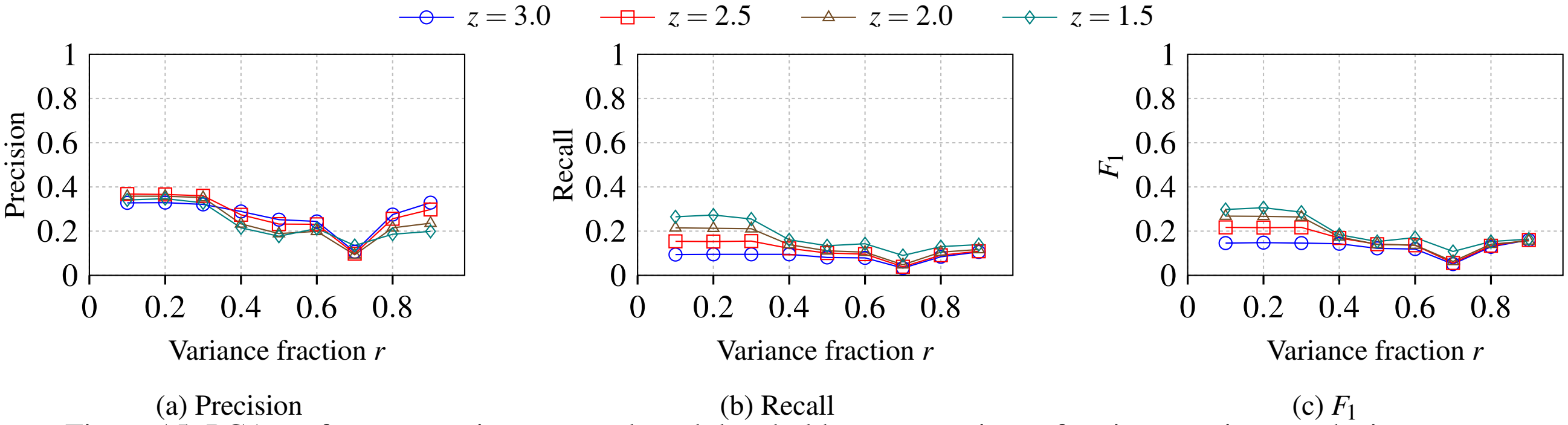
\begin{figure*}[t]
\centering
\begin{subfigure}[b]{\textwidth}
    \centering
    \pgfplotslegendfromname{zscorelegend}
    \vspace{-3pt}
\end{subfigure}
\begin{subfigure}{0.32\textwidth}
\centering
\begin{tikzpicture}
\begin{axis}[width=\linewidth, lineerroraxis, height=4cm,xlabel={Variance fraction $r$},ylabel={{ Precision }},legend pos=south east,grid=major,ymin=0, ymax=1,
    legend entries={$z=3.0$, $z = 2.5$, $z=2.0$, $z=1.5$},
    legend to name=zscorelegend,  
    legend columns=4,  
    legend style={
        column sep=3.15ex,
        inner xsep=4pt,
        nodes={inner sep=1pt, text depth=0.15em},
        /tikz/every odd column/.append style={column sep=3pt} 
    }, 
]
\addplot+[mark=o] coordinates {
     (0.1,0.328) (0.2,0.329) (0.3,0.321) (0.4,0.289) (0.5,0.252) (0.6,0.244) (0.7,0.107) (0.8,0.275) (0.9,0.329)
};

\addplot+[mark=square] coordinates {
     (0.1,0.368) (0.2,0.366) (0.3,0.36) (0.4,0.274) (0.5,0.232) (0.6,0.231) (0.7,0.098) (0.8,0.256) (0.9,0.298)
};

\addplot+[mark=triangle] coordinates {
     (0.1,0.358) (0.2,0.358) (0.3,0.352) (0.4,0.233) (0.5,0.189) (0.6,0.199) (0.7,0.093) (0.8,0.215) (0.9,0.236)
};

\addplot+[mark=diamond,teal] coordinates {
    (0.1,0.341) (0.2,0.347) (0.3,0.328) (0.4,0.215) (0.5,0.177) (0.6,0.212) (0.7,0.135) (0.8,0.186) (0.9,0.199)
};

\end{axis}
\end{tikzpicture}
\caption{Precision}
\end{subfigure}
\hfill
\begin{subfigure}{0.32\textwidth}
\centering
\begin{tikzpicture}
\begin{axis}[width=\linewidth, lineerroraxis,height=4cm,xlabel={Variance fraction $r$},ylabel={{ Recall }},legend pos=south east,grid=major,ymin=0, ymax=1,]
\addplot+[mark=o] coordinates {
    (0.1,0.094) (0.2,0.095) (0.3,0.095) (0.4,0.095) (0.5,0.081) (0.6,0.079) (0.7,0.033) (0.8,0.084) (0.9,0.106)
};
\addplot+[mark=square] coordinates {
    (0.1,0.154) (0.2,0.153) (0.3,0.155) (0.4,0.122) (0.5,0.101) (0.6,0.096) (0.7,0.039) (0.8,0.091) (0.9,0.109)
};
\addplot+[mark=triangle] coordinates {
    (0.1,0.215) (0.2,0.213) (0.3,0.211) (0.4,0.139) (0.5,0.111) (0.6,0.105) (0.7,0.048) (0.8,0.105) (0.9,0.117)
};
\addplot+[mark=diamond,teal] coordinates {
    (0.1,0.265) (0.2,0.273) (0.3,0.255) (0.4,0.161) (0.5,0.134) (0.6,0.143) (0.7,0.09) (0.8,0.13) (0.9,0.139)
};
\end{axis}
\end{tikzpicture}
\caption{Recall}
\end{subfigure}
\hfill
\begin{subfigure}{0.32\textwidth}
\centering
\begin{tikzpicture}
\begin{axis}[width=\linewidth,lineerroraxis,height=4cm,xlabel={Variance fraction $r$},ylabel={{ $F_1$ }},legend pos=south east,grid=major,ymin=0, ymax=1,]
\addplot+[mark=o] coordinates {
    (0.1,0.146) (0.2,0.148) (0.3,0.146) (0.4,0.143) (0.5,0.122) (0.6,0.119) (0.7,0.051) (0.8,0.129) (0.9,0.16)
};
\addplot+[mark=square] coordinates {
    (0.1,0.217) (0.2,0.216) (0.3,0.217) (0.4,0.169) (0.5,0.141) (0.6,0.136) (0.7,0.056) (0.8,0.134) (0.9,0.16)
};
\addplot+[mark=triangle] coordinates {
    (0.1,0.268) (0.2,0.267) (0.3,0.264) (0.4,0.174) (0.5,0.14) (0.6,0.137) (0.7,0.063) (0.8,0.141) (0.9,0.156)
};
\addplot+[mark=diamond,teal] coordinates {
    (0.1,0.298) (0.2,0.306) (0.3,0.286) (0.4,0.184) (0.5,0.153) (0.6,0.171) (0.7,0.108) (0.8,0.153) (0.9,0.164)
};
\end{axis}
\end{tikzpicture}
\caption{$F_1$}
\end{subfigure}
\vspace{-\baselineskip}
\caption{PCA performance using z-score-based thresholds across variance fractions $r$ using per-device counts}
\label{fig:pca_zscore_device}
\end{figure*}


\noindent
\para{DeepLog}
DeepLog~\cite{deeplog} models sequential dependencies among log templates by predicting the next template ID from the preceding IDs. For each log entry, we form a sequence of prior template IDs and train an LSTM predictor that outputs a ranked list of likely next templates. We use the authors' official implementation\footnote{\url{https://github.com/Thijsvanede/DeepLog}} with default settings (sequence length 20, 10 training epochs, and the original architecture and optimization).

In BGL, DeepLog is trained on all logs assuming that there are no labels to reflect the practical scenario. We sweep the training fraction from 5\% to 80\% using chronological splits: for the fraction $\alpha$, we train in the first $\alpha T$ windows (out of 10{,}306) and test on the remainder.

At test time, DeepLog predicts the next template ID per log and flags it as anomalous if the true next ID is not in the top-$k$ predictions; we sweep $k$ to vary the prediction breadth. We then derive window-level labels by marking a 30-minute window (global or per-device) anomalous if it contains any flagged log.
We compute window-level precision/recall/F$_1$ for both at global-level and per-device-level, and they follow the trend from the original DeepLog paper. \Cref{fig:deeplog_global,fig:deeplog_device} shows performance across training fractions and $k$. We set the training fraction to 30\% based on the best result from parameter sweeping.
\begin{figure*}[t]
\centering
    \begin{subfigure}[b]{\textwidth}
        \centering
        \pgfplotslegendfromname{deeploglegend}
        \vspace{-3pt}
    \end{subfigure}
\begin{subfigure}{0.32\textwidth}
\centering
\begin{tikzpicture}
\begin{axis}[width=\linewidth,height=4cm,lineerroraxis,xlabel={Training fraction},ylabel={{ Precision }},legend pos=south east,grid=major,ymin=0, ymax=1,
legend entries={$k=1$, $k = 3$, $k=6$, $k=10$},
    legend to name=deeploglegend,  
    legend columns=4,  
    legend style={
        column sep=3.15ex,
        inner xsep=4pt,
        nodes={inner sep=1pt, text depth=0.15em},
        /tikz/every odd column/.append style={column sep=3pt} 
    }, ]
\addplot+[mark=o] coordinates {
    (0.05,0.140) (0.10,0.144) (0.20,0.155) (0.30,0.159) (0.40,0.149) (0.50,0.131) (0.60,0.123) (0.70,0.131) (0.80,0.128)
};

\addplot+[mark=square] coordinates {
    (0.05,0.141) (0.10,0.151) (0.20,0.176) (0.30,0.180) (0.40,0.170) (0.50,0.143) (0.60,0.133) (0.70,0.139) (0.80,0.130)
};

\addplot+[mark=triangle] coordinates {
    (0.05,0.147) (0.10,0.153) (0.20,0.182) (0.30,0.198) (0.40,0.181) (0.50,0.157) (0.60,0.143) (0.70,0.139) (0.80,0.133)
};

\addplot+[mark=diamond, teal] coordinates {
    (0.05,0.156) (0.10,0.154) (0.20,0.193) (0.30,0.205) (0.40,0.194) (0.50,0.159) (0.60,0.146) (0.70,0.141) (0.80,0.136)
};
\end{axis}
\end{tikzpicture}
\caption{Precision}
\end{subfigure}
\hfill
\begin{subfigure}{0.32\textwidth}
\centering
\begin{tikzpicture}
\begin{axis}[width=\linewidth,height=4cm,lineerroraxis,xlabel={Training fraction},ylabel={{ Recall }},legend pos=south east,grid=major,ymin=0, ymax=1]
\addplot+[mark=o] coordinates {
    (0.05,1.000) (0.10,1.000) (0.20,1.000) (0.30,1.000) (0.40,1.000) (0.50,0.997) (0.60,1.000) (0.70,0.995) (0.80,1.000)
};

\addplot+[mark=square] coordinates {
    (0.05,0.999) (0.10,1.000) (0.20,1.000) (0.30,1.000) (0.40,1.000) (0.50,0.994) (0.60,0.992) (0.70,0.995) (0.80,1.000)
};
\addplot+[mark=triangle] coordinates {
    (0.05,0.999) (0.10,1.000) (0.20,1.000) (0.30,1.000) (0.40,1.000) (0.50,0.991) (0.60,0.980) (0.70,0.978) (0.80,1.000)
};
\addplot+[mark=diamond, teal] coordinates {
    (0.05,0.999) (0.10,1.000) (0.20,1.000) (0.30,1.000) (0.40,0.993) (0.50,0.991) (0.60,0.976) (0.70,0.978) (0.80,0.991)
};

\end{axis}
\end{tikzpicture}
\caption{Recall}
\end{subfigure}
\hfill
\begin{subfigure}{0.32\textwidth}
\centering
\begin{tikzpicture}
\begin{axis}[width=\linewidth,height=4cm,lineerroraxis,xlabel={Training fraction},ylabel={{ $F_1$ }},legend pos=south east,grid=major,ymin=0, ymax=1]
\addplot+[mark=o] coordinates {
    (0.05,0.246) (0.10,0.252) (0.20,0.268) (0.30,0.274) (0.40,0.260) (0.50,0.232) (0.60,0.219) (0.70,0.232) (0.80,0.227)
};
\addplot+[mark=square] coordinates {
    (0.05,0.247) (0.10,0.263) (0.20,0.299) (0.30,0.306) (0.40,0.290) (0.50,0.250) (0.60,0.234) (0.70,0.244) (0.80,0.230)
};
\addplot+[mark=triangle] coordinates {
    (0.05,0.257) (0.10,0.265) (0.20,0.308) (0.30,0.330) (0.40,0.307) (0.50,0.271) (0.60,0.250) (0.70,0.244) (0.80,0.235)
};
\addplot+[mark=diamond, teal] coordinates {
    (0.05,0.269) (0.10,0.267) (0.20,0.324) (0.30,0.341) (0.40,0.325) (0.50,0.274) (0.60,0.254) (0.70,0.246) (0.80,0.239)
};

\end{axis}
\end{tikzpicture}
\caption{$F_1$}
\end{subfigure}
\caption{DeepLog performance vs.~training fraction at global-level.}
\label{fig:deeplog_global}
\end{figure*}
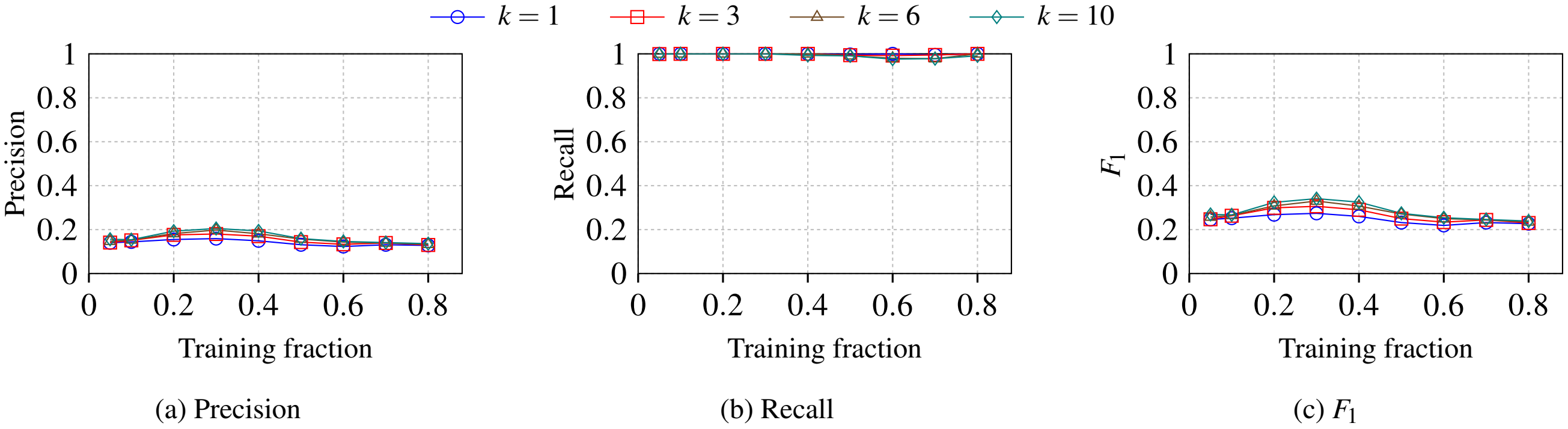
\begin{figure*}[t]
\centering
    \begin{subfigure}[b]{\textwidth}
        \centering
        \pgfplotslegendfromname{deeploglegend}
        \vspace{-3pt}
    \end{subfigure}
\begin{subfigure}{0.32\textwidth}
\centering
\begin{tikzpicture}
\begin{axis}[width=\linewidth,height=4cm,lineerroraxis,xlabel={Training fraction},ylabel={{ Precision }},legend pos=south east,grid=major,ymin=0, ymax=1]
\addplot+[mark=o] coordinates {
    (0.05,0.157) (0.1,0.105) (0.2,0.146) (0.3,0.179) (0.4,0.186) (0.5,0.13) (0.6,0.121) (0.7,0.122) (0.8,0.135)
};

\addplot+[mark=square] coordinates {
    (0.05,0.166) (0.1,0.146) (0.2,0.16) (0.3,0.196) (0.4,0.201) (0.5,0.127) (0.6,0.124) (0.7,0.125) (0.8,0.137)
};

\addplot+[mark=triangle] coordinates {
    (0.05,0.203) (0.1,0.152) (0.2,0.165) (0.3,0.201) (0.4,0.196) (0.5,0.129) (0.6,0.129) (0.7,0.123) (0.8,0.131)
};

\addplot+[mark=diamond, teal] coordinates {
    (0.05,0.2) (0.1,0.158) (0.2,0.167) (0.3,0.204) (0.4,0.192) (0.5,0.132) (0.6,0.128) (0.7,0.124) (0.8,0.042)
};
\end{axis}
\end{tikzpicture}
\caption{Precision}
\end{subfigure}
\hfill
\begin{subfigure}{0.32\textwidth}
\centering
\begin{tikzpicture}
\begin{axis}[width=\linewidth,height=4cm,lineerroraxis,xlabel={Training fraction},ylabel={{ Recall }},legend pos=south east,grid=major,ymin=0, ymax=1]
\addplot+[mark=o] coordinates {
    (0.05,0.995) (0.1,1.0) (0.2,1.0) (0.3,1.0) (0.4,0.996) (0.5,0.977) (0.6,0.992) (0.7,1.0) (0.8,1.0)
};

\addplot+[mark=square] coordinates {
    (0.05,0.992) (0.1,1.0) (0.2,0.992) (0.3,1.0) (0.4,0.98) (0.5,0.874) (0.6,0.935) (0.7,0.978) (0.8,0.994)
};
\addplot+[mark=triangle] coordinates {
    (0.05,0.992) (0.1,1.0) (0.2,0.991) (0.3,1.0) (0.4,0.906) (0.5,0.815) (0.6,0.909) (0.7,0.915) (0.8,0.912)
};
\addplot+[mark=diamond, teal] coordinates {
    (0.05,0.888) (0.1,1.0) (0.2,0.99) (0.3,1.0) (0.4,0.856) (0.5,0.776) (0.6,0.868) (0.7,0.905) (0.8,0.258)
};

\end{axis}
\end{tikzpicture}
\caption{Recall}
\end{subfigure}
\hfill
\begin{subfigure}{0.32\textwidth}
\centering
\begin{tikzpicture}
\begin{axis}[width=\linewidth,height=4cm,lineerroraxis,xlabel={Training fraction},ylabel={{ $F_1$ }},legend pos=south east,grid=major,ymin=0, ymax=1]
\addplot+[mark=o] coordinates {
    (0.05,0.271) (0.1,0.19) (0.2,0.255) (0.3,0.304) (0.4,0.314) (0.5,0.229) (0.6,0.216) (0.7,0.217) (0.8,0.237)
};
\addplot+[mark=square] coordinates {
     (0.05,0.284) (0.1,0.255) (0.2,0.276) (0.3,0.328) (0.4,0.334) (0.5,0.222) (0.6,0.219) (0.7,0.222) (0.8,0.241)
};
\addplot+[mark=triangle] coordinates {
    (0.05,0.337) (0.1,0.264) (0.2,0.282) (0.3,0.334) (0.4,0.323) (0.5,0.223) (0.6,0.225) (0.7,0.216) (0.8,0.229)
};
\addplot+[mark=diamond, teal] coordinates {
    (0.05,0.326) (0.1,0.273) (0.2,0.286) (0.3,0.339) (0.4,0.314) (0.5,0.226) (0.6,0.222) (0.7,0.219) (0.8,0.073)
};

\end{axis}
\end{tikzpicture}
\caption{$F_1$}
\end{subfigure}
\caption{DeepLog performance vs.~training fraction at per-device-level.}
\label{fig:deeplog_device}
\end{figure*}
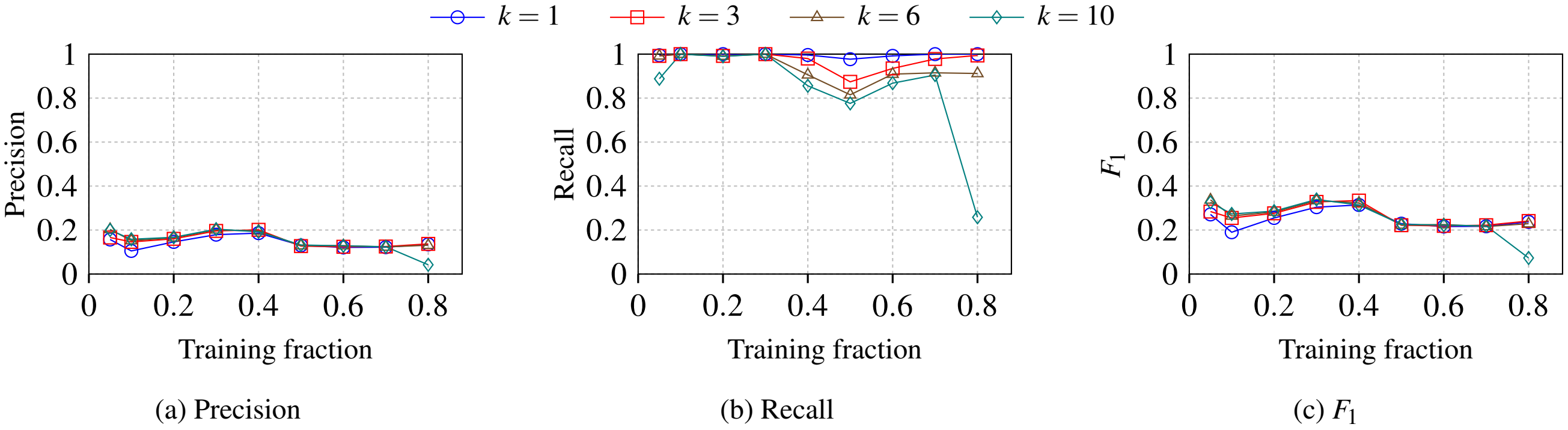

\noindent
\para{Invariants Mining}
We implement Invariants Mining (IM) using Loglizer\footnote{\url{https://github.com/logpai/loglizer}}, which follows the original method~\cite{invariants-mining}. Each 30-minute window is encoded as a template count vector $x\in\mathbb{R}^m$ (with $x_i$ the count of template $i$), forming $X\in\mathbb{R}^{n\times m}$. IM first estimates an invariant subspace via SVD of $X^\top X$, selecting right-singular vectors whose projections stay near zero for at least a fraction $p$ of windows (within tolerance $\epsilon$). It then searches this space for sparse integer invariants by enumerating small template subsets, extracting a minimum-eigenvalue eigenvector, rescaling to integer coefficients, and retaining relations with high support; the search prunes redundant combinations and stops once it finds a full set of independent invariants. 

At test time, a window breaks an invariant over templates $S$ with integer coefficients $\theta$ if $|x_S^\top\theta|$ exceeds a small tolerance; we label a window anomalous if it breaks any invariant. We evaluate both Global (counts aggregated across devices per window) and per-device (counts per device per window) settings, sweeping $p$ and training fraction. \Cref{fig:inv_global,fig:inv_device} motivates our choices of 70\% training with $p=0.98$ (Global) and 80\% training with $p=0.75$ (per-device).



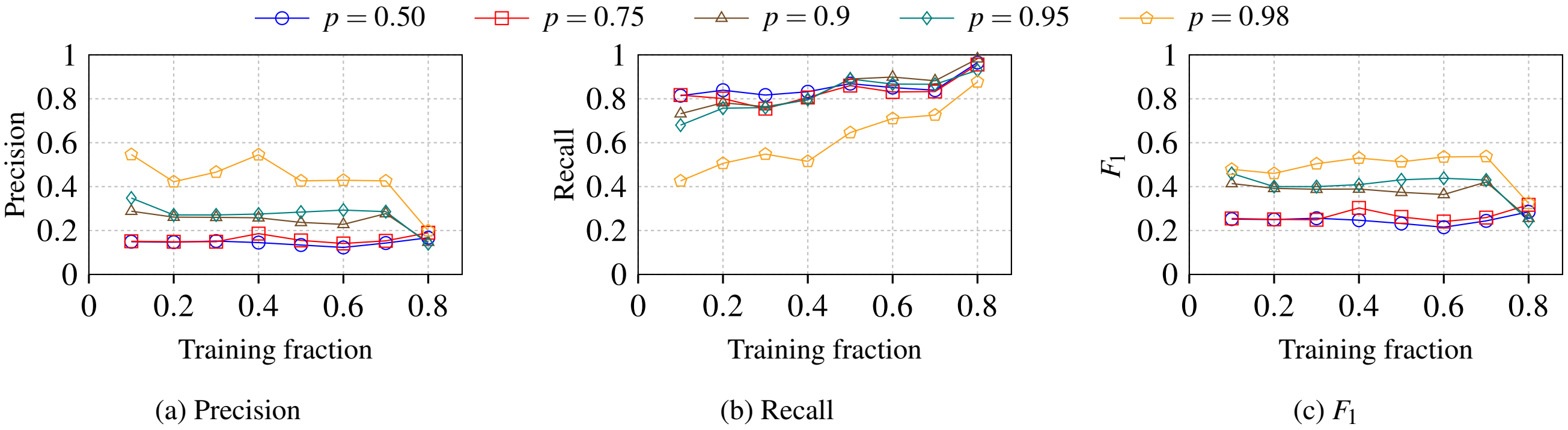
\begin{figure*}[t]
\centering
    \begin{subfigure}[b]{\textwidth}
        \centering
        \pgfplotslegendfromname{invlegend}
        \vspace{-3pt}
    \end{subfigure}
\begin{subfigure}{0.32\textwidth}
\centering
\begin{tikzpicture}
\begin{axis}[width=\linewidth,height=4cm,lineerroraxis,xlabel={Training fraction},ylabel={{ Precision }},legend pos=south east,grid=major,ymin=0, ymax=1,
legend entries={$p=0.50$, $p = 0.75$, $p=0.9$, $p=0.95$, $p=0.98$},
    legend to name=invlegend,  
    legend columns=5,  
    legend style={
        column sep=3.15ex,
        inner xsep=4pt,
        nodes={inner sep=1pt, text depth=0.15em},
        /tikz/every odd column/.append style={column sep=3pt} 
    }, ]
\addplot+[mark=o] coordinates {
    (0.1,0.149) (0.2,0.147) (0.3,0.152) (0.4,0.145) (0.5,0.134) (0.6,0.123) (0.7,0.143) (0.8,0.167)
};

\addplot+[mark=square] coordinates {
    (0.1,0.151) (0.2,0.149) (0.3,0.149) (0.4,0.186) (0.5,0.155) (0.6,0.141) (0.7,0.153) (0.8,0.19)
};

\addplot+[mark=triangle] coordinates {
    (0.1,0.288) (0.2,0.261) (0.3,0.26) (0.4,0.258) (0.5,0.237) (0.6,0.228) (0.7,0.277) (0.8,0.147)
};

\addplot+[mark=diamond, teal] coordinates {
     (0.1,0.348) (0.2,0.271) (0.3,0.271) (0.4,0.275) (0.5,0.284) (0.6,0.293) (0.7,0.286) (0.8,0.14)
};

\addplot+[mark=pentagon, YellowOrange] coordinates {
    (0.1,0.546) (0.2,0.422) (0.3,0.466) (0.4,0.545) (0.5,0.426) (0.6,0.429) (0.7,0.426) (0.8,0.199)
};
\end{axis}
\end{tikzpicture}
\caption{Precision}
\end{subfigure}
\hfill
\begin{subfigure}{0.32\textwidth}
\centering
\begin{tikzpicture}
\begin{axis}[width=\linewidth,height=4cm,lineerroraxis,xlabel={Training fraction},ylabel={{ Recall }},legend pos=south east,grid=major,ymin=0, ymax=1]
\addplot+[mark=o] coordinates {
    (0.1,0.814) (0.2,0.839) (0.3,0.817) (0.4,0.832) (0.5,0.869) (0.6,0.851) (0.7,0.839) (0.8,0.965)
};

\addplot+[mark=square] coordinates {
    (0.1,0.817) (0.2,0.801) (0.3,0.755) (0.4,0.806) (0.5,0.86) (0.6,0.831) (0.7,0.833) (0.8,0.956)
};

\addplot+[mark=triangle] coordinates {
    (0.1,0.732) (0.2,0.782) (0.3,0.764) (0.4,0.795) (0.5,0.89) (0.6,0.899) (0.7,0.882) (0.8,0.982)
};

\addplot+[mark=diamond, teal] coordinates {
    (0.1,0.68) (0.2,0.757) (0.3,0.76) (0.4,0.797) (0.5,0.89) (0.6,0.867) (0.7,0.866) (0.8,0.93)
};

\addplot+[mark=pentagon, YellowOrange] coordinates {
    (0.1,0.426) (0.2,0.506) (0.3,0.548) (0.4,0.515) (0.5,0.646) (0.6,0.71) (0.7,0.726) (0.8,0.877)
};
\end{axis}
\end{tikzpicture}
\caption{Recall}
\end{subfigure}
\hfill
\begin{subfigure}{0.32\textwidth}
\centering
\begin{tikzpicture}
\begin{axis}[width=\linewidth,height=4cm,lineerroraxis,xlabel={Training fraction},ylabel={{ $F_1$ }},legend pos=south east,grid=major,ymin=0, ymax=1]
\addplot+[mark=o] coordinates {
    (0.1,0.252) (0.2,0.25) (0.3,0.256) (0.4,0.247) (0.5,0.232) (0.6,0.215) (0.7,0.244) (0.8,0.285)
};

\addplot+[mark=square] coordinates {
    (0.1,0.255) (0.2,0.251) (0.3,0.249) (0.4,0.303) (0.5,0.262) (0.6,0.241) (0.7,0.259) (0.8,0.317)
};

\addplot+[mark=triangle] coordinates {
    (0.1,0.414) (0.2,0.392) (0.3,0.388) (0.4,0.389) (0.5,0.374) (0.6,0.364) (0.7,0.421) (0.8,0.256)
};

\addplot+[mark=diamond, teal] coordinates {
    (0.1,0.46) (0.2,0.4) (0.3,0.4) (0.4,0.409) (0.5,0.431) (0.6,0.438) (0.7,0.43) (0.8,0.243)
};

\addplot+[mark=pentagon, YellowOrange] coordinates {
    (0.1,0.479) (0.2,0.46) (0.3,0.504) (0.4,0.53) (0.5,0.513) (0.6,0.535) (0.7,0.537) (0.8,0.324)
};
\end{axis}
\end{tikzpicture}
\caption{$F_1$}
\end{subfigure}
\caption{Invariants Mining performance vs. training fraction ($p$) at global-level.}
\label{fig:inv_global}
\end{figure*}
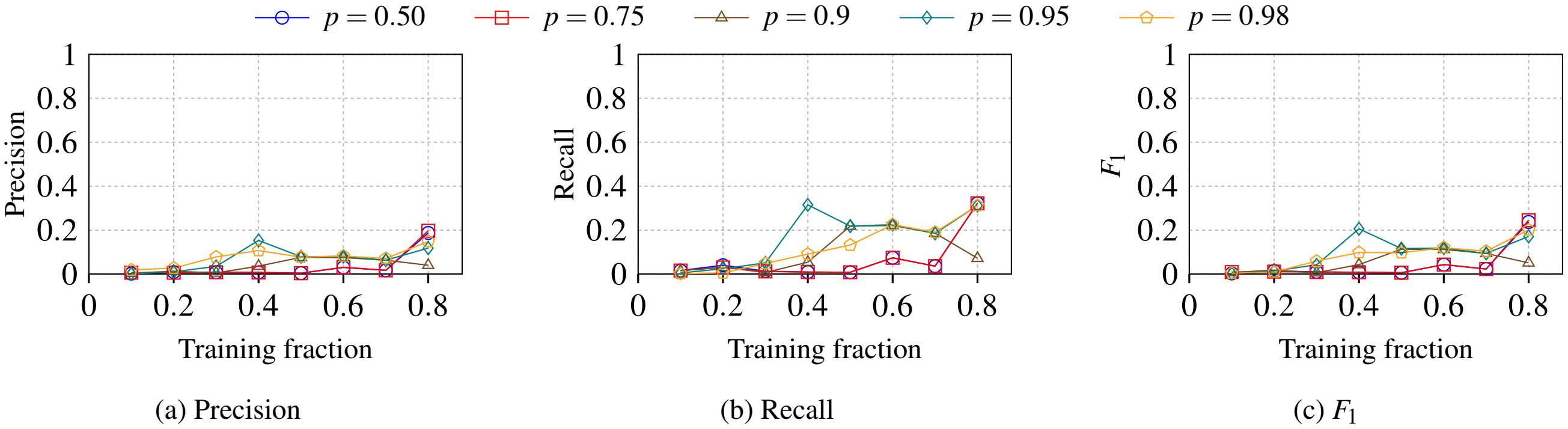
\begin{figure*}[t]
\centering
    \begin{subfigure}[b]{\textwidth}
        \centering
        \pgfplotslegendfromname{invlegend}
        \vspace{-3pt}
    \end{subfigure}
\begin{subfigure}{0.32\textwidth}
\centering
\begin{tikzpicture}
\begin{axis}[width=\linewidth,height=4cm,lineerroraxis,xlabel={Training fraction},ylabel={{ Precision }},legend pos=south east,grid=major,ymin=0, ymax=1]
\addplot+[mark=o] coordinates {
    (0.1,0.002) (0.2,0.009) (0.3,0.008) (0.4,0.007) (0.5,0.004) (0.6,0.03) (0.7,0.017) (0.8,0.187)
};

\addplot+[mark=square] coordinates {
    (0.1,0.006) (0.2,0.006) (0.3,0.008) (0.4,0.007) (0.5,0.004) (0.6,0.031) (0.7,0.017) (0.8,0.197)
};

\addplot+[mark=triangle] coordinates {
    (0.1,0.004) (0.2,0.013) (0.3,0.005) (0.4,0.036) (0.5,0.076) (0.6,0.075) (0.7,0.063) (0.8,0.04)
};

\addplot+[mark=diamond, teal] coordinates {
     (0.1,0.001) (0.2,0.01) (0.3,0.035) (0.4,0.153) (0.5,0.079) (0.6,0.08) (0.7,0.063) (0.8,0.118)
};

\addplot+[mark=pentagon, YellowOrange] coordinates {
    (0.1,0.019) (0.2,0.027) (0.3,0.078) (0.4,0.107) (0.5,0.077) (0.6,0.082) (0.7,0.071) (0.8,0.148)
};
\end{axis}
\end{tikzpicture}
\caption{Precision}
\end{subfigure}
\hfill
\begin{subfigure}{0.32\textwidth}
\centering
\begin{tikzpicture}
\begin{axis}[width=\linewidth,height=4cm,lineerroraxis,xlabel={Training fraction},ylabel={{ Recall }},legend pos=south east,grid=major,ymin=0, ymax=1]
\addplot+[mark=o] coordinates {
    (0.1,0.016) (0.2,0.04) (0.3,0.013) (0.4,0.009) (0.5,0.008) (0.6,0.074) (0.7,0.036) (0.8,0.322)
};

\addplot+[mark=square] coordinates {
    (0.1,0.016) (0.2,0.03) (0.3,0.012) (0.4,0.009) (0.5,0.008) (0.6,0.074) (0.7,0.036) (0.8,0.322)
};

\addplot+[mark=triangle] coordinates {
    (0.1,0.015) (0.2,0.031) (0.3,0.007) (0.4,0.054) (0.5,0.218) (0.6,0.221) (0.7,0.186) (0.8,0.072)
};

\addplot+[mark=diamond, teal] coordinates {
    (0.1,0.005) (0.2,0.024) (0.3,0.051) (0.4,0.315) (0.5,0.218) (0.6,0.225) (0.7,0.185) (0.8,0.312)
};

\addplot+[mark=pentagon, YellowOrange] coordinates {
    (0.1,0.002) (0.2,0.005) (0.3,0.048) (0.4,0.091) (0.5,0.132) (0.6,0.225) (0.7,0.19) (0.8,0.312)
};
\end{axis}
\end{tikzpicture}
\caption{Recall}
\end{subfigure}
\hfill
\begin{subfigure}{0.32\textwidth}
\centering
\begin{tikzpicture}
\begin{axis}[width=\linewidth,height=4cm,lineerroraxis,xlabel={Training fraction},ylabel={{ $F_1$ }},legend pos=south east,grid=major,ymin=0, ymax=1]
\addplot+[mark=o] coordinates {
    (0.1,0.003) (0.2,0.014) (0.3,0.01) (0.4,0.008) (0.5,0.006) (0.6,0.043) (0.7,0.023) (0.8,0.237)
};

\addplot+[mark=square] coordinates {
    (0.1,0.009) (0.2,0.011) (0.3,0.009) (0.4,0.008) (0.5,0.006) (0.6,0.043) (0.7,0.023) (0.8,0.245)
};

\addplot+[mark=triangle] coordinates {
    (0.1,0.007) (0.2,0.018) (0.3,0.006) (0.4,0.043) (0.5,0.113) (0.6,0.112) (0.7,0.094) (0.8,0.051)
};

\addplot+[mark=diamond, teal] coordinates {
    (0.1,0.002) (0.2,0.014) (0.3,0.042) (0.4,0.206) (0.5,0.116) (0.6,0.118) (0.7,0.094) (0.8,0.171)
};

\addplot+[mark=pentagon, YellowOrange] coordinates {
    (0.1,0.004) (0.2,0.009) (0.3,0.059) (0.4,0.098) (0.5,0.097) (0.6,0.12) (0.7,0.104) (0.8,0.201)
};
\end{axis}
\end{tikzpicture}
\caption{$F_1$}
\end{subfigure}
\caption{Invariants Mining performance vs. training fraction ($p$) at per-device-level.}
\label{fig:inv_device}
\end{figure*}

\subsection{Using LLMs Directly}
\label{sec:llm-direct}

To establish a strong semantic baseline, we evaluate a \emph{direct LLM} approach that operates on raw logs without any intermediate structuring or rule learning.

\textbf{Setup.}
We stream the BGL logs sequentially and render each record in a human-readable format (e.g., ``[\textit{timestamp}] [\textit{node}] \textit{message}''). We greedily pack consecutive lines into chunks of up to 12k tokens, including an SRE-style instruction prompt (\hyperref[prompt:llm_baseline]{Prompt 8}). Each chunk is sent independently to GPT-4.1 and the model is asked a single binary question:
\begin{quote}
\emph{``Does this sequence contain a critical anomaly that would wake up an on-call engineer?''}
\end{quote}
We require the model to respond strictly with \textbf{YES} or \textbf{NO}. Each chunk is treated as an independent decision with no cross-chunk state.

\textbf{Why naïve LLM-on-logs is problematic.}
This experiment highlights several fundamental limitations of directly applying LLMs to raw production logs.

First, \emph{cost and throughput} are prohibitive. Each call must ingest thousands of log lines, and even aggressive chunking yields tens of thousands of LLM invocations. On BGL alone, this baseline required tens of thousands of calls; at \cloud scale, this would translate to millions of calls per day and thousands of dollars in token costs, making the approach economically infeasible.

Second, the \emph{context window imposes artificial boundaries}. Incidents that span chunk boundaries are fragmented, so the model often observes only partial evidence of a failure. This windowing artifact is unavoidable when operating directly on long log streams.

Third, logs from many devices are \emph{interleaved in time} within a single chunk. The model must reason jointly over heterogeneous events from unrelated nodes without explicit structure, which makes attribution and multi-device reasoning brittle. In contrast, real operators reason about specific components, templates, and metrics.

\textbf{Evaluation protocol.}
We evaluate LLM-Direct at two granularities:

\emph{Global-level.} Logs from all devices are interleaved by timestamp and processed in 30-minute windows. The logs in each window are chunked into 12k-token batches, and a window is marked anomalous if any chunk receives a YES.

\emph{Device-level.} We repeat the same process, but run the LLM separately on each device’s logs within each 30-minute window. This increases the number of LLM calls dramatically, since each (device, window) pair is processed independently.

\textbf{Results.}
At the \emph{global level}, LLM-Direct achieves 0.92 recall but only 0.42 precision. In other words, more than half of its anomalies are false positives. This behavior is expected: each 30-minute window contains hundreds of lines from many interleaved nodes, and any unusual or negatively worded message can cause the model to flag the entire window. True anomalies are often diluted by unrelated background activity.

At the \emph{device level}, the number of LLM calls increases to the order of millions, making the approach substantially more expensive. Precision improves modestly to 0.51 due to reduced heterogeneity within each context, but recall drops to 0.75 because failures that manifest across multiple devices are no longer jointly visible.

Manual inspection further reveals that the model tends to over-index on negative sentiment (e.g., words such as ``error'' or ``failed'') without sufficient global or historical context, leading to frequent alerts on benign variability. This effect is particularly pronounced on the BGL dataset, where many log messages contain alarming language but are labeled as normal behavior. For example, the message \logt{generating core <*>} is marked as non-anomalous in the ground truth, yet the LLM consistently flags it as a critical issue requiring immediate attention. Such cases illustrate how surface-level linguistic cues can dominate the model’s judgment in the absence of structured, system-level context.

\textbf{Takeaway.}
Directly feeding raw logs to an LLM yields high cost, windowing artifacts, poor calibration, and substantial alert fatigue. These results concretely illustrate the challenges outlined in \cref{subsec:motivation-related}: the \emph{semantic gap}, where models overreact to linguistically negative but operationally benign messages, and the \emph{scalability constraint}, where per-window LLM inference is too slow and expensive for production-scale telemetry. Together, these limitations motivate core design of \name: use LLMs offline to extract semantic structure and synthesize rules, while relying on lightweight, structured detectors for scalable, explainable, and high-precision online anomaly detection.



\section{More examples of anomalies from \name}\label{app:examples}

\para{Example: Excessive log loss due to rate limiting}
\name synthesized a \texttt{METRIC} alert rule that tracks the number of messages lost due to syslog rate limiting on each device. This rule aggregates the reported count of dropped messages over time and flags devices whose loss volume deviates significantly from their peers. The rule identified a small number of devices (3 devices) with abnormally high loss counts, including one device that dropped nearly 700{,}000 messages during the analysis period, while the vast majority of devices exhibited negligible loss as shown in \cref{anomaly_messages}.

\begin{figure}[h!]
    \centering
\begin{tikzpicture}
\begin{axis}[
    width=0.97\linewidth,
    height=4.2cm,
    xlabel={Time (hours from start)},
    ylabel={Sum of messages lost},
    xmin=0, xmax=24,
    ymin=0, ymax=750,
    xtick={0,4,8,12,16,20,24},
    xticklabels={+0h, +8h, +16h, +24h, +32h, +40h, +48h},
    ytick={0,250,500,750},
    yticklabels={0,250k,500k,750k},
    tick label style={font=\small},
    label style={font=\small},
    legend style={at={(0.25,0.98)}, anchor=north west, font=\scriptsize},
    grid=both,
    grid style={line width=.1pt, draw=gray!20},
    major grid style={line width=.2pt,draw=gray!30},
    scaled y ticks=false,
]

\addplot[draw=none, fill=red!15, opacity=0.25, forget plot]
    coordinates {(3.5,0) (6,0) (6,750) (3.5,750)};
\addplot[draw=none, fill=red!15, opacity=0.25, forget plot]
    coordinates {(16.5,0) (18.5,0) (18.5,750) (16.5,750)};
\addlegendimage{area legend, fill=red!15, opacity=0.25, draw=none}
\addlegendentry{Anomaly Windows}

\addplot[
    color=Green!60,
    thin, forget plot
] coordinates {
    (0,0) (1,0) (2,0) (3,0)
    (4,10) (5,35) (6,40) (7,15)
    (8,0) (9,0) (10,0) (11,0) (12,0)
    (13,0) (14,0) (15,0) (16,0) (17,0)
    (18,0) (19,0) (20,0) (21,0) (22,0)
    (23,0) (24,0)
};

\addplot[
    color=Green!60,
    thin
] coordinates {
    (0,0) (1,0) (2,0) (3,0)
    (4,0) (5,0) (6,0) (7,0)
    (8,0) (9,0) (10,0) (11,50) (12,60)
    (13,40) (14,0) (15,0) (16,0) (17,0)
    (18,0) (19,0) (20,0) (21,0) (22,0)
    (23,0) (24,0)
};

\addlegendentry{Peer Cohort}

\addplot[ color=black, mark=*, mark options={scale=0.7} ] coordinates {
    (0,0) (1,0) (2,0) (3,0)
    (4,650) (5,700) (6,40)
    (7,0) (8,0) (9,0) (10,0) (11,0) (12,0)
    (13,0) (14,0) (15,0) (16,0)      (17,450) (18,360) (19,0) (20,0)
    (21,0) (22,0) (23,0) (24,0)
};
\addlegendentry{Target Device}

\addplot[
      only marks, mark=*, mark size=1.4pt,
      draw=red!80!black, fill=red!80!black
    ] coordinates {
        (4,650) (5,700)  (17,450) (18,360)
    };
    \addlegendentry{Anomaly (point)}

\end{axis}
\end{tikzpicture}
\vspace{-1em}
\caption{The plot shows the sum of messages lost (sum of third variable) from the logs matching. \logt{syncd\#rsyslogd: imuxsock[pid: <*> name: <*>]: <*> messages lost due to rate-limiting (<*> allowed within <*> seconds)}. The target device had a significantly higher number of messages lost compared to the cohort at multiple time periods.}
\label{anomaly_messages}
\end{figure}
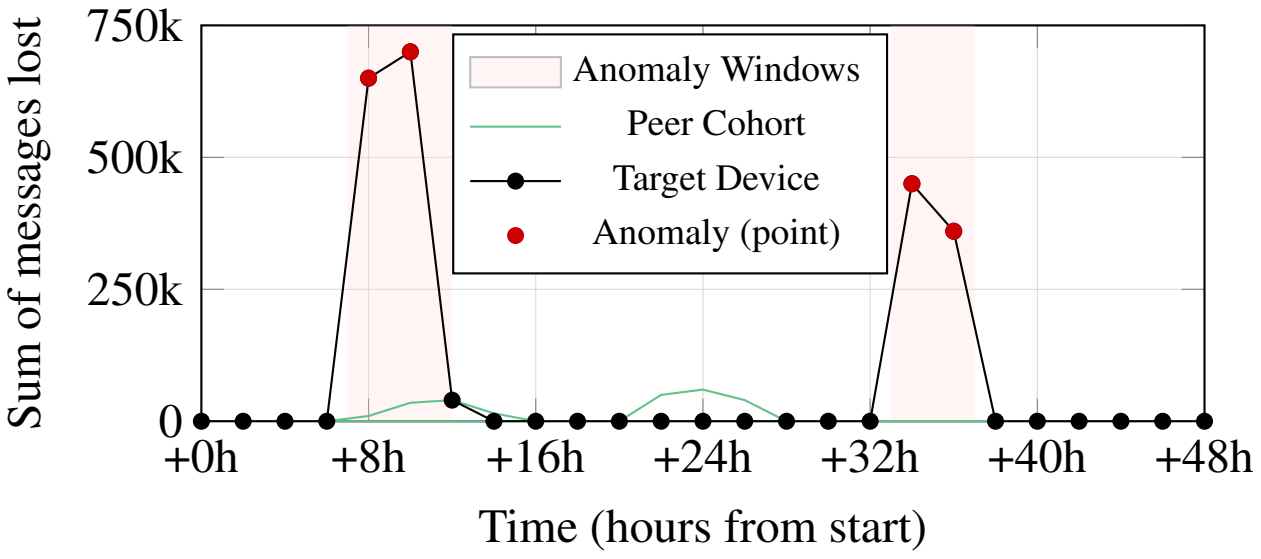

Operators confirmed that this anomaly is operationally meaningful. They explained that sustained message loss at this scale indicates that the device is overwhelmed and unable to keep up with logging demands, which often correlates with broader resource pressure or misconfiguration. Such devices may require immediate investigation and, in severe cases, removal from production to protect system stability.

Operators also noted that this signal is particularly useful for prioritization: instead of manually scanning for noisy devices, they can directly focus on those experiencing extreme log loss. They further highlighted that this type of rule could support ongoing efforts to suppress or rate-limit excessively noisy components and, in the future, could be tied to automated mitigation workflows for problematic devices.

\para{Example: Hardware error detection}
\cref{fig:hardware-error} shows intermittent bursts of Machine Check Exception (MCE) errors on one device, while hundreds of peer devices exhibit no comparable activity. \name synthesized a \texttt{COUNT} rule that tracks the number of hardware error messages per device over time. In this instance, a single device displays multiple sharp spikes that clearly distinguish it from the otherwise quiet cohort.


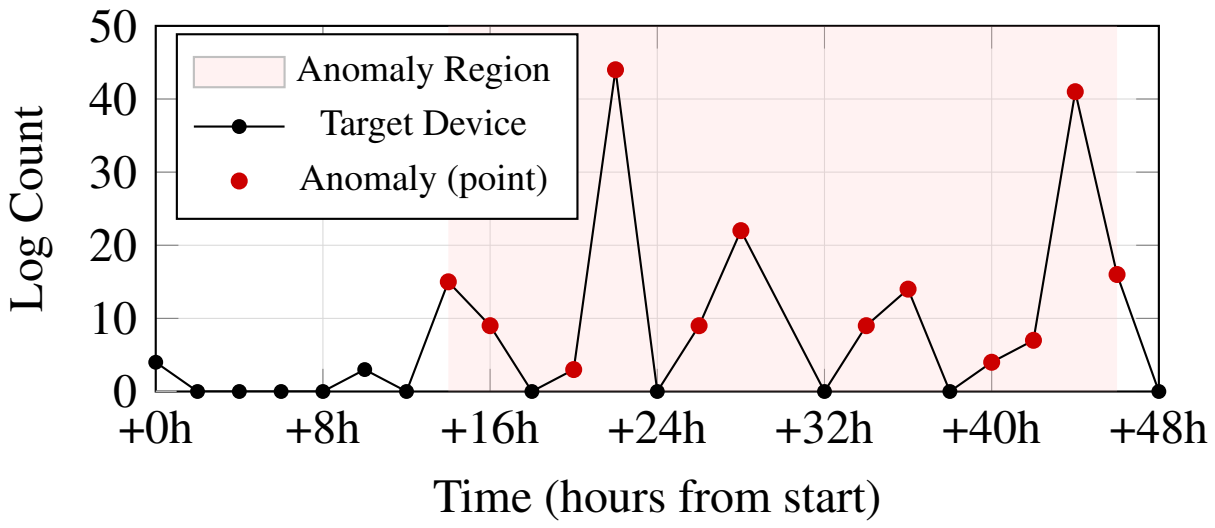
\begin{figure}[h]
    \centering
    \begin{tikzpicture}
      \begin{axis}[
        width=0.97\linewidth,
        height=4cm,
        xlabel={Time (hours from start)},
        ylabel={Log Count},
        xmin=0,
        xmax=48,
        ymin=0,
        ymax=50,
        xtick={0, 8, 16, 24, 32, 40, 48},
        xticklabels={+0h, +8h, +16h, +24h, +32h, +40h, +48h},
        tick label style={font=\small},
        label style={font=\small},
        ytick={0, 10, 20, 30, 40, 50},
        scaled y ticks=false,
        legend style={at={(0.02,0.98)}, anchor=north west, font=\scriptsize},
        grid=both,
        grid style={line width=.1pt, draw=gray!20},
        major grid style={line width=.2pt,draw=gray!30},
        minor tick num=0,
      ]
        
        \addplot[draw=none, fill=red!20, opacity=0.25, forget plot] coordinates {
          (14,0) (46,0) (46,50) (14,50)
        };
        \addlegendimage{area legend, fill=red!20, opacity=0.25, draw=none}
        \addlegendentry{Anomaly Region}

        \addplot[color=gray!60, thin, forget plot] coordinates {(0,0) (1,0)};

        \addplot[
          color=black, 
          mark=*, 
          mark options={scale=0.6}
        ] coordinates {
            (0, 4) (2, 0) (4, 0) (6, 0) (8, 0) (10, 3) (12, 0)
            (14, 15) (16, 9) (18, 0) (20, 3)
            (22, 44) (24, 0) (26, 9) 
            (28, 22) (32, 0) (34, 9) (36, 14) (38, 0)
            (40, 4) (42, 7) (44, 41) (46, 16) (48, 0)
        };
        \addlegendentry{Target Device}

        \addplot[
          only marks, mark=*, mark size=1.4pt,
          draw=red!80!black, fill=red!80!black
        ] coordinates {
            (14, 15) (16, 9) (20, 3)
            (22, 44) (26, 9) 
            (28, 22) (34, 9) (36, 14)
            (40, 4) (42, 7) (44, 41) (46, 16)
        };
        \addlegendentry{Anomaly (point)}

      \end{axis}
    \end{tikzpicture}
    \vspace{-1em}
    \caption{Count of logs matching the template \logt{kernel: [<*>] [Hardware Error]: CPU:<*> (<*>) MC1\_STATUS[<*>]: <*>}. Only a single device out of hundreds in the cohort (not shown) shows intermittent spikes in Machine Check Exception (MCE) errors.}
    \label{fig:hardware-error}
\end{figure}

This template was rated as \texttt{FATAL} severity with \texttt{VERYBAD} sentiment. As a result, \name applied a more sensitive anomaly threshold: even though the spikes peak at only 45 events, the system still flagged the device due to the high criticality associated with this error type.

Operators emphasized that this type of signal is operationally important: transient MCE bursts often indicate degrading hardware components or unstable system conditions. Being able to pinpoint both the affected device and the timing of these spikes enables targeted investigation and, if necessary, preemptive hardware replacement before a full failure occurs. Such localized detection is difficult to achieve with aggregate health dashboards, which can obscure rare but critical device-specific issues.

\para{Example: Promiscuous mode}
\cref{fig:promisc-mode} shows a device exhibiting a prolonged period in which many interfaces entered promiscuous mode. While short, intermittent spikes appear earlier in the trace, the anomaly corresponds to a sustained elevation from +28h to +38h, during which the number of interfaces in promiscuous mode remained consistently high.

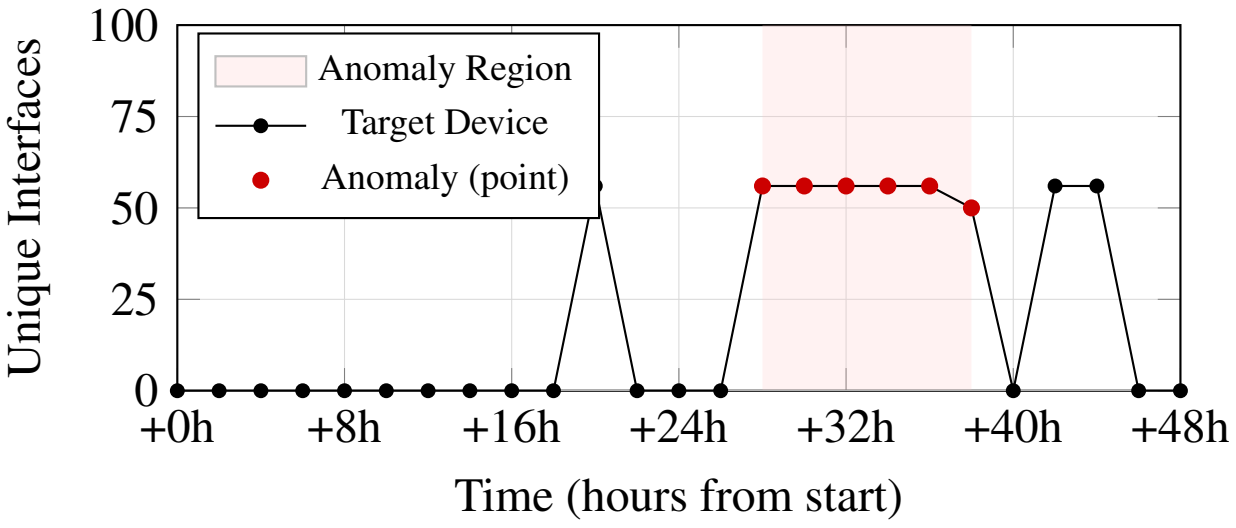
\begin{figure}[h]
    \centering
    \begin{tikzpicture}
      \begin{axis}[
        width=0.97\linewidth,
        height=4cm,
        xlabel={Time (hours from start)},
        ylabel={Unique Interfaces},
        xmin=0,
        xmax=48,
        ymin=0,
        ymax=100,
        xtick={0, 8, 16, 24, 32, 40, 48},
        xticklabels={+0h, +8h, +16h, +24h, +32h, +40h, +48h},
        tick label style={font=\small},
        label style={font=\small},
        ytick={0, 25, 50, 75, 100},
        scaled y ticks=false,
        legend style={at={(0.02,0.98)}, anchor=north west, font=\scriptsize},
        grid=both,
        grid style={line width=.1pt, draw=gray!20},
        major grid style={line width=.2pt,draw=gray!30},
        minor tick num=0,
      ]
        
        \addplot[draw=none, fill=red!20, opacity=0.25, forget plot] coordinates {
          (28,0) (38,0) (38,100) (28,100)
        };
        \addlegendimage{area legend, fill=red!20, opacity=0.25, draw=none}
        \addlegendentry{Anomaly Region}

        \addplot[color=gray!60, thin, forget plot] coordinates {
             (0,0) (2,0) (4,0) (6,0) (8,0) (10,0) (12,0) (14,0) (16,0) 
             (18,0) (20,0) (22,0) (24,0) (26,0) (28,0) (30,0) (32,0) 
             (34,0) (36,0) (38,0) (40,0) (42,0) (44,0) (46,0) (48,0)
        };

        \addplot[
          color=black, 
          mark=*, 
          mark options={scale=0.6}
        ] coordinates {
            (0, 0) (2, 0) (4, 0) (6, 0) (8, 0) 
            (10, 0) (12, 0) (14, 0) (16, 0) (18, 0) 
            (20, 56) (22, 0) (24, 0) (26, 0) 
            (28, 56) (30, 56) (32, 56) (34, 56) (36, 56) (38, 50) 
            (40, 0) (42, 56) (44, 56) (46, 0) (48, 0)
        };
        \addlegendentry{Target Device}

        \addplot[
          only marks, mark=*, mark size=1.4pt,
          draw=red!80!black, fill=red!80!black
        ] coordinates {
            (28, 56) (30, 56) (32, 56) (34, 56) (36, 56) (38, 50)
        };
        \addlegendentry{Anomaly (point)}

      \end{axis}
    \end{tikzpicture}
    \vspace{-1em}
    \caption{Promiscuous mode anomaly. The plot shows the unique count of interfaces (second variable) matching \logt{kernel: [<*>] device <*> entered promiscuous mode}. The anomaly is the sustained duration of promiscuous mode active from +28h to +38h on all interfaces.}
    \label{fig:promisc-mode}
\end{figure}

\name generated a \texttt{UCOUNT} alert rule that tracks the unique count of interfaces entering promiscuous mode per device over time. In this case, the affected device reached a count of 56 interfaces --- substantially higher than typical values observed on other devices, and remained elevated for an extended duration, making it a clear outlier both in magnitude and persistence.

Operator feedback for this instance was limited, and the event may ultimately be benign. However, the anomaly illustrates the ability of \name to surface sustained deviations in low-level system behavior that would be difficult to notice through manual inspection. Such signals can aid troubleshooting by highlighting devices with unusual interface states, which may stem from misconfiguration, software issues, or atypical traffic-processing behavior, and warrant further investigation.

\clearpage
\onecolumn
\section{Prompts used for \name}\label{app:prompts}
The details relevant to \cloud (e.g., device name and IP, etc) are anonymized in the prompts.

\begin{PromptBlock}{Prompt 1: Extract Message}
You are an expert in log message parsing. Given raw log lines wrapped in backticks, your task is to extract the \pkey{core log message content} by removing the syslog header if it exists.

The syslog header can include components such as:
\begin{itemize}[leftmargin=*, itemsep=2pt]
    \item Priority tags (e.g., \pcode{<10>}, \pcode{<12>})
    \item Timestamps (e.g., \pcode{May 7 21:34:23.331612})
    \item Hostnames (e.g., \pcode{R10-17})
\end{itemize}

\pimp{Important:}
\begin{itemize}[leftmargin=*, itemsep=2pt]
    \item Once the header is removed, \pkey{do not modify} the remaining content.
    \item Preserve module names, identifiers, and the message body exactly as-is.
\end{itemize}

\plabel{Log line:} \pcode{<11>Apr 7 21:28:12 R10-17 swss\#orchagent: :- remove: remove status: STATUS\_FAILURE}

\plabel{Cleaned message:} \pcode{swss\#orchagent: :- remove: remove status: STATUS\_FAILURE}

\vspace{4pt}
\pimp{\# IMPORTANT:} The message body must be preserved exactly as it appears.
\end{PromptBlock}

\begin{PromptBlock}{Prompt 2: Infer Sentiment}
You are an expert in understanding system logs and log alerting rules.
You will be given a log template that represents many log lines.

Your task is to infer the \pkey{sentiment} of the log template and whether you think it indicates something \pcode{verybad}, \pcode{bad}, \pcode{neutral}, \pcode{good}, or \pcode{verygood} has occurred. You will provide an explanation for your answer and then one of (\pcode{verybad|bad|neutral|good|verygood}) as the answer.

\pimp{Log Template Details}
\begin{itemize}[leftmargin=*, itemsep=2pt]
    \item A log template represents a shared structure among the example logs, with placeholders (\pcode{<*>}) representing variables.
    \item Variables are dynamic data such as IP addresses, user IDs, error codes, or other data that varies between these log messages.
    \item An example of a template could be \pcode{`Client: Request time = <*>, Total Processing time = <*>'}
\end{itemize}

\pimp{Expected Output}
\begin{itemize}[leftmargin=*, itemsep=2pt]
    \item Given the provided log template, determine the sentiment of the log template (\pcode{verybad|bad|neutral|good|verygood}).
    \item You should provide a \pkey{very short explanation} justifying your answer.
    \item The format of the response should be like this:
\end{itemize}

\vspace{4pt}
\hspace{1em}\plabel{Explanation:} \pcode{<your very short explanation here>}\\
\hspace{1em}\plabel{Sentiment:} \pcode{<verybad|}bad|neutral|good|verygood>
\vspace{4pt}

\pimp{Examples}

\plabel{Template:} \pcode{`bgp[<*>]: <*> [Error] bgp\_read\_packet error: Connection reset by peer'}

\plabel{Explanation:} The log indicates that a BGP connection was reset due to a corrupted packet, which indicates an error occurred.

\plabel{Sentiment:} \pcode{bad}

\vspace{2pt}
...
\end{PromptBlock}

\begin{PromptBlock}{Prompt 3: Parse Template}
You are an expert in log message parsing. Given a log message wrapped in backticks, your task is to identify all the \pkey{variables} in the log such as timestamps, dates, usernames, IP addresses, session IDs, and other dynamic values with a placeholder \pcode{\{\% raw \%\}\{\{variables\}\}\{\% endraw \%\}} and output a \pkey{static log template}. Provide the log template only wrapped in single backticks. Do not include any explanations or additional text.

\pimp{Examples}

\plabel{Log message:} \pcode{`sudo: pam\_unix(sudo:session): session closed for user root`}

\plabel{Log template:} \pcode{`sudo: pam\_unix(sudo:session): session closed for user \{\% raw \%\}\{\{variables\}\}\{\% endraw \%\}`}

\vspace{2pt}
...
\end{PromptBlock}

\begin{PromptBlock}{Prompt 4: Alert Count}
\begin{itemize}[leftmargin=*, itemsep=4pt]
    \item This is the \pkey{COUNT} alerting rule that tracks the number of occurrences of log messages matching the log template over time.
    \item COUNT alerts trigger when the count of log messages is \pkey{abnormally high or low} based on a dynamic threshold determined by the system.
    \item COUNT alerts apply to log templates where a very high or low count \pkey{almost certainly} would indicate an error or failure in the system.
    \item Log templates that indicate minor security issues or informational messages should \pkey{not} be used for COUNT alerts.
    \item Logs that indicate unexpected warnings, errors, or failures are often useful for COUNT alerts.
\end{itemize}
\end{PromptBlock}

\begin{PromptBlock}{Prompt 5: Aggregation Type}

You will be given the following information:
\begin{enumerate}[itemsep=2pt]
    \item A log template that represents many log lines.
    \item Example log lines that match the log template.
    \item A description of the alerting rule that we have decided to learn for the current log template.
    \item The variable index (starting from 0) and description of a variable in the log template.
\end{enumerate}

Your task is to decide if it would be more useful to aggregate values in that variable position by either the \pkey{average} or \pkey{sum total} (\pcode{average|sum}).

\pimp{Aggregation Semantics}
\begin{itemize}[leftmargin=*, itemsep=2pt]
    \item Aggregating over the values in a given variable position for log messages means that as new logs arrive matching the template we will extract the values in the given variable position and aggregate them with previously seen values by taking either the average or sum of all such values.
    \item Values are aggregated for a given time window that we will decide later, such as 10 minutes.
\end{itemize}

\pimp{Expected Output}
\begin{itemize}[leftmargin=*, itemsep=2pt]
    \item Given the provided log template and the variable index and description, determine whether to aggregate by average or sum (\pcode{average|sum}).
    \item You should provide a \pkey{very short explanation} justifying your answer.
    \item You should then provide an \pcode{`average'} or \pcode{`sum'} response.
    \item The format of the response should be like this:
\end{itemize}

\vspace{4pt}
\hspace{1em}\plabel{Explanation:} \pcode{<your very short explanation here>}\\
\hspace{1em}\plabel{Aggregation:} \pcode{<average/sum>}
\vspace{4pt}

\pimp{Examples}

\plabel{Template:} \pcode{`Disk: <*> Drive Temperature changed from <*> to <*>'}

\plabel{Variable Index:} \pcode{0}

\plabel{Variable Description:} \pcode{`drive temperature'}

\plabel{Explanation:} The log reports the changes in drive temperature and the average drive temperature would be useful to determine if the drive is overheating. Summing the temperature does not make sense.

\plabel{Aggregation:} \pcode{average}

\vspace{2pt}
...
\end{PromptBlock}
\begin{PromptBlock}{Prompt 6: Group-by Variables}

\pimp{Your Task}

You will be given the following information:
\begin{enumerate}[itemsep=2pt]
    \item A log template that represents many log lines.
    \item Example log lines that match the log template.
    \item A description of the alerting rule that we have decided to learn for the current log template.
    \item The variable index (starting from 0) and description of a variable in the log template.
\end{enumerate}

Your task is to decide if it would be useful to \pkey{group log messages} by the variable under consideration (among other variables potentially) prior to applying the alerting rule.

\pimp{Grouping Log Messages}
\begin{itemize}[leftmargin=*, itemsep=2pt]
    \item Grouping the log messages by a variable means that we will split the log messages matching the template into a new stream for each unique value in the \pcode{group\_by} variable.
    \item Then we will apply the alerting rule to each of these streams independently.
    \item In general, it is useful to first group by variables that are likely to represent different resources such as a device name, user name, interface name, etc.
    \item However, how to group log messages prior to alerting depends on the specific log template and the alerting rule we are trying to learn.
\end{itemize}

\pimp{Expected Output}
\begin{itemize}[leftmargin=*, itemsep=2pt]
    \item Given the provided log template and the variable index and description, determine if the variable is a very good fit for grouping.
    \item You should provide a \pkey{very short explanation} justifying your answer.
    \item You should then provide a \pcode{`yes'} or \pcode{`no'} response with \pcode{`yes'} meaning new values in this position should \pkey{almost certainly} be alerted on with high confidence.
    \item The format of the response should be like this:
\end{itemize}

\vspace{4pt}
\hspace{1em}\plabel{Explanation:} \pcode{<your very short explanation here>}\\
\hspace{1em}\plabel{Useful:} \pcode{<yes/no>}
\vspace{4pt}

\pimp{Examples}

\plabel{Alert Description:} \pcode{`The alert tracks the number of occurrences of log messages matching the log template.'}

\plabel{Template:} \pcode{`<*>: neighbor <*> IPv4 Unicast topology base removed from session. Peer closed the session'}

\plabel{Variable Index:} \pcode{1}

\plabel{Variable Description:} \pcode{`bgp neighbor session IP address'}

\plabel{Explanation:} Grouping by the neighbor IP address is not useful since it is better to track the number of closed sessions across all neighbors.

\plabel{Useful:} \pcode{no}

\vspace{2pt}
...
\end{PromptBlock}

\begin{PromptBlock}{Prompt 7: Alert Review}

You will be given the following information:
\begin{enumerate}[itemsep=2pt]
    \item A log template that represents many log lines.
    \item Example log lines that match the log template.
    \item A description of the alerting rule in JSON that we have decided to learn for the current log template.
\end{enumerate}

Your task is to use your best judgement to decide if you think it is \pkey{very likely} to be a useful alerting rule for monitoring the health of the system. These alerts are generated automatically by another system and may contain mistakes. Try to understand what the alerting rule is looking for and be skeptical if it looks like it would generate noisy alerts that would not be of interest to a human operator.

\pimp{Alerting Rule Description}

\pimp{Expected Output}
\begin{itemize}[leftmargin=*, itemsep=2pt]
    \item Given the provided alert and its description, determine if the alert is \pkey{very likely} to be useful.
    \item You should provide a \pkey{very short explanation} justifying your answer.
    \item You should then provide a \pcode{`yes'} or \pcode{`no'} response with \pcode{`yes'} meaning new values in this position should \pkey{almost certainly} be alerted on with high confidence.
    \item The format of the response should be like this:
\end{itemize}

\vspace{4pt}
\hspace{1em}\plabel{Explanation:} \pcode{<your very short explanation here>}\\
\hspace{1em}\plabel{Useful:} \pcode{<yes/no>}
\vspace{4pt}
...
\end{PromptBlock}

\begin{PromptBlock}{Prompt 8: LLM-Direct Baseline}\label{prompt:llm_baseline}
You are an experienced SRE and Log Triage Analyst. You will be given a chronological list of system logs. Your goal is to decide if the sequence indicates a \pkey{CRITICAL ANOMALY} requiring \pkey{HUMAN INTERVENTION}.

\pimp{Log Assumptions}
\begin{enumerate}[itemsep=2pt]
    \item \plabel{Chronology:} Logs are sorted by time (non-decreasing).
    \item \plabel{Format:} Formats vary; lines may contain timestamps, device IDs, and messages.
    \item \plabel{Multi-Device:} Logs may interleave across devices. Device switching is NORMAL, but a device behaving significantly differently from peers may be suspicious.
    \item \plabel{Windowing:} You are viewing a fixed slice of K logs. Events cut off at the start or end of the slice are NORMAL artifacts of windowing.
\end{enumerate}

\pimp{Analysis Guidelines}

Consider (but do not rely solely on) signals such as:
\begin{itemize}[leftmargin=*, itemsep=2pt]
    \item Sudden bursts, infinite loops, or highly repetitive error messages.
    \item Contradictory states (e.g., \pcode{"Process Started"} immediately followed by \pcode{"Process Not Found"}).
    \item Abnormal numeric values, impossible system states, or out-of-order timestamps.
    \item Security-related indicators (authentication failures, injection-like patterns, privilege violations).
    \item A single device exhibiting persistent errors while others remain healthy.
\end{itemize}

\pimp{Classification Rule: The ``Actionability'' Filter}

Your decision must reflect operational severity, not mere oddity. You must distinguish between \pcode{"System Noise"} and \pcode{"Actionable Failure"}.

Output \pcode{`YES'} (Anomalous) \pkey{ONLY} if the sequence shows a problem that requires human intervention, such as:
\begin{itemize}[leftmargin=*, itemsep=2pt]
    \item A critical error not followed by recovery.
    \item A security breach or clear attack attempt.
    \item Escalating or cascading failures (a ``spiral of death'').
    \item Any condition that would wake up an on-call engineer at 3 AM.
\end{itemize}

Output \pcode{`NO'} (Normal) if:
\begin{itemize}[leftmargin=*, itemsep=2pt]
    \item Errors appear but recover successfully (self-healing).
    \item Failures appear only due to the log window cutting off context.
    \item The behavior reflects routine noise, warnings, or non-impacting anomalies.
\end{itemize}

When uncertain, default to \pcode{`NO'}.

\pimp{Output}

If the sequence is \pkey{NOT} anomalous, reply with ONLY one word: \pcode{NO}.

If the sequence \pkey{IS} anomalous, reply with ONLY one word: \pcode{YES}.

\pimp{Logs}

\pcode{\{LOGS\}}
\end{PromptBlock}

\newpage

\end{document}